\documentclass[onefignum,onetabnum]{siamonline250211}

\usepackage{bookmark}
\usepackage{amsmath,amssymb,amsfonts,mathtools}
\usepackage{xcolor}
\usepackage{bm}
\usepackage{microtype}
\usepackage{booktabs}
\usepackage{algorithm}
\usepackage{algorithmic}
\usepackage{graphicx}
\usepackage{subcaption}
\usepackage{float}
\usepackage{placeins}
\usepackage{enumitem}
\setlist[enumerate]{leftmargin=.5in}
\setlist[itemize]{leftmargin=.5in}

\usepackage{epstopdf}
\ifpdf
  \DeclareGraphicsExtensions{.pdf,.png,.jpg,.eps}
\else
  \DeclareGraphicsExtensions{.eps}
\fi

\newsiamremark{assumption}{Assumption}
\newsiamremark{remark}{Remark}

\newcommand{\R}{\mathbb{R}}
\newcommand{\E}{\mathbb{E}}
\newcommand{\Var}{\mathrm{Var}}

\newcommand{\CVaR}{\mathrm{CVaR}}
\newcommand{\cN}{\mathcal{N}}
\newcommand{\cM}{\mathcal{M}}
\newcommand{\cU}{\mathcal{U}}
\newcommand{\cV}{\mathcal{V}}
\newcommand{\cZ}{\mathcal{Z}}
\newcommand{\cC}{\mathcal{C}}
\newcommand{\cL}{\mathcal{L}}

\newcommand{\inner}[2]{\left\langle #1,\, #2 \right\rangle}
\newcommand{\norm}[1]{\left\lVert #1 \right\rVert}

\headers{Gaussian Mixture Taylor Approximations for Risk-Averse PDE-Constrained OUU}{W. Hao, D. Luo, P. Chen}

\title{Gaussian Mixture Taylor Approximations for Risk-Averse PDE-Constrained Optimization Under Uncertainty\thanks{Submitted to the editors December 5, 2026.
\funding{This work was supported by the US National Science Foundation under awards DMS-2245674 and DMS-2245111.}}}

\author{Wenbo Hao\thanks{Georgia Institute of Technology, Atlanta, Georgia, USA.}
\and Dingcheng Luo\thanks{The University of Sydney, Sydney, New South Wales, Australia.}
\and Peng Chen\thanks{Georgia Institute of Technology, Atlanta, Georgia, USA.}}

\ifpdf
\hypersetup{
  pdftitle={Gaussian Mixture Taylor Approximations for Risk-Averse PDE-Constrained Optimization Under Uncertainty},
  pdfauthor={Wenbo Hao, Dingcheng Luo, Peng Chen}
}
\fi

\begin{document}
\maketitle

\begin{abstract}
This work considers risk-averse optimization of systems governed by partial
differential equations (PDEs) under uncertainty, where the uncertain parameter is a
high-dimensional Gaussian random field. Because the objective involves statistics of
a quantity of interest depending on the solution of a
possibly nonlinear PDE, each evaluation of the objective and its gradient is
expensive, motivating surrogate models such as Taylor approximations.
Single-point Taylor expansions, though particularly useful in reducing the computational cost, have inherently local accuracy: the expansion degrades
when the uncertainty is large or when the QoI map is nonlinear, limiting their applicability to problems with small uncertainty.
We propose an optimization framework based on Gaussian mixture Taylor approximations,
which split the parameter distribution into Gaussian components with reduced variance
along a dominant direction and expand the parameter-to-QoI map about each component
mean, so that each local expansion needs to be accurate only over its own, narrower
component. We derive adjoint-based gradient formulas for the linear and quadratic
mixture surrogates of the mean--variance and conditional value-at-risk (CVaR) objectives
and assemble them into a gradient-based optimization algorithm whose cost per iteration
consists of one nonlinear PDE solve per mixture component and a number of linearized
PDE solves set by the number of retained Hessian eigenpairs rather than by the parameter
dimension. Numerical experiments on
semilinear elliptic and Navier--Stokes control problems show that the improved
approximation translates into better optimization results: for CVaR, the mixture
quadratic surrogates lower the true optimal objective by 11--16\% relative to
single-point quadratic Taylor surrogates. With only $11$ nonlinear PDE solves per
iteration, the mixture Taylor models attain optimal objective values comparable to sample average
approximation with thousands of samples per iteration in the semilinear problem, at the additional cost of linearized PDE solves that are manageable. 
\end{abstract}



\section{Introduction}\label{sec:intro}
Optimization problems constrained by partial differential equations (PDEs) arise throughout science and engineering, including optimal control and optimal design. In these problems, one seeks a control or design variable $z$ that minimizes a cost objective subject to a PDE constraint governing the state $u$. The cost objective typically consists of two parts: a quantity of interest (QoI) that measures the discrepancy between the PDE state and a desired target state, and a penalty term on the control that ensures well-posedness of the optimization problem~\cite{BorziSchulz11,HinzePinnauUlbrichEtAl08}. In practice, however, the systems being optimized are rarely known exactly: uncertainty enters through model parameters, coefficient fields appearing in the PDE, and boundary or initial conditions. These could be limited knowledge of the system or environment, manufacturing imperfections, and measurement errors. Optimal controls or designs obtained by neglecting such uncertainty may perform poorly when implemented in practice, motivating the formulation of risk-averse PDE-constrained optimization under uncertainty (OUU)~\cite{AlexanderianPetraStadlerEtAl17,AliUllmannHinze17,BennerOnwuntaStoll16,BorziSchulzSchillingsEtAl10,ChenGhattas19sparse,ChenHabermanGhattas21,ChenQuarteroni14,ChenQuarteroniRozza13,ChenQuarteroniRozza16,GunzburgerLeeLee11,HouLeeManouzi11,KouriHeinkenschlossRidzalEtAl14,KouriHeinkenschlossRidzalEtAl13,KouriSurowiec16,KunothSchwab13,KunothSchwab16,NgWillcox14,RosseelWells12,SchillingsSchmidtSchulz11,TieslerKirbyXiuEtAl12}. The objective for such problems typically combines a risk measure $\rho$ of the random QoI with a deterministic penalty:
\begin{equation}\label{eq:ouu-objectives}
  \min_{z \in \cZ_{\mathrm{ad}}} \; J(z) := \rho\bigl(Q(m,z)\bigr) + P(z),
\end{equation}
where $m$ is the uncertain parameter, $Q(m,z)$ is the QoI depending on $m$ and $z$ through the PDE state $u(m,z)$, $\rho$ aggregates the randomness of the QoI into a scalar, and $P$ is the penalty term for well-posedness.
Different choices of the risk measure $\rho$ lead to different OUU formulations, each with its own modeling implications.
The simplest choice is the expected value of the QoI, leading to the risk-neutral formulation~\cite{BorziSchulzSchillingsEtAl10,ChenQuarteroni14,GunzburgerLeeLee11,HouLeeManouzi11,KouriHeinkenschlossRidzalEtAl13}; however, the mean alone cannot incorporate the variability of the QoI induced by the uncertainty, leading to large losses in unfavorable scenarios.
The mean--variance formulation augments the mean with a variance penalty, explicitly trading average performance against robustness~\cite{RosseelWells12,TieslerKirbyXiuEtAl12}.
Quantile-based measures such as the value-at-risk (VaR) and the conditional value-at-risk (CVaR) focus on the tail of the QoI distribution, with CVaR measuring the expected loss in the worst $(1-\alpha)$-fraction of scenarios~\cite{KouriSurowiec16,KouriSurowiec18}.
In this work, we consider mean--variance and CVaR risk measures. 

A challenge for PDE-constrained OUU problems is that evaluating the risk measure is computationally expensive. The risk measure involves statistics of the QoI over the distribution of $m$, yet the QoI depends on $m$ only implicitly through the solution of the PDE. The traditional approach for risk evaluation is sample average approximation (SAA), which replaces the statistics in $\rho$ by Monte Carlo estimates over samples of $m$, each requiring a full PDE solve~\cite{PagnoncelliAhmedShapiro09,ShapiroDentchevaRuszczynski09}.
The resulting cost is driven by two factors.
First, Monte Carlo estimates converge slowly: the error decays as the inverse square root of the number of samples for the mean and variance, and the situation is worse for CVaR, since only the scarce samples falling in the tail contribute to the estimate.
Second, each sample requires solving a PDE that may be nonlinear and large-scale, making even a moderate number of samples prohibitive, especially when the evaluation is repeated at every optimization iteration.
Quasi-Monte Carlo methods have been developed to improve sampling efficiency for smooth integrands~\cite{GuthKaarniojaKuoSchillingsSloan21}, and importance sampling can accelerate CVaR estimation~\cite{HongHuLiu14}.
Multilevel and multifidelity Monte Carlo methods reduce the sampling cost by combining models of different accuracy and cost~\cite{AliUllmannHinze17,Giles15,PeherstorferWillcoxGunzburger16,VanBarelVandewalle19}, including for CVaR estimation in risk-averse design~\cite{ChaudhuriPeherstorferWillcox20,HeinkenschlossKramerTakhtaganovWillcox18}.
Stochastic Galerkin and stochastic collocation methods have likewise been developed for PDE-constrained OUU~\cite{ChenQuarteroni14,ChenQuarteroniRozza13,GunzburgerLeeLee11,HouLeeManouzi11,KouriHeinkenschlossRidzalEtAl13,KunothSchwab13,KunothSchwab16,RosseelWells12,TieslerKirbyXiuEtAl12}.

These considerations have further motivated surrogate-based approaches that replace the expensive parameter-to-QoI map by a cheaper approximation, including reduced-basis methods~\cite{BennerGugercinWillcox15,HesthavenRozzaStamm15,QuarteroniManzoniNegri15,RozzaHuynhPatera08,TongLuDingWang25}, also in locally adapted form for risk-averse problems~\cite{ZouKouriAquino22}, low-rank tensor approximations~\cite{AntilDolgovOnwunta23}, machine learning surrogates~\cite{GuthSchillingsWeissmann24,LuPestourieYaoEtAl21,WangBhouriPerdikaris21}, machine learning combined with reduced-order models for approximating PDE solutions~\cite{CobbHaoLiu26,GoChen25,LuoOLearyRoseberryChenGhattas25dim,LuoOLearyRoseberryChenGhattas25,OLearyRoseberryChenVillaGhattas24,QiuBridgesChen24,TianShenHaoSiChenZhu26}, and single-point Taylor expansions of the parameter-to-QoI map~\cite{ChenGhattas20chance,ChenHabermanGhattas21,ChenVillaGhattas18,ChenVillaGhattas19}.
Taylor surrogates are particularly attractive when the parameter-to-QoI map is smooth and its Hessian exhibits low-rank structure, as is common in PDE-constrained settings: they yield closed-form or cheaply computable approximations of the risk measure from one nonlinear PDE solve and a moderate number of linearized PDE solves, a cost that has been observed not to grow with the discretization dimension of the parameter~\cite{AlexanderianPetraStadlerEtAl17,ChenVillaGhattas19}.
Their accuracy, however, is inherently local: the expansion is accurate only near the expansion point. Using the Taylor surrogate as a control variate in Monte Carlo estimation removes its bias~\cite{ChenVillaGhattas19}, but reintroduces sampling cost and noise, and its efficiency depends on the correlation between the surrogate and the QoI, which deteriorates in the same regime in which the Taylor surrogate loses accuracy.

In this work, we propose a computational framework for risk-averse PDE-constrained OUU based on the Gaussian mixture Taylor approximation, which was introduced in~\cite{LuoChenChenGhattas24} to approximate risk measures of PDE-constrained QoIs for a fixed design. The algorithm is designed for OUU problems with uncertainty modeled by a Gaussian random field (GRF), one of the most widely used models of uncertain parameters in UQ. Under the Gaussian mixture Taylor approximation, the parameter distribution is decomposed into a mixture of Gaussians with reduced variance along a dominant direction, chosen as either the direction of largest parameter variance (KLE) or the direction of largest curvature of the parameter-to-QoI map relative to the parameter covariance (HEP), and the map is Taylor expanded about each component mean. Each local expansion then needs to be accurate only over its own component, which is narrower than the full distribution along the splitting direction, rather than over the whole distribution as a single expansion would. The contributions of this work are as follows.
\begin{itemize}
\item We formulate OUU objectives based on the mixture Taylor approximations of~\cite{LuoChenChenGhattas24} for the mean--variance and CVaR risk measures at linear and quadratic order, including a smoothed, sample-based formulation of the mixture quadratic CVaR surrogate that is suitable for gradient-based optimization.
\item We derive the adjoint-based gradients of the four surrogates with respect to the control by a Lagrangian formulation that includes the generalized eigenvalue problems defining the low-rank Hessian approximations, extending the approach developed for single-point quadratic surrogates of mean--variance~\cite{ChenVillaGhattas19} and chance-constrained~\cite{ChenGhattas20chance} objectives to the mixture setting. For the quadratic CVaR surrogate, the gradient involves the sensitivities of the Hessian eigenvectors, which we approximate in the retained eigenbasis and which are not treated in~\cite{ChenGhattas20chance}.
\item We analyze the cost of the resulting algorithm, separating the nonlinear state solves from the linear solves that reuse the linearized state operators, and compare the method with single-point Taylor surrogates and sample average approximation on semilinear elliptic and Navier--Stokes control problems, in terms of both true optimal objective values and total solve counts.
\end{itemize}

\paragraph{Outline}
The remainder of the paper is organized as follows.
\Cref{sec:setting} introduces the PDE-constrained OUU setting, the Gaussian random field parameter, and the mean--variance and CVaR risk measures.
\Cref{sec:surrogates} presents the Gaussian mixture Taylor approximation and the resulting surrogate OUU objectives.
\Cref{sec:optimization} derives the adjoint-based gradients of the mean--variance surrogate objectives, summarizes the structure of the CVaR gradients (derived in the supplementary material), and describes the gradient-based optimization algorithm together with its computational cost.
\Cref{sec:experiments} reports the numerical experiments on the semilinear elliptic and Navier--Stokes problems.
\Cref{sec:conclusion} concludes and discusses directions for future work.

\section{PDE-constrained optimization under uncertainty}\label{sec:setting}
In this section, we introduce the PDE-constrained OUU setting. To formulate the problem in a rigorous manner, we define the following function spaces and notation. Let $\cM$, $\cU$, $\cV$, and $\cZ$ be real, infinite-dimensional Hilbert spaces for the uncertain parameter, state (trial function), test function, and control/design variable, respectively. We denote their dual spaces as $\cM'$, $\cU'$, $\cV'$, $\cZ'$ and inner products as $\inner{\cdot}{\cdot}_{\cM}$, $\inner{\cdot}{\cdot}_{\cU}$, $\inner{\cdot}{\cdot}_{\cV}$, $\inner{\cdot}{\cdot}_{\cZ}$. Throughout, we identify each space (such as $\cM$) with its dual via the corresponding Riesz map, so that $\inner{\cdot}{\cdot}_{\cM}$ serves simultaneously as an inner product and duality pairing between that space and its dual. For ease of notation, we write $\inner{\cdot}{\cdot}$ when the pairing is clear from context.

\subsection{PDE constraint and quantity of interest}
Let $m \in \cM$ be an uncertain parameter field and $z \in \cZ$ a control/design variable.
The state $u \in \cU$ is determined implicitly by the weak-form residual
\begin{equation}\label{eq:pde}
  r(u, v, m, z) = 0 \quad \forall\, v \in \cV,
\end{equation}
where $r \colon \cU \times \cV \times \cM \times \cZ \to \R$ may be nonlinear in $u$ and $m$, but is linear in the test function $v$, as is standard for weak forms of PDEs.
For fixed $(m,z)$ we denote the solution by $u(m,z) \in \cU$.
The quantity of interest (QoI) is a scalar functional $Q \colon \cU \to \R$; the
composed parameter-to-QoI map is written $Q(m,z) := Q(u(m,z)) \in \R$.

\paragraph{Derivatives of the PDE residual and QoI}
We assume throughout that $r$ and $Q$ are sufficiently many times Fr\'{e}chet
differentiable with respect to each of their arguments.
We denote the partial Fr\'{e}chet derivatives of $r$ by
$\partial_u r$, $\partial_v r$, $\partial_m r$, $\partial_z r$, each taken with respect
to the indicated argument while all others are held fixed; for example,
$\partial_u r(u,v,m,z) \in \cU'$, $\partial_v r(u,v,m,z) \in \cV'$,
$\partial_m r(u,v,m,z) \in \cM'$, and $\partial_z r(u,v,m,z) \in \cZ'$.
For mixed second derivatives, $\partial_{xy} r$ denotes the derivative of
$\partial_x r$ with respect to the argument $y$; it maps increments in the second index
to functionals on the space of the first index, e.g.,
$\partial_{uv} r \colon \cV \to \cU'$, $\partial_{vu} r \colon \cU \to \cV'$,
$\partial_{um} r \colon \cM \to \cU'$, and $\partial_{vm} r \colon \cM \to \cV'$, and
it induces the bilinear form $(\tilde x,\tilde y)\mapsto \partial_{xy} r[\tilde y][\tilde x]$.
Third-order derivatives follow the same pattern: $\partial_{xyz} r[\tilde y, \tilde z]$
is a functional on the space of the first index, e.g.,
$\partial_{zmm} r[\psi, \psi^*] \in \cZ'$.
The derivative of the QoI is $\partial_u Q(u) \in \cU'$, with directional action
$\partial_u Q(u)[\tilde u]$ for $\tilde u \in \cU$.
\subsection{The uncertain parameter}
We model the uncertain parameter $m$ as a Gaussian random field (GRF),
one of the most widely used models of uncertain parameters in UQ
\cite{RasmussenWilliams06,Stuart10}.
All algorithms presented below require only that $m$ follows a GRF; the specific
choice of covariance is a modeling decision that does not affect the derivations.
Our presentation and derivation are carried out in the infinite-dimensional
function-space setting of $\cM$; the finite-dimensional case arising after spatial
discretization is recovered by replacing operators with matrices and inner products
with their discrete counterparts.
Under the GRF assumption, the distribution of $m$ is fully characterized by its mean
$\bar m \in \cM$ and a self-adjoint, positive-definite, trace-class covariance operator
$\cC \colon \cM' \to \cM$, following the standard convention in the infinite-dimensional literature~\cite{Stuart10}:
\begin{equation}\label{eq:param-dist}
  m \sim \nu := \cN(\bar m, \cC).
\end{equation}
A widely used choice of $\cC$ in practice is the bi-Laplacian covariance
$\cC=\mathcal{A}^{-2}$ induced by an elliptic differential operator
\begin{equation}\label{eq:spde}
  \mathcal{A} = -\gamma\Delta + \delta I,
\end{equation}
where $\gamma>0$ and $\delta>0$ control the correlation length and marginal
variance~\cite{LindgrenRueLindstroem11,VillaPetraGhattas21}.
Equipped with suitable boundary conditions on $\mathcal{A}$, this representation yields
sparse finite-element matrices and is the parameterization used throughout the
numerical experiments of \Cref{sec:experiments}.

\subsection{OUU objective}\label{sec:risk}
The OUU objective takes the form
\begin{equation}\label{eq:ouu-obj}
  J(z) := \rho\bigl(Q(u(m,z))\bigr) + P(z),
\end{equation}
where $\rho$ is a risk measure that aggregates the randomness of the QoI
$Q = Q(u(m,z))$ into a scalar, and $P\colon\cZ\to\R$ is a deterministic
regularization or penalty term (e.g., $\ell^2$-Tikhonov regularization or
indicator of bound constraints) included to ensure well-posedness.
We consider two standard choices of $\rho$.

\paragraph{Mean--variance}
The mean--variance risk measure penalizes both the expected value and the
variability of $Q$:
\begin{equation}\label{eq:meanvar}
  \rho_{\mathrm{MV}}(Q) := \E[Q] + \beta\,\Var[Q],
\end{equation}
where $\beta \ge 0$ is a risk-aversion weight.
When $\beta = 0$, \eqref{eq:meanvar} reduces to the risk-neutral objective $\E[Q]$;
larger $\beta$ increasingly penalizes variance and thus favors designs that are
robust to uncertainty.

\paragraph{Conditional value-at-risk (CVaR)}
CVaR at confidence level $\alpha\in(0,1)$ measures the expected value of $Q$
in the worst $(1-\alpha)$-fraction of scenarios, making it sensitive to
tail risk rather than average behavior.
It is defined via the Rockafellar--Uryasev representation \cite{RockafellarUryasev00}
\begin{equation}\label{eq:cvar}
  \CVaR_{\alpha}(Q) := \min_{t\in\R}\;
    t + \frac{1}{1-\alpha}\,\E\bigl[(Q - t)^{+}\bigr],
\end{equation}
where $(s)^{+} := \max(0,s)$.

\subsection{Problem statement}\label{sec:ouu}
Combining the PDE constraint \eqref{eq:pde}, the parameter distribution \eqref{eq:param-dist},
and the objective \eqref{eq:ouu-obj}, the PDE-constrained OUU problem reads
\begin{equation}\label{eq:ouu}
  \min_{z\in\cZ_{\mathrm{ad}}}\;
  J(z) = \rho\bigl(Q(u(m,z))\bigr) + P(z)
  \quad \text{s.t.} \quad
  r(u,v,m,z) = 0 \;\; \forall\,v\in\cV,
  \quad m\sim\nu,
\end{equation}
where $\cZ_{\mathrm{ad}}\subseteq\cZ$ is the admissible control set.

\paragraph{Sample average approximation (SAA)}
The traditional approach to solving \eqref{eq:ouu} is sample average approximation (SAA)~\cite{ShapiroDentchevaRuszczynski09}, which draws $N_s$ samples $m_1,\dots,m_{N_s}\sim\nu$ and replaces the risk measure by its Monte Carlo estimate:
\begin{equation}\label{eq:saa-obj}
  J(z) = \rho\bigl(Q(u(m,z))\bigr) + P(z)
  \;\approx\;
  J^{\mathrm{SAA}}(z)
  :=
  \rho^{\mathrm{MC}}\!\bigl(Q(u(m_1,z)),\dots,Q(u(m_{N_s},z))\bigr) + P(z).
\end{equation}
To compute the gradient $\nabla_z J^{\mathrm{SAA}}$ needed for optimization, one introduces Lagrange multipliers $v_i$ for each state constraint and forms the Lagrangian
\begin{equation}\label{eq:saa-lagrangian}
  \cL^{\mathrm{SAA}}
  = J^{\mathrm{SAA}}(z)
  + \sum_{i=1}^{N_s} \inner{v_i}{r(u_i, \cdot, m_i, z)},
\end{equation}
where $u_i := u(m_i, z)$ solves the PDE \eqref{eq:pde} for sample $m_i$. Setting $\partial_{u_i}\cL^{\mathrm{SAA}} = 0$ yields one adjoint solve per sample, after which $\nabla_z J^{\mathrm{SAA}} = \partial_z \cL^{\mathrm{SAA}}$ is available at negligible additional cost. The total per-iteration cost is therefore $N_s$ state solves and $N_s$ adjoint solves. Since $N_s$ must be large (often thousands) to estimate tail-sensitive measures such as CVaR accurately, this cost is prohibitive at every optimization iteration, motivating the surrogate approaches developed in the remainder of this paper.

\section{Gaussian mixture Taylor surrogates for the OUU objective}\label{sec:surrogates}
We construct surrogate approximations of the OUU objective \eqref{eq:ouu} by applying the Gaussian mixture Taylor approximation of the QoI distribution introduced in \cite{LuoChenChenGhattas24}. The resulting surrogates yield closed-form or cheaply evaluable risk-measure expressions that replace the per-sample PDE solves of SAA. We present the surrogate objectives in this section and derive their corresponding adjoint-based gradients in \Cref{sec:optimization}.

\subsection{Taylor approximation of the parameter-to-QoI map}\label{sec:single-taylor}
Taylor approximations expand the composed parameter-to-QoI map $Q(m,z) := Q(u(m,z))$ around the mean $\bar m$ of $\nu$.
Since $z$ is fixed within each optimization iteration, we write $Q(m)$ in place of $Q(m,z)$ throughout the following presentation of objective and gradient formulas.
We adopt the convention that $Q$ without arguments denotes the state-dependent functional $Q(u)$, while $Q(m)$ denotes the composed map $m \mapsto Q(u(m,z))$.
Under this notation, the linear and quadratic Taylor approximations are
\begin{align}
  Q_{\mathrm{lin}}(m) &= Q(\bar m) + \inner{Q_m(\bar m)}{m-\bar m}, \label{eq:taylor-lin}\\
  Q_{\mathrm{quad}}(m) &= Q(\bar m) + \inner{Q_m(\bar m)}{m-\bar m}
    + \tfrac12 \inner{m-\bar m}{Q_{mm}(\bar m)(m-\bar m)}, \label{eq:taylor-quad}
\end{align}
where $Q_m(\bar m) \in \cM'$ is the Fr\'{e}chet derivative of $Q$ with respect to $m$
and $Q_{mm}(\bar m) \colon \cM \to \cM'$ is the corresponding Hessian,
both evaluated at $m = \bar m$.
In high-dimensional settings, $Q_{mm}(\bar m)$ is approximated in low-rank form via
the $N$ largest-magnitude eigenpairs $\{(d_j,\psi_j)\}_{j=1}^N$ of the
covariance-preconditioned Hessian~\cite{AlexanderianPetraStadlerEtAl17,SaibabaLeeKitanidis16},
\begin{equation}\label{eq:geig-single}
  Q_{mm}(\bar m)\,\psi_j = d_j\,\cC^{-1}\psi_j,
  \qquad
  \inner{\psi_j}{\cC^{-1}\psi_j}=1,
  \qquad
  j=1,\ldots,N,
\end{equation}
which yields the bilinear approximation
\begin{equation}\label{eq:hess-lowrank}
  \inner{h}{Q_{mm}(\bar m)\,k}
  \approx
  \sum_{j=1}^{N} d_j\,\inner{\cC^{-1}\psi_j}{h}\,\inner{\cC^{-1}\psi_j}{k}
  \qquad \forall\, h,k\in\cM.
\end{equation}
This approximation reduces the cost of computing $Q(m)$ for many $m$ samples to a single (possibly nonlinear) state solve at $\bar m$, an
adjoint solve for $Q_m(\bar m)$, and a number of Hessian actions (each requiring two linearized PDE solves) proportional to $N$ for the low-rank approximation of $Q_{mm}(\bar m)$. As a result, Taylor approximation can be used to build powerful surrogate-based optimization algorithms for OUU problems. However, the accuracy of these surrogates is inherently local because the truncation
error for Taylor approximation grows with both the deviation $\norm{m - \bar m}_\cM$ from the expansion point and the magnitude of the neglected higher-order derivatives of $Q$. 

\subsection{Gaussian Mixture Taylor approximation}
To overcome the locality limitation of Taylor approximation, a Gaussian mixture splitting of the parameter distribution and local Taylor approximation are combined, resulting in the Gaussian mixture Taylor approximation \cite{LuoChenChenGhattas24}. This improves the accuracy of the Taylor approximation.

\subsubsection{Gaussian mixture approximation of the parameter distribution along a single direction}
\label{sec:mixture-construct}
The Gaussian mixture Taylor approximation starts by splitting the parameter distribution into components whose variance is reduced along a given direction. Given a direction $\psi\in\cM$, the distribution $\nu$ is approximated by a mixture of Gaussians
\begin{equation}\label{eq:mixture}
  \nu
  \approx
  \nu_{\mathrm{mix}}
  :=
  \sum_{i=1}^{N_{\mathrm{mix}}} w_i\,\cN(\bar m_i,\cC_i). 
\end{equation}
Here the weights $w_i\ge 0$ are determined by fitting a univariate Gaussian
mixture model with means $\mu_i$ and a common variance $\sigma^2<1$ to the standard normal:
\begin{equation}\label{eq:1d-mixture}
  \cN(0,1) \approx \sum_{i=1}^{N_{\mathrm{mix}}} w_i\,\cN(\mu_i,\sigma^2).
\end{equation}
The component means $\bar m_i$ and covariances $\cC_i$ are given by
\begin{align}\label{eq:mixture-components}
  \bar m_i
  &= \bar m
     + \mu_i\,\inner{\psi}{\cC^{-1}\psi}^{-1/2}\,\psi, \\
  \cC_i
  &= \cC
     + (\sigma^2-1)\,\inner{\psi}{\cC^{-1}\psi}^{-1}
       (\psi\otimes\psi), \notag
\end{align}
where the outer product $\psi\otimes\psi \colon \cM \to \cM$ is defined through
the inner product of $\cM$ by $(\psi\otimes\psi)\,h := \inner{\psi}{h}\,\psi$ for
all $h\in\cM$, so that $\cC_i$ remains a self-adjoint operator on $\cM$.
In this work, we use the precomputed univariate splitting parameters
$(w_i,\mu_i,\sigma^2)$ from \cite{VittaldevRussell16}. There the common
component variance is held fixed by a rule in $N_{\mathrm{mix}}$, and the
symmetric weights and antisymmetric means are chosen to minimize the $L^2$
distance to $\cN(0,1)$. We use their Rule~1, $\sigma^2=1/N_{\mathrm{mix}}$,
which provides odd $N_{\mathrm{mix}}$ up to $39$. The parameters for
$N_{\mathrm{mix}}=11$, used in the numerical experiments, are listed in
\Cref{sm:tab-split-nmix11}.
With as few as $N_{\mathrm{mix}}=9$ components, the $L^2$ distance between the
mixture and $\cN(0,1)$ is already below $10^{-6}$ \cite{VittaldevRussell16}.
Importantly, the total variation approximation error is independent of the discretization of the Gaussian random field, making the method scalable to high-dimensional problems \cite{LuoChenChenGhattas24}. 

\paragraph{Direction selection}
The direction $\psi$ determines where the variance of each mixture component is
reduced. We consider two directions: the KLE direction and the HEP direction.
The KLE direction is the dominant Karhunen--Lo\`eve eigenvector of $\cC$,
targeting the largest-variance direction of $\nu$; it is obtained as the
leading solution to
\begin{equation}\label{eq:kle-dir}
  \cC\,\psi_{\rm KLE} = \lambda_{\rm KLE}\,\psi_{\rm KLE}.
\end{equation}
The HEP direction targets the direction of largest QoI nonlinearity as seen
through $\nu$; it is the dominant solution to the generalized eigenvalue
problem (GEP)
\begin{equation}\label{eq:hep-dir}
  Q_{mm}(\bar m)\,\psi_{\rm HEP}
  = \lambda_{\rm HEP}\,\cC^{-1}\psi_{\rm HEP}.
\end{equation}
Both directions are computed matrix-free via the randomized double-pass
generalized eigensolver~\cite{ChenVillaGhattas19, SaibabaLeeKitanidis16}
(see also \Cref{sm:mv-grad} for details of this solver).

\subsubsection{Local Taylor approximation}
\label{sec:mixture-risk}
Given the mixture \eqref{eq:mixture}, instead of expanding around a global mean $\bar{m}$, we perform Taylor expansion around each component mean $\bar m_i$:
\begin{equation}\label{eq:component-taylor}
\begin{aligned}
  & Q_{\mathrm{lin},i}(m)
  :=
  Q(\bar m_i) + \inner{Q_m(\bar m_i)}{m-\bar m_i},
  \\
  & Q_{\mathrm{quad},i}(m)
  :=
  Q_{\mathrm{lin},i}(m)
  + \tfrac12 \inner{m-\bar m_i}{Q_{mm}(\bar m_i)(m-\bar m_i)}.
\end{aligned}
\end{equation}
Combined with a component-wise sampling procedure specific to Gaussian mixture models, i.e., drawing a component index $i$
with probability $w_i$, sampling $m\sim\cN(\bar m_i,\cC_i)$, and evaluating $Q_{\bullet,i}(m)$, these surrogates provide approximate samples of the QoI under the original parameter distribution $\nu$, whose accuracy is governed by the Taylor truncation error within each component and by the error of the mixture approximation~\eqref{eq:mixture}.

\subsubsection{Statistics of the mixture surrogates}
\label{sec:linear-stats}
Under the distribution approximation \eqref{eq:mixture} and the local Taylor approximation \eqref{eq:component-taylor}, the following closed-form formulas for the approximate expectation and variance are derived in \cite{LuoChenChenGhattas24}. Let $s_i^2 := \inner{Q_m(\bar m_i)}{\cC_i Q_m(\bar m_i)}$. Then the mixture linear approximation (local Taylor expansion truncated to the first-order term in $m - \bar{m}_i$) of the expectation and variance of the QoI is
\begin{align}
  \E_{\nu_{\mathrm{mix}}}[Q_{\mathrm{lin}}]
  &=
  \sum_{i=1}^{N_{\mathrm{mix}}} w_i\,Q(\bar m_i),
  \label{eq:mix-mean-lin}\\
  \Var_{\nu_{\mathrm{mix}}}[Q_{\mathrm{lin}}]
  &=
  \sum_{i=1}^{N_{\mathrm{mix}}} w_i
  \Bigl(Q(\bar m_i)^2 + \inner{Q_m(\bar m_i)}{\cC_i Q_m(\bar m_i)}\Bigr)
  -
  \Bigl(\sum_{i=1}^{N_{\mathrm{mix}}} w_i Q(\bar m_i)\Bigr)^2.
  \label{eq:mix-var-lin}
\end{align}

The mixture quadratic approximation of the QoI expectation and variance is
\begin{align}
  \E_{\nu_{\mathrm{mix}}}[Q_{\mathrm{quad}}]
  &=
  \sum_{i=1}^{N_{\mathrm{mix}}} w_i
  \Bigl(Q(\bar m_i) + \tfrac{1}{2}\sum_{j=1}^{N} d_{i,j}\Bigr),
  \label{eq:mix-mean-quad}\\
  \Var_{\nu_{\mathrm{mix}}}[Q_{\mathrm{quad}}]
  &=
  \sum_{i=1}^{N_{\mathrm{mix}}} w_i
  \Bigl(\bigl(Q(\bar m_i)+\tfrac{1}{2}{\textstyle\sum_{j=1}^{N} d_{i,j}}\bigr)^2
    + \inner{Q_m(\bar m_i)}{\cC_i Q_m(\bar m_i)}
    + \tfrac{1}{2}\sum_{j=1}^{N} d_{i,j}^2\Bigr)
  \notag\\
  &\quad
  -
  \Bigl(\sum_{i=1}^{N_{\mathrm{mix}}} w_i
\bigl(Q(\bar m_i)+\tfrac{1}{2}{\textstyle\sum_{j=1}^{N}d_{i,j}}\bigr)\Bigr)^2.
  \label{eq:mix-var-quad}
\end{align}

Here $d_{i,j}$ are eigenvalues of the symmetrized preconditioned Hessian
$\cC_i^{1/2}Q_{mm}(\bar m_i)\cC_i^{1/2}$, ordered in $j$ by decreasing
magnitude $|d_{i,1}|\ge |d_{i,2}|\ge\cdots$. Those eigenvalues are computed in a similar manner to the KLE and HEP directions, whose details are presented in \Cref{sm:mv-grad}. We retain the $N$ largest eigenvalues for approximation of the trace of the preconditioned Hessian. This approximation is more accurate when the Hessian spectrum decays rapidly, which is often the case for elliptic and parabolic systems \cite{AlexanderianPetraStadlerEtAl17}.

For the CVaR of the QoI, the mixture linear approximation can be evaluated semi-analytically in two steps.
First, we compute VaR $t^*$ by solving the scalar equation
\begin{equation}\label{eq:var-mix-lin}
  \sum_{i=1}^{N_{\mathrm{mix}}} w_i\,
  \Phi\!\left(\frac{t^* - Q(\bar m_i)}{s_i}\right) = \alpha,
\end{equation}
whose left-hand side is strictly increasing in $t^*$; we use
one-dimensional root finding (e.g., Brent's method \cite{Brent73}).
Second, applying the Rockafellar--Uryasev representation \eqref{eq:cvar} at
the VaR $t^*$ and using the closed-form Gaussian tail expectation
\[
  \E[(X-t)^+]
  =
  s\,\phi\!\biggl(\frac{t-\mu}{s}\biggr)
  + (\mu-t)\biggl(1-\Phi\!\biggl(\frac{t-\mu}{s}\biggr)\biggr)
\]
for $X\sim\cN(\mu,s^2)$ yields
\begin{equation}\label{eq:mix-cvar-lin}
\begin{aligned}
  \CVaR_{\alpha,\nu_{\mathrm{mix}}}\!\bigl[Q_{\mathrm{lin}}\bigr]
  &=
  t^*
  +
  \sum_{i=1}^{N_{\mathrm{mix}}} \frac{w_i}{1-\alpha}
  \Biggl[
    s_i\,\phi\!\biggl(\frac{t^* - Q(\bar m_i)}{s_i}\biggr)
  \\
  &\quad
    + \bigl(Q(\bar m_i) - t^*\bigr)
      \biggl(1-\Phi\!\biggl(\frac{t^* - Q(\bar m_i)}{s_i}\biggr)\biggr)
  \Biggr],
\end{aligned}
\end{equation}
where $\phi$ and $\Phi$ denote the standard normal PDF and CDF.

For the mixture quadratic approximation, the approximated QoI distribution is non-Gaussian, so
no closed-form CVaR expression is available.  Using the Rockafellar--Uryasev representation, the
mixture quadratic CVaR is estimated via Monte Carlo sampling from each component:
\begin{equation}\label{eq:mix-cvar-quad}
  \CVaR_\alpha\!\left[Q_{\mathrm{quad}}^{\mathrm{mix}}\right]
  \approx
  \min_{t\in\R}\;
  t
  +
  \sum_{i=1}^{N_{\mathrm{mix}}} \frac{w_i}{(1-\alpha)K_i}
  \sum_{k=1}^{K_i}
  \Bigl(Q_{\mathrm{quad},i}^{(k)} - t\Bigr)^+,
\end{equation}
where
$Q_{\mathrm{quad},i}^{(k)}:=Q_{\mathrm{quad},i}(m_i^{(k)})$ is computed using the quadratic approximation \eqref{eq:component-taylor} with the low-rank Hessian \eqref{eq:hess-lowrank} at each component $(\bar m_i,\cC_i)$, and with $m_i^{(k)}$ sampled from $\cN(\bar m_i,\cC_i)$. Here the number of samples $K_i$ for component $i$ controls the Monte Carlo error of the CVaR estimate; see the guidance after \eqref{eq:cvar-quad-obj}. 

\subsection{Approximate OUU objectives}\label{sec:approx-obj}
Based on the mixture approximation of the QoI statistics introduced in the previous section, we propose surrogate models for the OUU problem \eqref{eq:ouu}. We apply the Gaussian mixture Taylor approximation to both the mean--variance and the CVaR objectives and consider both linear and quadratic approximations.

Let $\bar Q_i := Q(u(\bar m_i))$,
$s_i^2 := \inner{Q_m(\bar m_i)}{\cC_i Q_m(\bar m_i)}$,
and $\mu_i^{\mathrm{quad}} := \bar Q_i + \tfrac{1}{2}\sum_{j=1}^{N}d_{i,j}$. The mixture linear surrogate for the mean--variance objective (based on the mixture linear approximation of the QoI expectation and variance) is given by
\begin{equation}\label{eq:mv-lin-obj}
  J_{\mathrm{lin}}^{\mathrm{MV}}(z)
  =
  \sum_{i=1}^{N_{\mathrm{mix}}} w_i \bar Q_i
  +
  \beta\!\left[
    \sum_{i=1}^{N_{\mathrm{mix}}} w_i\!\left(\bar Q_i^2 + s_i^2\right)
    -
    \Bigl(\sum_{i=1}^{N_{\mathrm{mix}}} w_i \bar Q_i\Bigr)^{\!2}
  \right]
  +
  P(z).
\end{equation}

The mixture quadratic surrogate for the mean--variance objective is given by
\begin{equation}\label{eq:mv-quad-obj}
  J_{\mathrm{quad}}^{\mathrm{MV}}(z)
  =
  \sum_{i=1}^{N_{\mathrm{mix}}} w_i \mu_i^{\mathrm{quad}}
  +
  \beta\!\left[
    \sum_{i=1}^{N_{\mathrm{mix}}} w_i\!\left((\mu_i^{\mathrm{quad}})^2
      + s_i^2 + \tfrac{1}{2}\sum_{j=1}^{N} d_{i,j}^2\right)
    -
    \Bigl(\sum_{i=1}^{N_{\mathrm{mix}}} w_i \mu_i^{\mathrm{quad}}\Bigr)^{\!2}
  \right]
  +
  P(z).
\end{equation}

The mixture linear surrogate for the CVaR objective is given by
\begin{equation}\label{eq:cvar-lin-obj}
\begin{aligned}
  J_{\mathrm{lin}}^{\mathrm{CVaR}}(z)
  &=
  t^*
  +
  \sum_{i=1}^{N_{\mathrm{mix}}} \frac{w_i}{1-\alpha}
  \Biggl[
    s_i\,\phi\!\biggl(\frac{t^* - \bar Q_i}{s_i}\biggr)
  \\
  &\quad
    + \bigl(\bar Q_i - t^*\bigr)
      \biggl(1-\Phi\!\biggl(\frac{t^* - \bar Q_i}{s_i}\biggr)\biggr)
  \Biggr]
  +
  P(z),
\end{aligned}
\end{equation}
where the VaR $t^* = t^*(z)$ solves the scalar equation
\eqref{eq:var-mix-lin} 
and $\phi$, $\Phi$ are the standard normal PDF and CDF as in
\eqref{eq:mix-cvar-lin}.

Finally, the mixture quadratic surrogate for CVaR is defined as
\[
  J_{\mathrm{quad}}^{\mathrm{CVaR}}(z) := \min_{t\in\R}\; \hat{J}_{\mathrm{quad}}^{\mathrm{CVaR}}(z,t),
\]
which approximates the sample estimate \eqref{eq:mix-cvar-quad} plus $P(z)$ up to the
error of the smoothing introduced below, where
\begin{equation}\label{eq:cvar-quad-obj}
  \hat{J}_{\mathrm{quad}}^{\mathrm{CVaR}}(z,t)
  :=
  t
  +
  \sum_{i=1}^{N_{\mathrm{mix}}} \frac{w_i}{(1-\alpha)K_i}
  \sum_{k=1}^{K_i}
  \Bigl(Q_{\mathrm{quad},i}^{(k)} - t\Bigr)_\varepsilon^+
  +
  P(z),
\end{equation}
In the optimization we treat $(z,t)$ as an augmented variable and update the pair jointly.

Here $Q_{\mathrm{quad},i}^{(k)} := Q_{\mathrm{quad},i}(m_i^{(k)})$ is evaluated using
\eqref{eq:component-taylor} with the low-rank Hessian \eqref{eq:hess-lowrank} at each
component $(\bar m_i,\cC_i)$, with
$m_i^{(k)} \overset{\text{i.i.d.}}{\sim} \cN(\bar m_i,\cC_i)$, and
$(x)_\varepsilon^+$ is a smooth $C^2$ approximation of $(x)^+ = \max(x,0)$
introduced to enable gradient computation, since $(x)^+$ is not differentiable
at $x=0$. In particular, we choose
\begin{equation}\label{eq:smooth-plus}
  (x)_\varepsilon^+
  :=
  \begin{cases}
    0, & x \le 0,\\[4pt]
    \dfrac{x^3}{\varepsilon^2} - \dfrac{x^4}{2\varepsilon^3}, & 0 < x < \varepsilon,\\[6pt]
    x - \dfrac{\varepsilon}{2}, & x \ge \varepsilon,
  \end{cases}
\end{equation}
with smoothing parameter $\varepsilon>0$, satisfying $0\le (x)^+-(x)_\varepsilon^+\le\varepsilon/2$, so that $(x)_\varepsilon^+\to(x)^+$ uniformly as $\varepsilon\to 0$. Unlike the mean--variance surrogates, the CVaR surrogates are no longer closed-form, requiring root finding for estimating VaR and explicit sampling from the GRF for the conditional expectation of the mixture quadratic surrogate. However, the cost of these operations is negligible.  The root finding is only one-dimensional, and the samples
$Q_{\mathrm{quad},i}^{(k)}$ for the quadratic surrogate are evaluated on the cheap algebraic surrogate obtained from \eqref{eq:component-taylor} and \eqref{eq:hess-lowrank} without any further PDE solve, allowing us to choose $K_i$ large (e.g., $10^3$--$10^4$) for accurate tail estimation.

In total, evaluating the four surrogate objectives requires $N_{\mathrm{mix}}$ nonlinear state solves at the component means $\{\bar m_i\}$, replacing the $N_s\gg N_{\mathrm{mix}}$ nonlinear solves
of SAA, where $N_s$ is the number of Monte Carlo samples taken from the parameter GRF; the surrogates additionally require one adjoint solve per component and, for the quadratic surrogates, the linearized solves of the eigensolver. The gradient computation required for optimization, which involves both these state solves and adjoint-based linear solves, is presented in \Cref{sec:optimization}, and the resulting solve counts are summarized in \Cref{tab:work-mv}.

\section{Gradient-based optimization}\label{sec:optimization}
Having presented the four surrogate objectives in \Cref{sec:approx-obj}, we now develop a gradient-based algorithm for solving the OUU problem \eqref{eq:ouu}. We begin by forming the Lagrangians of the mean--variance and CVaR surrogates and stating the resulting gradient formulas. The formula for determining the multipliers are derived in \Cref{sm:mv-grad,sm:cvar-grad}.
Then, we present the gradient-based optimization algorithm in \Cref{sec:algorithm} and its cost in \Cref{sec:costmodel}.

\subsection{Adjoint-based gradient computation}\label{sec:lagrangian-grad}

To compute the gradients of mixture Taylor objectives, we adopt the adjoint method.
While the sensitivity method needs to solve the linearized state equation corresponding to each parameter direction $\delta m$ and compute $\inner{Q_m(\bar m_i)}{\delta m}$, the adjoint method requires only a single adjoint solve, making it scalable to high-dimensional $\cM$.

For each component $i$, we write
\begin{equation}\label{eq:component-residual}
  \bar r_i := r(u_i, v_i, \bar m_i, z),
  \qquad
  \bar Q_i := Q(u_i(\bar m_i,z)),
\end{equation}
and understand all partial derivatives of $\bar r_i$ and $\bar Q_i$ to be
evaluated at $(u_i, v_i, \bar m_i, z)$. The main point of the adjoint method is to replace expensive computation of ${Q_m(\bar m_i)}$ by direct differentiation of $r(u, v, m, z)$.

First, the linearization of the PDE $\bar r_i = 0$ gives the relation between a parameter perturbation $\delta m \in \cM$ and the induced state perturbation $\delta u_i\in\cU$.
\begin{equation}\label{eq:linearized-state}
  \inner{\partial_u \bar r_i}{\delta u_i} + \inner{\partial_m \bar r_i}{\delta m} = 0. 
\end{equation}
Then, by the chain rule, the corresponding perturbation on the QoI is $\inner{Q_m(\bar m_i)}{\delta m} = \inner{\partial_u\bar Q_i}{\delta u_i}$. Next, we introduce the adjoint equation. When the adjoint $v_i$ satisfies
\begin{equation*}
  \inner{u_i^*}{\partial_u \bar r_i + \partial_u \bar Q_i} = 0
  \qquad \forall u_i^* \in \cU,
\end{equation*}
we have
$\inner{\partial_u\bar r_i}{\delta u_i} = -\inner{\partial_u\bar Q_i}{\delta u_i}$
for all $\delta u_i$, so that
\begin{equation}\label{eq:adjoint-identity}
  \inner{Q_m(\bar m_i)}{\delta m}
  = \inner{\partial_u\bar Q_i}{\delta u_i}
  = -\inner{\partial_u\bar r_i}{\delta u_i}
  = \inner{\partial_m\bar r_i}{\delta m}
  \quad \forall \delta m\in\cM.
\end{equation}
Now, $Q_m(\bar m_i)$ can be replaced by $\partial_m\bar r_i$, which is directly computable. The two constraints required for such replacement are the state equation
\begin{equation}\label{eq:state-generic}
  \inner{v_i^*}{\partial_v \bar r_i}
  = r(u_i,\, v_i^*,\, \bar m_i,\, z) = 0
  \quad \forall v_i^* \in \cV 
\end{equation}
and the adjoint equation
\begin{equation}\label{eq:adjoint-generic}
  \inner{u_i^*}{\partial_u \bar r_i + \partial_u \bar Q_i} = 0
  \quad \forall u_i^* \in \cU, 
\end{equation}
which are solved for the states $u_i$ and the adjoints $v_i$, respectively.

This adjoint construction is equivalent to a Lagrangian formulation.
Specifically, we append \eqref{eq:state-generic},
\eqref{eq:adjoint-generic}, and any additional constraints to the objective through Lagrange multipliers, forming a Lagrangian, and taking its partial derivative with respect to $z$ (and auxiliary variable $t$ for the CVaR surrogates) at a stationary point.

\subsection{\texorpdfstring{$z$}{z}-gradient for mixture linear surrogates of the mean--variance objective}
\label{sec:grad-mv-lin}
For the mixture linear mean--variance objective $J_{\mathrm{lin}}^{\mathrm{MV}}(z)$ in \eqref{eq:mv-lin-obj}, we form the Lagrangian by appending the state and adjoint constraints \eqref{eq:state-generic}--\eqref{eq:adjoint-generic} weighted by the mixture weights $w_i$:
\begin{equation}\label{eq:lag-mv-lin}
  \cL_{\mathrm{lin}}^{\mathrm{MV}}\bigl(\{u_i\},\{v_i\},\{u_i^*\},\{v_i^*\}\bigr)
  = J_{\mathrm{lin}}^{\mathrm{MV}}(z)
  + \sum_{i=1}^{N_{\mathrm{mix}}} w_i \inner{v_i^*}{\partial_v \bar r_i}
  + \sum_{i=1}^{N_{\mathrm{mix}}} w_i \inner{u_i^*}{\partial_u \bar r_i + \partial_u \bar Q_i}.
\end{equation}
Setting the variations of \eqref{eq:lag-mv-lin} with respect to the multipliers $\{u_i^*\}$ and $\{v_i^*\}$ to zero recovers the component state and adjoint equations, which are solved for $u_i$ and $v_i$. Setting the variations with respect to $v_i$ and $u_i$ to zero determines the multipliers $u_i^*$ and $v_i^*$. These equations are recorded in \Cref{sm:mv-grad}. With the states, adjoints, and multipliers in hand, the control gradient is the
partial derivative of the Lagrangian with respect to $z$,
\begin{equation}\label{eq:zgrad-mv-lin}
  \inner{\tilde z}{D_z J_{\mathrm{lin}}^{\mathrm{MV}}}
  = \inner{\tilde z}{\partial_z P(z)}
  + 2\beta \sum_{i=1}^{N_{\mathrm{mix}}} w_i \inner{\tilde z}{\partial_{zm}\bar r_i\,(\cC_i \partial_m \bar r_i)}
  + \sum_{i=1}^{N_{\mathrm{mix}}} w_i \inner{\tilde z}{\partial_{zv}\bar r_i\, v_i^* + \partial_{zu}\bar r_i\, u_i^*}.
\end{equation}
Evaluating \eqref{eq:zgrad-mv-lin} requires solving $N_{\mathrm{mix}}$ nonlinear
state equations \eqref{eq:state-mv-lin} together with $3N_{\mathrm{mix}}$ linear
equations \eqref{eq:adj-mv-lin}, \eqref{eq:ustar-mv-lin}, and
\eqref{eq:vstar-mv-lin}.

\subsection{\texorpdfstring{$z$}{z}-gradient for mixture quadratic surrogates of the mean--variance objective}
\label{sec:grad-mv-quad}
For the mixture quadratic mean--variance objective \eqref{eq:mv-quad-obj}, the $N$
largest-magnitude eigenpairs $\{(d_{i,j},\psi_{ij})\}_{j=1}^N$ of the covariance-preconditioned
Hessian are defined as the solutions to the generalized eigenvalue problem (GEP)
\begin{equation}\label{eq:geig-mv-quad}
  Q_{mm}(\bar m_i)\,\psi_{ij} = d_{i,j}\,\cC_i^{-1}\psi_{ij},
  \qquad \inner{\psi_{ij}}{\cC_i^{-1}\psi_{ij}} = 1,
  \qquad j=1,\ldots,N,
\end{equation}
ordered by decreasing eigenvalue magnitude, $|d_{i,1}|\ge|d_{i,2}|\ge\cdots\ge|d_{i,N}|$.
These eigenvalues coincide with those of $\cC_i^{1/2}Q_{mm}(\bar m_i)\cC_i^{1/2}$
introduced in \Cref{sec:linear-stats}.
Introducing multipliers
$\{u_i^*\},\{v_i^*\}$ for the state and adjoint constraints, $\{\psi_{ij}^*\}$ for
the eigenvalue constraint, $\{d_{i,j}^*\}$ for the normalization constraint, and
$\{\hat u_{ij}^*\},\{\hat v_{ij}^*\}$ for the incremental state/adjoint
constraints, the Lagrangian reads
\begin{equation}\label{eq:lag-mv-quad}
\begin{aligned}
  &\cL_{\mathrm{quad}}^{\mathrm{MV}}\bigl(
    \{u_i\},\{v_i\},\{d_{i,j}\},\{\psi_{ij}\},\{\hat u_{ij}\},\{\hat v_{ij}\},
    \{u_i^*\},\{v_i^*\},\{d_{i,j}^*\},\{\psi_{ij}^*\},\{\hat u_{ij}^*\},\{\hat v_{ij}^*\}
  \bigr)
  \\
  &\quad=\ J_{\mathrm{quad}}^{\mathrm{MV}}(z)
  + \sum_{i=1}^{N_{\mathrm{mix}}} w_i \inner{v_i^*}{\partial_v \bar r_i}
  + \sum_{i=1}^{N_{\mathrm{mix}}} w_i \inner{u_i^*}{\partial_u \bar r_i + \partial_u \bar Q_i}
  \\
  & + \sum_{i=1}^{N_{\mathrm{mix}}} w_i \sum_{j=1}^{N} \inner{\psi_{ij}^*}{\bigl(Q_{mm}(\bar m_i) - d_{i,j}\cC_i^{-1}\bigr)\psi_{ij}}
  + \sum_{i=1}^{N_{\mathrm{mix}}} w_i \sum_{j=1}^{N} d_{i,j}^*\bigl(\inner{\psi_{ij}}{\cC_i^{-1}\psi_{ij}} - 1\bigr)
  \\
  & + \sum_{i=1}^{N_{\mathrm{mix}}} w_i \sum_{j=1}^{N} \inner{\hat v_{ij}^*}{\partial_{vu}\bar r_i\,\hat u_{ij} + \partial_{vm}\bar r_i\,\psi_{ij}}
  \\
  & + \sum_{i=1}^{N_{\mathrm{mix}}} w_i \sum_{j=1}^{N} \inner{\hat u_{ij}^*}{\partial_{uv}\bar r_i\,\hat v_{ij} + \bigl(\partial_{uu}\bar r_i + \partial_{uu}\bar Q_i\bigr)\hat u_{ij} + \partial_{um}\bar r_i\,\psi_{ij}}.
\end{aligned}
\end{equation}
Here the incremental state and incremental adjoint constraints are needed for a matrix-free computation of the Hessian action $\inner{\psi_{ij}^*}{Q_{mm}(\bar m_i)\,\psi_{ij}}$. Similar to the adjoint trick mentioned in \Cref{sec:lagrangian-grad}, when the incremental state and adjoint equations hold, we have 
\begin{equation}\label{eq:hess-action-mv-quad}
  \inner{\psi_{ij}^*}{Q_{mm}(\bar m_i)\,\psi_{ij}}
  = \inner{\psi_{ij}^*}{\partial_{mm}\bar r_i\,\psi_{ij} + \partial_{mu}\bar r_i\,\hat u_{ij} + \partial_{mv}\bar r_i\,\hat v_{ij}},
\end{equation}

To compute the $z$-gradient, we set the variations of \eqref{eq:lag-mv-quad} with respect to the state and adjoint multipliers $\{u_i^*\}$ and $\{v_i^*\}$ to zero, recovering the state and adjoint equations for $u_i$ and $v_i$; we solve the GEP \eqref{eq:geig-mv-quad} for the eigenpairs $(d_{i,j},\psi_{ij})$ together with the incremental fields $(\hat u_{ij},\hat v_{ij})$; and we set the variations with respect to $d_{i,j}$, $\psi_{ij}$, $\hat v_{ij}$, $\hat u_{ij}$, $v_i$, and $u_i$ to zero to obtain the multipliers $\psi_{ij}^*$, $\hat u_{ij}^*$, $\hat v_{ij}^*$, $u_i^*$, and $v_i^*$. These steps are derived in \Cref{sm:mv-grad}. The control gradient is then
\begin{equation}\label{eq:zgrad-mv-quad}
\begin{aligned}
  \inner{\tilde z}{D_z J_{\mathrm{quad}}^{\mathrm{MV}}}
  =\ & \inner{\tilde z}{\partial_z P(z)}
  + 2\beta \sum_{i=1}^{N_{\mathrm{mix}}} w_i \inner{\tilde z}{\partial_{zm}\bar r_i\,(\cC_i \partial_m \bar r_i)}
  + \sum_{i=1}^{N_{\mathrm{mix}}} w_i \inner{\tilde z}{\partial_{zv}\bar r_i\, v_i^* + \partial_{zu}\bar r_i\, u_i^*}
  \\
  & + \sum_{i=1}^{N_{\mathrm{mix}}} w_i \sum_{j=1}^{N} \inner{\tilde z}{\partial_{zmm}\bar r_i\,\psi_{ij}\psi_{ij}^* + \partial_{zmu}\bar r_i\,\hat u_{ij}\psi_{ij}^* + \partial_{zmv}\bar r_i\,\hat v_{ij}\psi_{ij}^*}
  \\
  & + \sum_{i=1}^{N_{\mathrm{mix}}} w_i \sum_{j=1}^{N} \inner{\tilde z}{\partial_{zvu}\bar r_i\,\hat u_{ij}\hat v_{ij}^* + \partial_{zvm}\bar r_i\,\psi_{ij}\hat v_{ij}^*}
  \\
  & + \sum_{i=1}^{N_{\mathrm{mix}}} w_i \sum_{j=1}^{N} \inner{\tilde z}{\partial_{zuu}\bar r_i\,\hat u_{ij}\hat u_{ij}^* + \partial_{zum}\bar r_i\,\psi_{ij}\hat u_{ij}^* + \partial_{zuv}\bar r_i\,\hat v_{ij}\hat u_{ij}^*}.
\end{aligned}
\end{equation}
In total, evaluating the objective and gradient requires $N_{\mathrm{mix}}$ nonlinear
state solves and, per component, one adjoint solve, $2(N+p)$ incremental state and
$2(N+p)$ incremental adjoint solves for the randomized GEP, $N$ incremental state
and $N$ incremental adjoint solves for the Hessian action on the retained
eigenvectors, and two additional linear solves for the multipliers $u_i^*$ and
$v_i^*$.  The full procedure is summarized in \Cref{alg:mv-quad-grad}.

\subsection{Gradients of the CVaR surrogates}\label{sec:grad-cvar-summary}
The adjoint-based $z$-gradients of the mixture linear and quadratic CVaR surrogates, together with the $t$-gradient of the quadratic CVaR objective, are derived in \Cref{sm:cvar-grad}; we record the Lagrangians and the resulting gradient formulas here.
For the mixture linear surrogate~\eqref{eq:cvar-lin-obj}, the VaR $t^*$ depends on $z$ only implicitly through~\eqref{eq:var-mix-lin}, and its derivative does not enter the gradient because the partial derivative of~\eqref{eq:cvar-lin-obj} with respect to $t^*$ vanishes at the solution of~\eqref{eq:var-mix-lin}. Like the surrogate itself, the gradient requires $s_i>0$. With the state and adjoint constraints appended through multipliers $\{u_i^*\},\{v_i^*\}$, the Lagrangian is
\begin{equation}\label{eq:lag-cvar-lin}
  \cL_{\mathrm{lin}}^{\mathrm{CVaR}}\bigl(\{u_i\},\{v_i\},\{u_i^*\},\{v_i^*\}\bigr)
  = J_{\mathrm{lin}}^{\mathrm{CVaR}}(z)
  + \sum_{i=1}^{N_{\mathrm{mix}}} w_i \inner{v_i^*}{\partial_v \bar r_i}
  + \sum_{i=1}^{N_{\mathrm{mix}}} w_i \inner{u_i^*}{\partial_u \bar r_i + \partial_u \bar Q_i}.
\end{equation}
Setting the variations of \eqref{eq:lag-cvar-lin} with respect to the multipliers $\{u_i^*\}$ and $\{v_i^*\}$ to zero recovers the state and adjoint equations for $u_i$ and $v_i$. Setting the variations with respect to $v_i$ and $u_i$ to zero determines $u_i^*$ and $v_i^*$ (\Cref{sm:cvar-grad}). The control gradient is
\begin{equation}\label{eq:zgrad-cvar-lin}
\begin{aligned}
  \inner{\tilde z}{D_z J_{\mathrm{lin}}^{\mathrm{CVaR}}}
  &= \sum_{i=1}^{N_{\mathrm{mix}}} w_i
  \frac{\phi\!\left(\frac{t^*-\bar Q_i}{s_i}\right)}{(1-\alpha)\,s_i}
  \inner{\tilde z}{\partial_{zm}\bar r_i\,(\cC_i \partial_m \bar r_i)}
  \\
  &\quad
  + \sum_{i=1}^{N_{\mathrm{mix}}} w_i \inner{\tilde z}{\partial_{zv}\bar r_i\, v_i^* + \partial_{zu}\bar r_i\, u_i^*}
  + \inner{\tilde z}{\partial_z P(z)}.
\end{aligned}
\end{equation}

For the mixture quadratic surrogate~\eqref{eq:cvar-quad-obj}, introducing multipliers as in \Cref{sec:grad-mv-quad}, the Lagrangian is
\begin{equation}\label{eq:lag-cvar-quad}
\begin{aligned}
  &\cL_{\mathrm{quad}}^{\mathrm{CVaR}}\bigl(
    \{u_i\},\{v_i\},\{d_{i,j}\},\{\psi_{ij}\},\{\hat u_{ij}\},\{\hat v_{ij}\},
    \{u_i^*\},\{v_i^*\},\{d_{i,j}^*\},\{\psi_{ij}^*\},\{\hat u_{ij}^*\},\{\hat v_{ij}^*\}
  \bigr)
  \\
  &\quad=\ \hat{J}_{\mathrm{quad}}^{\mathrm{CVaR}}(z,t)
  + \sum_{i=1}^{N_{\mathrm{mix}}} w_i \inner{v_i^*}{\partial_v \bar r_i}
  + \sum_{i=1}^{N_{\mathrm{mix}}} w_i \inner{u_i^*}{\partial_u \bar r_i + \partial_u \bar Q_i}
  \\
  & + \sum_{i=1}^{N_{\mathrm{mix}}} w_i \sum_{j=1}^{N} \inner{\psi_{ij}^*}{\bigl(Q_{mm}(\bar m_i) - d_{i,j}\cC_i^{-1}\bigr)\psi_{ij}}
  + \sum_{i=1}^{N_{\mathrm{mix}}} w_i \sum_{j=1}^{N} d_{i,j}^*\bigl(\inner{\psi_{ij}}{\cC_i^{-1}\psi_{ij}} - 1\bigr)
  \\
  & + \sum_{i=1}^{N_{\mathrm{mix}}} w_i \sum_{j=1}^{N} \inner{\hat v_{ij}^*}{\partial_{vu}\bar r_i\,\hat u_{ij} + \partial_{vm}\bar r_i\,\psi_{ij}}
  \\
  & + \sum_{i=1}^{N_{\mathrm{mix}}} w_i \sum_{j=1}^{N} \inner{\hat u_{ij}^*}{\partial_{uv}\bar r_i\,\hat v_{ij} + \bigl(\partial_{uu}\bar r_i + \partial_{uu}\bar Q_i\bigr)\hat u_{ij} + \partial_{um}\bar r_i\,\psi_{ij}},
\end{aligned}
\end{equation}
where $\hat{J}_{\mathrm{quad}}^{\mathrm{CVaR}}(z,t)$ is defined in \eqref{eq:cvar-quad-obj}. Setting the variations of \eqref{eq:lag-cvar-quad} with respect to the state and adjoint multipliers to zero recovers the equations for $u_i$ and $v_i$; the GEP \eqref{eq:geig-mv-quad} is then solved for $(d_{i,j},\psi_{ij})$ together with $(\hat u_{ij},\hat v_{ij})$; and the variations with respect to $d_{i,j}$, $\psi_{ij}$, $\hat v_{ij}$, $\hat u_{ij}$, $v_i$, and $u_i$ determine $\psi_{ij}^*$, $\hat u_{ij}^*$, $\hat v_{ij}^*$, $u_i^*$, and $v_i^*$ (\Cref{sm:cvar-grad}). Unlike the mean--variance case, $\hat{J}_{\mathrm{quad}}^{\mathrm{CVaR}}$ depends on $\psi_{ij}$ through the samplewise quadratic, so $\psi_{ij}^*$ is approximated by its projection onto the retained eigenspace. The control gradient is
\begin{equation}\label{eq:zgrad-cvar-quad}
\begin{aligned}
  \inner{\tilde z}{D_z \hat{J}_{\mathrm{quad}}^{\mathrm{CVaR}}}
  =\ & \inner{\tilde z}{\partial_z P(z)}
  + \sum_{i=1}^{N_{\mathrm{mix}}} w_i \frac{1}{(1-\alpha)K_i} \sum_{k=1}^{K_i} E_{ik}(t)\, \inner{\tilde z}{\partial_{zm}\bar r_i\,(m_i^{(k)} - \bar m_i)}
  \\
  & + \sum_{i=1}^{N_{\mathrm{mix}}} w_i \inner{\tilde z}{\partial_{zv}\bar r_i\, v_i^* + \partial_{zu}\bar r_i\, u_i^*}
  \\
  & + \sum_{i=1}^{N_{\mathrm{mix}}} w_i \sum_{j=1}^{N} \inner{\tilde z}{\partial_{zmm}\bar r_i\,\psi_{ij}\psi_{ij}^* + \partial_{zmu}\bar r_i\,\hat u_{ij}\psi_{ij}^* + \partial_{zmv}\bar r_i\,\hat v_{ij}\psi_{ij}^*}
  \\
  & + \sum_{i=1}^{N_{\mathrm{mix}}} w_i \sum_{j=1}^{N} \inner{\tilde z}{\partial_{zvu}\bar r_i\,\hat u_{ij}\hat v_{ij}^* + \partial_{zvm}\bar r_i\,\psi_{ij}\hat v_{ij}^*}
  \\
  & + \sum_{i=1}^{N_{\mathrm{mix}}} w_i \sum_{j=1}^{N} \inner{\tilde z}{\partial_{zuu}\bar r_i\,\hat u_{ij}\hat u_{ij}^* + \partial_{zum}\bar r_i\,\psi_{ij}\hat u_{ij}^* + \partial_{zuv}\bar r_i\,\hat v_{ij}\hat u_{ij}^*},
\end{aligned}
\end{equation}
and the gradient with respect to the auxiliary variable $t$ is
\begin{equation}\label{eq:tgrad-cvar-quad}
  D_t \hat{J}_{\mathrm{quad}}^{\mathrm{CVaR}}
  = 1 - \sum_{i=1}^{N_{\mathrm{mix}}} w_i \frac{1}{(1-\alpha)K_i} \sum_{k=1}^{K_i} E_{ik}(t).
\end{equation}
Here $E_{ik}(t)$ is the derivative of the smooth positive part \eqref{eq:smooth-plus} at $Q_{\mathrm{quad},i}^{(k)}-t$, see \eqref{eq:Eik}. The complete procedure is given in \Cref{alg:cvar-quad-grad}.

\begin{remark}[Component of $\psi_{ij}^*$ outside the retained eigenspace]\label{rem:psistar-complement}
The projection~\eqref{eq:psistar-expand} is exact in the mean--variance case, where the stationarity condition~\eqref{eq:dL-dpsi-mv-quad-red} has no source term, but not for the quadratic CVaR surrogate: testing~\eqref{eq:psiij-cvar-quad} on the $\cC_i^{-1}$-orthogonal complement of $\mathrm{span}\{\psi_{il}\}_{l=1}^N$ shows that the complementary component $\psi_{ij,\perp}^*$ is generally nonzero, so the computed $z$-gradient is not the exact gradient of the surrogate objective. A closed-form correction on that complement is derived in \Cref{sm:cvar-grad}. The approximation is accurate for the leading modes, where $|d_{i,j}|\gg|d_{i,N+1}|$, and deteriorates for $j$ close to $N$. The experiments in \Cref{sec:experiments} use the projected multipliers~\eqref{eq:psistar-expand} without this correction.
\end{remark}

\begin{remark}[HEP direction and the $z$-gradient]\label{rem:hep-z}
The KLE direction \eqref{eq:kle-dir} is independent of $z$, so the mixture
components are constructed once and held fixed. The HEP direction
\eqref{eq:hep-dir} depends on $z$ through $Q_{mm}(\bar m)$. In the
implementation we recompute $\psi_{\rm HEP}$ at the current control at every
objective and gradient evaluation, including line-search trials. The eigenpair is
obtained from \texttt{doublePassG} with one retained pair, one power
iteration, and a Gaussian test subspace of dimension $11$ (oversampling
$p_{\rm H}=10$). The adjoint-based gradient formulas of
\Cref{sec:grad-mv-lin}--\ref{sec:grad-mv-quad} and of the supplementary
material treat the mixture components as fixed when differentiating with
respect to $z$. The resulting gradient is therefore the partial derivative of
$J_{\mathrm{mix}}(z;\psi)$ at the current $\psi=\psi_{\rm HEP}(z)$; it is not
the gradient of the composite map
$z\mapsto J_{\mathrm{mix}}\bigl(z;\psi_{\rm HEP}(z)\bigr)$. L-BFGS-B is applied
to this sequence of $z$-dependent surrogates, so the Wolfe conditions are not
guaranteed for a single objective.
\end{remark}

\paragraph{Finite-difference verification}
We checked the four gradient formulas \eqref{eq:zgrad-mv-lin}, \eqref{eq:zgrad-mv-quad}, \eqref{eq:zgrad-cvar-lin}, and \eqref{eq:zgrad-cvar-quad} against one-sided finite differences of the corresponding surrogate objectives on the semilinear elliptic problem of \Cref{sec:experiments-semilinear} (\Cref{sm:grad-check}). The checks are performed at two independent random controls, whose well coefficients are drawn i.i.d.\ from $\mathcal{N}(0,1)$ (seed $2026$), and along three independent random directions, whose components are drawn i.i.d.\ from $\mathcal{N}(0,1)$ and then normalized to unit $\ell^2$ norm (seeds $100$, $101$, and $102$). The adjoint-based gradient we have computed are just approximate gradient of the surrogate objective: the formulas of \Cref{sec:grad-mv-quad} differentiate exact eigenpairs of~\eqref{eq:geig-mv-quad}, whereas the objective uses the approximate eigenpairs returned by the randomized eigensolver; the projected CVaR multipliers (Remark~\ref{rem:psistar-complement}); and, for the mixture models, the $z$-dependence of the decomposition direction (Remark~\ref{rem:hep-z}). Despite these discrepancies, the one-sided finite-difference error decreases linearly with the step size down to a relative error of about $10^{-2}$ (\Cref{fig:sm-grad-mv-z,fig:sm-grad-cvar-z}), a level at which the gradient error has no noticeable effect on the subsequent optimizations, as shown in our numerical experiments.

\subsection{Gradient-based optimization algorithm}\label{sec:algorithm}
The surrogate objective evaluations of \Cref{sec:approx-obj} together with the adjoint-based gradient computation formulas in \Cref{sec:grad-mv-lin}--\ref{sec:grad-mv-quad} and in the supplementary material yield, for any control $z$ (and, for the quadratic CVaR surrogate, the auxiliary variable $t$), both the surrogate objective value and its gradient treating the mixture at that $z$ as fixed (Remark~\ref{rem:hep-z}). This objective-and-gradient evaluation can be supplied to any gradient-based optimization algorithm; here we use the bound-constrained quasi-Newton method L-BFGS-B \cite{ByrdLuNocedalEtAl95}. The overall procedure is summarized in \Cref{alg:mt-ouu}. Because the gradient evaluation is treated as a black box, any other gradient-based optimizer, such as a projected-gradient, nonlinear conjugate-gradient, or trust-region method, can be substituted without changing the surrogate construction.

\begin{algorithm}[t]
\caption{Mixture Taylor gradient-based OUU}
\label{alg:mt-ouu}
\begin{algorithmic}[1]
\REQUIRE Risk measure $\rho$ (mean--variance or CVaR); Taylor order (linear/quadratic);
         mixture parameters $(N_{\mathrm{mix}},\psi)$; initial control $z_0\in\cZ_{\mathrm{ad}}$
         (and $t_0\in\R$ for quadratic CVaR).
\FOR{$k=0,1,2,\ldots$ until convergence}
  \STATE Construct the mixture components $\{(w_i,\bar m_i,\cC_i)\}_{i=1}^{N_{\mathrm{mix}}}$ along $\psi$
         (KLE: once; HEP: recompute $\psi_{\rm HEP}$ from \eqref{eq:hep-dir} at the current control, including
         line-search trials, see Remark~\ref{rem:hep-z}).
  \STATE Evaluate the surrogate objective $J_{\mathrm{mix}}(z_k)$ via \Cref{sec:approx-obj} and the gradient
         $g_k = \nabla J_{\mathrm{mix}}(z_k)$ via the corresponding procedure
         (e.g., \Cref{alg:mv-quad-grad} or the CVaR procedure in the supplementary material), treating
         $\{(\bar m_i,\cC_i)\}$ as fixed.
  \STATE Update $z_{k+1}$ (and $t_{k+1}$ for quadratic CVaR) by one L-BFGS-B step,
         including its internal line search.
\ENDFOR
\STATE \textbf{return} the final iterate $z_k$ (and $t_k$).
\end{algorithmic}
\end{algorithm}

\subsection{Per-iteration computational cost}\label{sec:costmodel}
The per-iteration solve counts for each surrogate are listed in \Cref{tab:work-mv}.
All mixture Taylor surrogates require only $N_{\mathrm{mix}}$ nonlinear state solves per iteration, compared to $N_s$ for SAA.
When the uncertainty is large or the risk measure is tail-focused (e.g., CVaR at a high confidence level), SAA requires a large $N_s$ to produce accurate estimates.
The mixture surrogate, by contrast, incorporates structural information from the parameter distribution and the parameter-to-QoI map; we therefore expect that $N_{\mathrm{mix}} \ll N_s$ components suffice for comparable accuracy.
In the static test of \Cref{fig:semilinear-approx-error}, $N_{\mathrm{mix}} = 11$ components along a single direction give smaller errors in the mean, standard deviation, and CVaR of the QoI than SAA with $10^3$ samples, with diminishing returns for larger $N_{\mathrm{mix}}$.
The quadratic surrogates, however, also require $4(N+p)+2N+3$ linear solves per component; with $N=50$, $p=10$, and $N_{\mathrm{mix}}=11$ as in our experiments, these are $3773$ linear solves per iteration, compared with $N_s$ adjoint solves for SAA.
Whether the mixture surrogates are cheaper than SAA therefore depends on the cost of a nonlinear solve relative to a linear solve; we quantify this trade-off for our experiments in \Cref{sec:experiments-cost}.

The $N_{\mathrm{mix}}$ component evaluations can be parallelized across processors, analogous to the parallelization of SAA samples: they are independent except for scalar reductions, namely the sums over components in the objectives, the mixture mean $M_{\mathrm{q}}$ that enters the multiplier equations of the quadratic mean--variance surrogate, and the VaR $t^*$ of the mixture linear CVaR surrogate.
Within each component, the solve stages are sequentially dependent (state, then adjoint, then incremental fields, then multipliers), but the same stages across different components, most importantly the $N_{\mathrm{mix}}$ state solves, proceed concurrently.

Beyond the $N_{\mathrm{mix}}$ nonlinear state solves, the quadratic surrogates require additional derivative computations: adjoint solves, incremental state and adjoint solves for the Hessian eigenpairs, and linear solves for the Lagrange multipliers.
These derivative solves are nominally cheaper than additional nonlinear state solves for two reasons.
First, each is a linear system rather than a nonlinear one, requiring only a fraction of the work of a full Newton iteration.
Second, each block of linear systems with a common left-hand side shares one LU factorization, so the remaining solves reduce to triangular substitutions. The resulting counts for the number of LU factorizations, which more directly determines the cost for linear solves, are listed in \Cref{tab:work-mv}. This method for solving linear equations, which is what we implemented, assumes that direct solvers are applicable. For very large-scale problems where iterative solvers are necessary, preconditioner recycling can serve a similar role, though this is beyond the scope of the present work.

\begin{table}[t]
\centering\small
\caption{Per-iteration solve counts for the mean--variance (MV) and CVaR objectives.
$N_s$: SAA sample size; $N_{\mathrm{mix}}$: mixture components ($N_{\mathrm{mix}}=1$ for the
single-point Taylor surrogates);
$N$: retained Hessian eigenmodes; $p$: eigensolver oversampling.
``State solves'' are nonlinear solves; ``linear solves'' are all remaining equations
(adjoint, incremental, and multiplier equations), which involve the linearized state
operator or its adjoint.
``LU factorizations'' are those of the linearized operators after the state is obtained
(Newton Jacobian factorizations of the nonlinear state solves are not included);
each block of linear systems with a common left-hand side shares one factorization.
Applications of $\cC_i$ (elliptic solves with $\mathcal{A}$) and sample generation are not counted.
The quadratic counts include $2N$ linear solves per component for the Hessian action on the retained eigenvectors after the randomized GEP; the CVaR incremental multipliers $\{\hat u_{ij}^*,\hat v_{ij}^*\}$ are then linear combinations of those fields and do not add further PDE solves.}
\label{tab:work-mv}
\begin{tabular}{@{}llccc@{}}
\toprule
Objective & Method & State solves & Linear solves & LU factorizations \\ \midrule
MV / CVaR & SAA & $N_s$ & $N_s$ & $N_s$ \\
MV / CVaR & Mixture linear & $N_{\mathrm{mix}}$ & $3N_{\mathrm{mix}}$ & $3N_{\mathrm{mix}}$ \\
MV / CVaR & Mixture quadratic & $N_{\mathrm{mix}}$ & $N_{\mathrm{mix}}\bigl(4(N{+}p)+2N+3\bigr)$ & $3N_{\mathrm{mix}}$ \\
\bottomrule
\end{tabular}
\end{table}

\section{Numerical experiments}\label{sec:experiments}
We consider two PDE-constrained optimization problems under uncertainty in which the uncertain parameter is the discretization of an infinite-dimensional Gaussian random field.  These examples demonstrate the approximation accuracy, optimization behavior, and computational cost of the mixture Taylor surrogates and their SAA counterparts across problems of varying nonlinearity and uncertainty structure.  In the first example we consider a semilinear
elliptic equation on the unit square domain; the design variable to optimize is a collection of distributed source strengths at fixed well locations, the uncertain parameter is a log-normal diffusion coefficient field, and the objective is to drive the
state toward a prescribed target function.  In the second example we consider a Navier--Stokes equation in a rectangular domain with a hole representing an obstacle; the control is the normal velocity profile on the obstacle boundary, the uncertain parameter is a log-normal inflow field, and the objective is to minimize the velocity mismatch with respect to a target velocity in a downstream region. For each problem we compare approximation quality, optimization convergence, and optimal objective values achieved by different methods, including the regular Taylor surrogates, mixture Taylor surrogates, and SAA methods. Both mean--variance
and CVaR risk measures are considered. The section presents figures that are critical to the main message; additional figures are provided in the supplementary material. 

All experiments are implemented in SOUPy~\cite{luo2024soupy}, a Python library
for PDE-constrained OUU that provides the problem formulations, mean--variance
and CVaR objective implementations, and the SAA baseline used for comparison.
Gaussian random field sampling and bi-Laplacian covariance discretization follow the
implementation in hIPPYlib~\cite{VillaPetraGhattas21}, which builds on
FEniCS~\cite{LoggMardalWells12} for finite element assembly and PETSc~\cite{petsc-user-ref} for parallel linear algebra. Optimization is performed with the L-BFGS-B algorithm~\cite{ByrdLuNocedalEtAl95} as
implemented in SciPy~\cite{virtanen2020scipy}.

We regard the mixture quadratic surrogate with the KLE direction as the default configuration of the method; the HEP direction and the linear surrogates are reported as variants.
Both examples have moderate parameter uncertainty, chosen so that accurate reference values of the risk measures remain affordable; we discuss the implications in \Cref{sec:experiments-cost,sec:conclusion}.
Implementation details (seeds, sample reuse, solver settings, and hardware) are recorded in \Cref{sm:reproducibility}.

%% ─── SEMILINEAR ───────────────────────────────────────────────────────────
\subsection{Semilinear elliptic equation}\label{sec:experiments-semilinear}
We first consider the control of subsurface flow in a porous medium. Let
$\Omega=(0,1)^2\subset\mathbb{R}^2$ be the domain with boundary $\partial\Omega$.  The pressure field $u$ is modeled by a semilinear elliptic equation: 
\begin{equation}\label{eq:semilinear-pde}
  -\nabla\cdot\bigl(e^m\nabla u\bigr) + c\,u^3
  = \sum_{i=1}^{49} z_i\,\chi_i(\mathbf{x}), \quad \mathbf{x}\in\Omega,
  \qquad u = 0, \quad \mathbf{x}\in\partial\Omega,
\end{equation}
where $c=0.1$ is a constant reaction coefficient, and $\mathbf{x}=(x,y)$ denotes the position vector.  The log-diffusion coefficient $m\sim\mathcal{N}(\bar m,\mathcal{C})$, with mean $\bar m=-1$ and covariance operator $\mathcal{C}=\mathcal{A}^{-2}$,
where $\mathcal{A}=-\gamma\Delta+\delta I$ with parameters $\gamma=0.1$, $\delta=5.0$. We assume Robin boundary conditions for the Gaussian random field: $\gamma\,\partial_{\mathbf{n}}m + a_n m = 0$ on $\partial\Omega$, where $a_n=\sqrt{\gamma\delta}/1.42$
(following~\cite{VillaPetraGhattas21}). For these parameters, the pointwise standard deviation of $m$ away from the boundary is approximately $(4\pi\gamma\delta)^{-1/2}\approx 0.40$ and the correlation length is approximately $\sqrt{8\gamma/\delta}=0.4$~\cite{LindgrenRueLindstroem11,VillaPetraGhattas21}, so that at one standard deviation the diffusion coefficient $e^m$ differs from its median by a factor of about $e^{0.4}\approx1.5$.  Both the state and the random parameter are discretized with continuous piecewise-linear ($P_1$) elements on a uniform triangular mesh obtained by splitting a $64\times 64$ structured grid into $2\times64\times64=8192$ triangular elements, giving a parameter dimension of $\dim(m)=4225$. The design vector $z=\{z_i\}_{i=1}^{49}$,
subject to box constraints $z_i\in[-4,4]$, specifies the strengths of $49$ localized Gaussian sources arranged on a uniform $7\times 7$ grid in $[0.1,0.9]^2$,
\begin{equation}\label{eq:semilinear-source}
  \chi_i(\mathbf{x})
  = \frac{1}{\sigma_{\mathrm{s}}\sqrt{2\pi}}
    \exp\!\Bigl(-\frac{|\mathbf{x}-\mathbf{x}_i|^2}{2\sigma_{\mathrm{s}}^2}\Bigr),
    \quad \sigma_{\mathrm{s}}=0.08,
\end{equation}
where $\mathbf{x}_i$ is the center of the $i$-th source.
The QoI is the squared
$L^2$ mismatch from a target state,
\[
  Q(u)=\int_\Omega (u-u_{\rm tar})^2\,dx,\qquad
  u_{\rm tar}(\mathbf{x})=\sin(2\pi x)\sin(2\pi y).
\]

To construct the mixture Taylor surrogates, we compute the KLE and HEP decomposition directions~\eqref{eq:kle-dir}--\eqref{eq:hep-dir} via the randomized double-pass generalized
eigensolver of hIPPYlib~\cite{ChenVillaGhattas19,SaibabaLeeKitanidis16,VillaPetraGhattas21},
using the \texttt{doublePassG} routine. The KLE and HEP directions are constructed as in Remark~\ref{rem:hep-z}.
For the regular quadratic model and each component of the mixture quadratic model, $N=50$ dominant eigenpairs of the covariance-preconditioned Hessian~\eqref{eq:geig-mv-quad} are used, and they are computed using \texttt{doublePassG} with oversampling $p=10$ (see \Cref{sm:mv-grad}), matching the finite-difference checks of \Cref{sm:grad-check}. For the regular quadratic CVaR surrogate and each component of the mixture quadratic CVaR surrogate, we use the smooth approximation~\eqref{eq:smooth-plus} with $\varepsilon=10^{-4}$ and estimate the conditional expectation with $K_i=10^4$ samples per component. The SAA baseline adopts the same $\varepsilon=10^{-4}$ and treats $(z,t)$ as an augmented optimization variable following the implementation in SOUPy~\cite{luo2024soupy}. Throughout, the ground-truth objective is obtained by SAA with $10^5$ samples, using the same samples for all controls.

\begin{figure}[htbp]
\centering
\includegraphics[width=\linewidth]{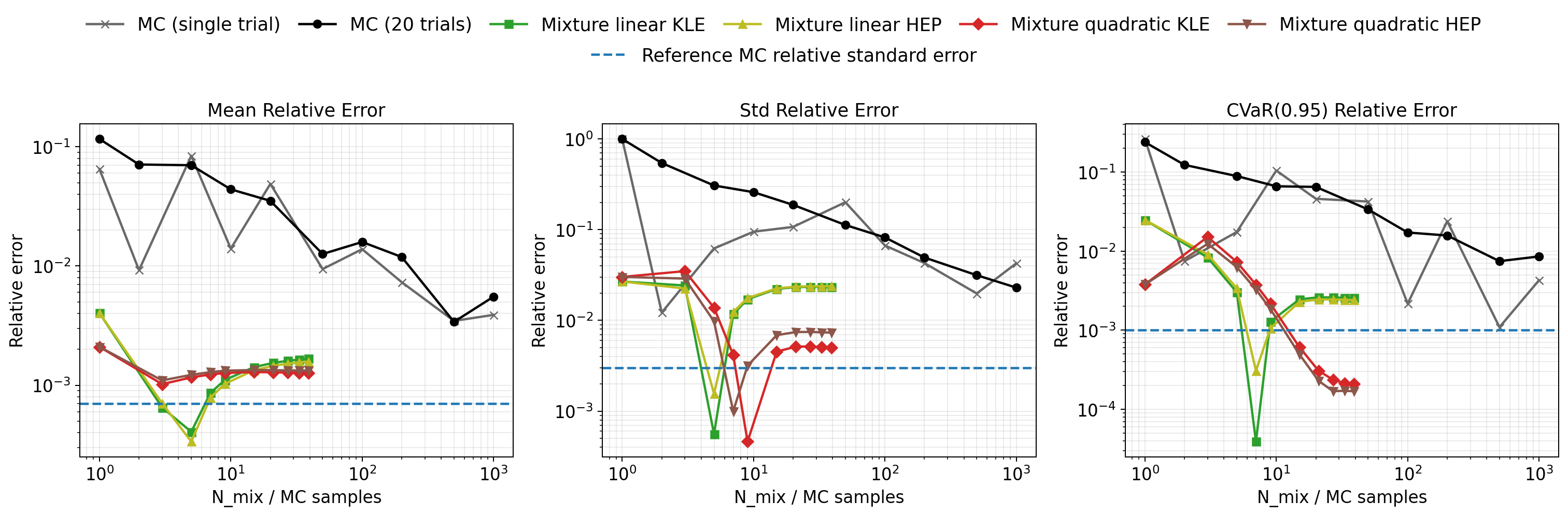}
\caption{Static approximation error for the semilinear elliptic problem.
  Left to right: relative error in mean, standard deviation, and $\CVaR_{0.95}$
  at the synthetic fixed control, as the mixture budget $N_{\mathrm{mix}}$ or
  SAA sample size $N_s$ increases.  Gray: single SAA trial; black: average relative error over
  $20$ repetitions; dashed: relative Monte Carlo sampling error of the
  $10^5$-sample reference estimate of each statistic, computed by scaling
  the average relative error at SAA $N_s=1000$ by $\sqrt{1000/10^5}$.}
\label{fig:semilinear-approx-error}
\end{figure}

Before conducting the optimization, we first compare the approximation accuracy of the surrogates at a fixed control. Here, we consider the approximation of the mean, standard deviation, and the CVaR at level $\alpha=0.95$ of the QoI, evaluated directly from the surrogate statistics of \Cref{sec:linear-stats}. Because the state satisfies $u\equiv 0$ at $z = 0$ regardless of $m$, the QoI is deterministic and the relative errors of the standard deviation and CVaR are degenerate; we therefore choose the fixed control to be the
synthetic control $z_i=\sin(2\pi x_i)\sin(2\pi y_i)$, where $\mathbf{x}_i=(x_i,y_i)$ is the $i$-th source center; this matches the shape of $u_{\rm tar}$ and yields a nontrivial state.
\Cref{fig:semilinear-approx-error} shows the relative error in the mean, standard deviation, and $\CVaR_{0.95}$ as $N_{\rm mix}$ (mixture components) or $N_s$ (SAA samples) increases. We use the number of nonlinear state solves as the common unit on the horizontal axis; however, each mixture component additionally requires one adjoint solve and, for the quadratic surrogates, $4(N+p)=240$ incremental linear solves for the eigenpairs, which are cheaper than state solves but not free. For SAA the gray line shows a single trial, and the black line is the mean error over $20$ independent repetitions. The dashed line is the relative Monte Carlo sampling error of the $10^5$-sample reference estimate of each statistic.
As $N_{\rm mix}$ grows, every mixture model plateaus at a lower error than the single-expansion Taylor model, and the mixture quadratic surrogates are more accurate than SAA with $N_s=1000$ for all three statistics.
At this control, however, the single-expansion quadratic Taylor surrogate is already more accurate than SAA with $N_s=1000$ for the mean and the CVaR; its limitation appears at the optimizers, where its relative error in the objective reaches 16.5\% for CVaR (\Cref{tab:semilinear-cvar-summary}). A static test at a single control is therefore not sufficient to assess surrogates for optimization, and we report the surrogate error at each method's optimizer below. The relative error is not always monotonic in $N_{\mathrm{mix}}$: adding components can overshoot the reference, so the plotted absolute error may dip and then rise again, as in the CVaR panel of \Cref{fig:semilinear-approx-error}. The step from a single Taylor expansion to a few mixture components trades truncation error against mixture error, so the net error need not decrease.

\begin{figure}[htbp]
  \centering
  \includegraphics[width=\linewidth]{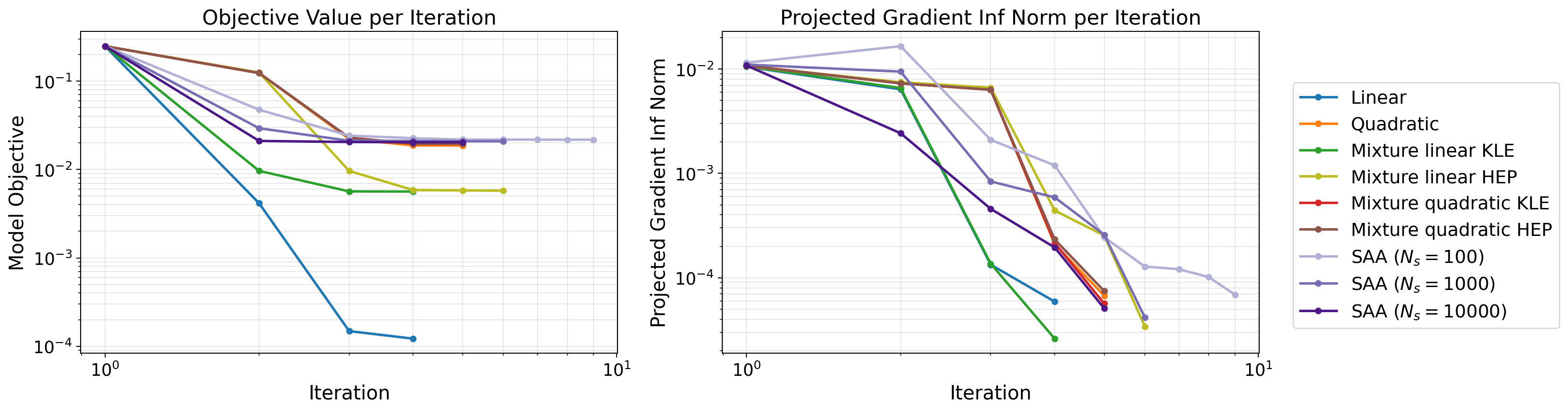}
  \caption{Mean--variance optimization history for the semilinear problem. Left: model objective value per iteration. Right: projected-gradient norm per iteration.}
  \label{fig:semilinear-mv-convergence}
  \end{figure}

After demonstrating that the mixture Taylor surrogates have improved the approximation accuracy of the OUU objective compared to the single-point Taylor surrogate, we now conduct optimization to check whether this improvement can lead to better control performance. For the mean--variance objective~\eqref{eq:meanvar}, we set $\beta=1$ and remove the penalty term in the objective (the box constraints $z_i\in[-4,4]$ supply the necessary compactness, so no Tikhonov regularization is needed). We initialize all methods at $z=0$, and optimize with L-BFGS-B (maximum iterations $600$, function tolerance $10^{-12}$, gradient tolerance $10^{-4}$, maximum line-search steps $20$).
At the SAA ($N_s=10^4$) optimizer, the $10^5$-sample estimates are $\E[Q]=2.0074{\times}10^{-2}$ and $\beta\Var[Q]=1.6303{\times}10^{-4}$, so the variance term is less than $1\%$ of the mean.
\Cref{fig:semilinear-mv-convergence} shows the approximate objective of different surrogates and the projected-gradient norm over iterations. All surrogates converge smoothly. Optimization results are collected in \Cref{tab:semilinear-mv-summary}, which reports the iteration count, the number of state solves required per iteration, the relative approximation error of the surrogate at the optimum,
\[
  \mathrm{Opt.\ rel.\ err.}
  :=
  \frac{\bigl|J_{\mathrm{surr}}(z^\ast)-J_{\mathrm{true}}(z^\ast)\bigr|}{\bigl|J_{\mathrm{true}}(z^\ast)\bigr|},
\]
and the true objective $J_{\mathrm{true}}(z^\ast)$ achieved at each method's optimum evaluated by the $10^5$-sample ground truth.
Among these measures, $J_{\mathrm{true}}(z^\ast)$ is the primary indicator of optimization quality: since all values are evaluated by the same ground-truth estimator, they are directly comparable across methods and a smaller value indicates a better optimal control, provided that the difference exceeds the Monte Carlo sampling error of the reference objective.
We estimate that relative sampling error of $J_{\mathrm{true}}(z^\ast)$ in the following way: we first choose an $N_s$ and perform optimization on SAA objectives with $N_s$ samples; then we compute the SAA objective at the optimal control on $20$ independent sample sets (seeds $10001$--$10020$); finally, assuming that the SAA objective with $N_s$ sample has optimal control similar to that achieved by the reference sample size, we scale the mean relative discrepancy by $\sqrt{N_s/N_{\mathrm{ref}}}$ to the reference sample size as an estimate of the relative sampling error of $J_{\mathrm{true}}(z^\ast)$. For the semilinear problem this uses $N_s=1000$ and $N_{\mathrm{ref}}=10^5$, giving $1.9{\times}10^{-3}$ for mean--variance (the mean dominates the variance term, so the same $1/\sqrt{N}$ factor applies to $J$) and $2.9{\times}10^{-3}$ for CVaR. For Navier--Stokes it uses $N_s=100$ and $N_{\mathrm{ref}}=5000$, giving $1.5{\times}10^{-2}$ and $2.6{\times}10^{-2}$, respectively. Differences in $J_{\mathrm{true}}$ smaller than this level are not resolved.
The optimal relative error, by contrast, is not directly comparable across methods because each method evaluates it at its own $z^\ast$, but a smaller value generally reflects a more accurate surrogate approximation.
For SAA, the Opt.\ rel.\ err.\ measures the sampling error of the SAA estimate at its own optimum. Each SAA optimization row reports a single random trial, so the non-monotonic dependence of $J_{\mathrm{true}}(z^\ast)$ on $N_s$ is attributable to this sampling variability.
The tables also list the total numbers of nonlinear and linear solves of each run, obtained by multiplying the number of objective evaluations (including line search) by the per-evaluation counts of \Cref{tab:work-mv}; they are discussed in \Cref{sec:experiments-cost}.

\begin{table}[htbp]
\centering\small
\caption{Semilinear mean--variance optimization results ($\beta=1$).
  True objective evaluated by SAA with $10^5$ samples and rounded to five significant digits.
  The relative Monte Carlo sampling error of the $10^5$-sample reference
  objective $J_{\mathrm{true}}(z^\ast)$ is $1.9{\times}10^{-3}$
  (SAA $N_s=1000$ average relative error over $20$ trials, seeds $10001$--$10020$,
  scaled by $\sqrt{1000/10^5}$).
  Total solves: nonlinear state solves\,/\,linear solves over the run (k${}=10^3$),
  computed as the number of objective evaluations (including line search) times
  the per-evaluation counts of \Cref{tab:work-mv}.
  A horizontal rule separates Taylor/mixture from SAA methods.
  SAA rows are single random trials.}
\label{tab:semilinear-mv-summary}
\begin{tabular}{@{}lccccc@{}}
\toprule
Method & Iter. & State solves/iter. & Total solves & Opt.\ rel.\ err. & $J_{\rm true}(z^\ast)$ \\ \midrule
Linear Taylor           &  4 &   1 & 6\,/\,18           & $9.948{\times}10^{-1}$ & $2.3281{\times}10^{-2}$ \\
Quadratic Taylor        &  5 &   1 & 10\,/\,3\,430      & $7.934{\times}10^{-2}$ & $2.0251{\times}10^{-2}$ \\
Mixture linear KLE      &  4 &  11 & 66\,/\,198         & $7.400{\times}10^{-1}$ & $2.1647{\times}10^{-2}$ \\
Mixture linear HEP      &  6 &  11 & 132\,/\,396        & $7.340{\times}10^{-1}$ & $2.1639{\times}10^{-2}$ \\
Mixture quadratic KLE   &  5 &  11 & 110\,/\,37.7k      & $3.658{\times}10^{-2}$ & $2.0239{\times}10^{-2}$ \\
Mixture quadratic HEP   &  5 &  11 & 110\,/\,37.7k      & $3.587{\times}10^{-2}$ & $2.0239{\times}10^{-2}$ \\ \midrule
SAA, $N_s=1$            & 26 &     1 & 28\,/\,28         & $9.905{\times}10^{-1}$ & $8.7719{\times}10^{-2}$ \\
SAA, $N_s=10$           & 15 &    10 & 190\,/\,190       & $2.828{\times}10^{-3}$ & $2.3254{\times}10^{-2}$ \\
SAA, $N_s=100$          &  9 &   100 & 1\,100\,/\,1\,100 & $5.900{\times}10^{-2}$ & $2.0521{\times}10^{-2}$ \\
SAA, $N_s=200$          &  9 &   200 & 2\,200\,/\,2\,200 & $4.891{\times}10^{-2}$ & $2.0461{\times}10^{-2}$ \\
SAA, $N_s=500$          &  5 &   500 & 3\,500\,/\,3\,500 & $1.746{\times}10^{-2}$ & $2.0320{\times}10^{-2}$ \\
SAA, $N_s=1000$         &  6 &  1000 & 8\,000\,/\,8\,000 & $2.778{\times}10^{-2}$ & $2.0306{\times}10^{-2}$ \\
SAA, $N_s=2000$         &  5 &  2000 & 16k\,/\,16k       & $1.548{\times}10^{-2}$ & $2.0268{\times}10^{-2}$ \\
SAA, $N_s=5000$         &  5 &  5000 & 40k\,/\,40k       & $2.038{\times}10^{-2}$ & $2.0240{\times}10^{-2}$ \\
SAA, $N_s=10000$        &  5 & 10000 & 80k\,/\,80k       & $4.222{\times}10^{-3}$ & $2.0237{\times}10^{-2}$ \\
\bottomrule
\end{tabular}
\end{table}

\begin{figure}[htbp]
  \centering
  \includegraphics[width=\linewidth]{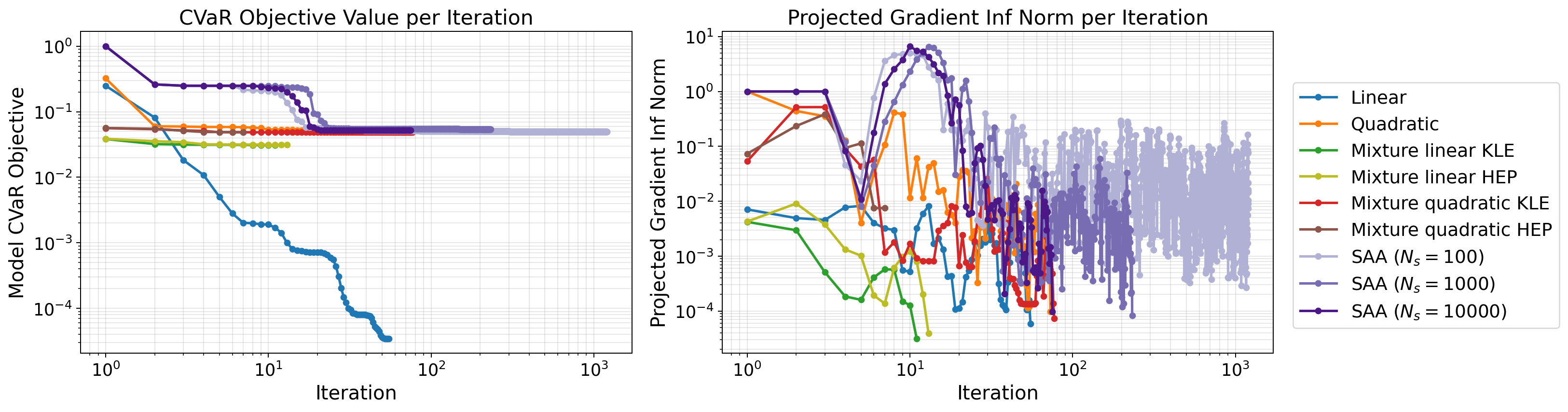}
  \caption{CVaR optimization history for the semilinear problem. Left: model objective value per iteration. Right: projected-gradient norm per iteration.}
  \label{fig:semilinear-cvar-convergence}
  \end{figure}

We also consider the CVaR objective~\eqref{eq:cvar} with $\alpha=0.95$. Similarly, no penalty term is enforced (box constraints again supply compactness). We initialize all methods at $z=0$, and optimize with L-BFGS-B (maximum iterations $1200$, function tolerance $10^{-20}$, gradient tolerance $10^{-4}$, maximum line-search steps $50$).
Because CVaR optimization is more sensitive to the starting point than
mean--variance, we employ sequential warm-starting: the linear Taylor optimum initializes both the quadratic Taylor and the mixture linear runs; the quadratic Taylor optimum then initializes the mixture quadratic runs; SAA runs always start from $z=0$.
This protocol favors the surrogates; the reported iteration counts and the histories in \Cref{fig:semilinear-cvar-convergence} exclude the warm-start runs, whereas the total solve counts in \Cref{tab:semilinear-cvar-summary} include them.
At \(z=0\) the state vanishes independently of \(m\), so \(s_i=0\) and~\eqref{eq:var-mix-lin}--\eqref{eq:cvar-lin-obj} are formally undefined. The implementation uses the degenerate Gaussian limit, treating a component with \(s_i\le 10^{-14}\) as a point mass and setting the \(1/s_i\) terms in the gradient to zero.
\Cref{fig:semilinear-cvar-convergence} shows the approximate objective and gradient norm over the CVaR optimization iterations. The gradient norm exhibits considerably more oscillation than in the mean--variance case, reflecting the difficulty of optimizing tail-sensitive risk measures. Despite the oscillation, all Taylor and mixture Taylor runs except the mixture quadratic HEP run converge to a local minimum with projected gradient norm smaller than tolerance. The projected gradient norm of the mixture quadratic HEP decreases from $7 \times 10^{-2}$ to $7 \times 10^{-3}$ and oscillates around this value. Since the decrease is about one order of magnitude and the final gradient norm is close to the tolerance, we consider the optimizer reached by this method valid. SAA runs with $N_s \ge 500$ converge, while those with $N_s \le 200$ reach the maximum of $1200$ iterations without meeting the tolerance.
For a fixed sample set the SAA objective is deterministic, so this is not caused by sampling noise. Rather, with at most $N_s(1-\alpha)=10$ samples in the tail and a smoothing scale $\varepsilon=10^{-4}$ that is small compared with the spacing of the sample values of $Q$, the smoothed SAA objective is nearly piecewise linear, in particular in the auxiliary variable $t$, which is a difficult setting for a quasi-Newton method. The mixture quadratic CVaR surrogate avoids this difficulty because its tail is resolved by $N_{\mathrm{mix}}K_i\approx1.1\times10^5$ algebraic surrogate samples.
Results are summarized in \Cref{tab:semilinear-cvar-summary}; as in the mean--variance case, each SAA row is a single random trial.

\begin{table}[htbp]
\centering\small
\caption{Semilinear CVaR optimization results ($\alpha=0.95$).
  True objective evaluated by SAA with $10^5$ samples.
  The relative Monte Carlo sampling error of the $10^5$-sample reference
  objective $J_{\mathrm{true}}(z^\ast)$ is $2.9{\times}10^{-3}$
  (SAA $N_s=1000$ average relative error over $20$ trials, seeds $10001$--$10020$,
  scaled by $\sqrt{1000/10^5}$).
  Total solves: nonlinear state solves\,/\,linear solves over the run (k${}=10^3$),
  computed as the number of objective evaluations (including line search) times
  the per-evaluation counts of \Cref{tab:work-mv}, and including the warm-start runs
  (linear Taylor and, for the mixture quadratic runs, quadratic Taylor).
  A horizontal rule separates Taylor/mixture from SAA methods.
  SAA rows are single random trials; mixture/Taylor runs use sequential warm-starting.}
\label{tab:semilinear-cvar-summary}
\begin{tabular}{@{}lccccc@{}}
\toprule
Method & Iter. & State solves/iter. & Total solves & Opt.\ rel.\ err. & $J_{\rm true}(z^\ast)$ \\ \midrule
Linear Taylor           &   55 &    1 & 68\,/\,204          & $9.996{\times}10^{-1}$ & $8.4962{\times}10^{-2}$ \\
Quadratic Taylor        &   73 &    1 & 172\,/\,35.9k       & $1.649{\times}10^{-1}$ & $6.2517{\times}10^{-2}$ \\
Mixture linear KLE      &   11 &   11 & 211\,/\,633         & $5.271{\times}10^{-1}$ & $6.5306{\times}10^{-2}$ \\
Mixture linear HEP      &   13 &   11 & 222\,/\,666         & $5.181{\times}10^{-1}$ & $6.4639{\times}10^{-2}$ \\
Mixture quadratic KLE   &   77 &   11 & 4.10k\,/\,1\,383k   & $7.216{\times}10^{-2}$ & $5.2293{\times}10^{-2}$ \\
Mixture quadratic HEP   &    7 &   11 & 392\,/\,111k        & $6.777{\times}10^{-2}$ & $5.2489{\times}10^{-2}$ \\ \midrule
SAA, $N_s=1$            & 1200 &     1 & 1\,570\,/\,1\,570   & $9.963{\times}10^{-1}$ & $2.5903{\times}10^{-1}$ \\
SAA, $N_s=10$           & 1200 &    10 & 15.6k\,/\,15.6k     & $6.636{\times}10^{-1}$ & $1.0039{\times}10^{-1}$ \\
SAA, $N_s=100$          & 1200 &   100 & 171k\,/\,171k       & $1.089{\times}10^{-1}$ & $5.5215{\times}10^{-2}$ \\
SAA, $N_s=200$          & 1200 &   200 & 317k\,/\,317k       & $3.006{\times}10^{-2}$ & $5.4232{\times}10^{-2}$ \\
SAA, $N_s=500$          &  766 &   500 & 525k\,/\,525k       & $1.015{\times}10^{-2}$ & $5.3781{\times}10^{-2}$ \\
SAA, $N_s=1000$         &  232 &  1000 & 333k\,/\,333k       & $1.776{\times}10^{-2}$ & $5.3417{\times}10^{-2}$ \\
SAA, $N_s=2000$         &  121 &  2000 & 368k\,/\,368k       & $2.153{\times}10^{-2}$ & $5.2337{\times}10^{-2}$ \\
SAA, $N_s=5000$         &   80 &  5000 & 640k\,/\,640k       & $1.969{\times}10^{-2}$ & $5.2100{\times}10^{-2}$ \\
SAA, $N_s=10000$        &   75 & 10000 & 1\,210k\,/\,1\,210k & $2.090{\times}10^{-3}$ & $5.2027{\times}10^{-2}$ \\
\bottomrule
\end{tabular}
\end{table}

\begin{figure}[htbp]
  \centering
  \includegraphics[width=0.24\linewidth,height=0.204\linewidth]{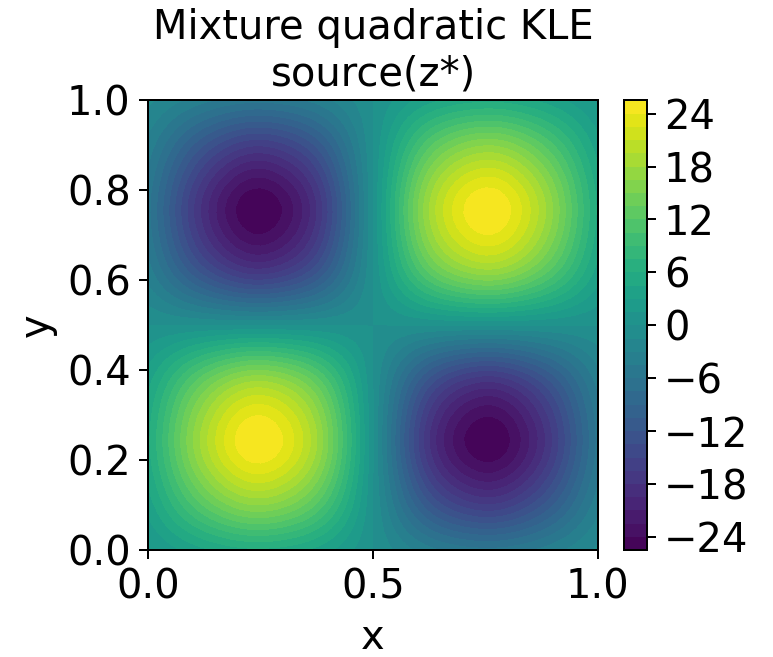}\hspace{0.15em}%
  \includegraphics[width=0.24\linewidth,height=0.204\linewidth]{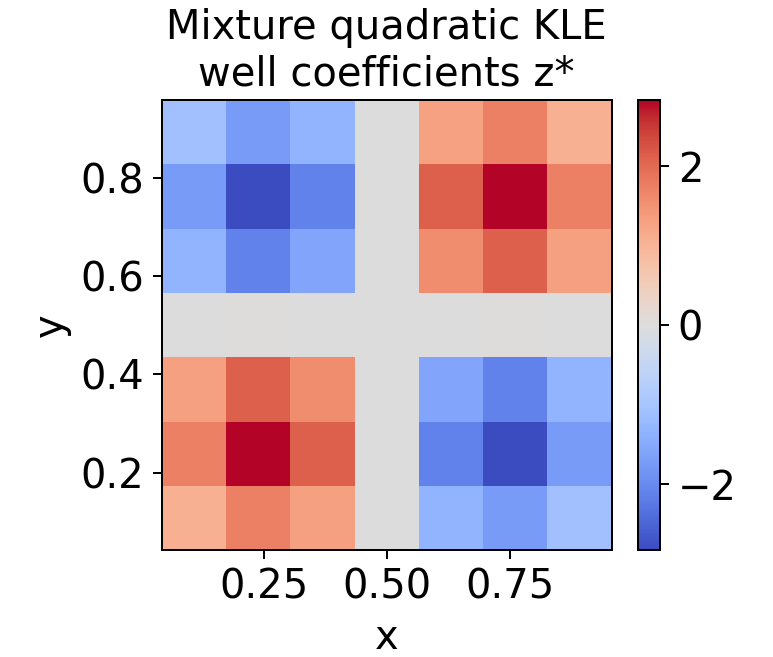}\hspace{0.15em}%
  \includegraphics[width=0.24\linewidth,height=0.204\linewidth]{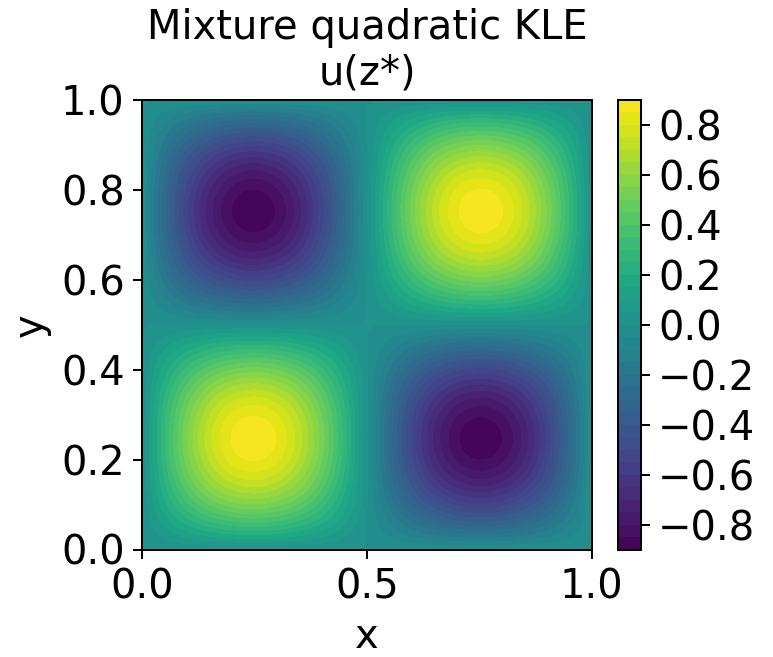}\hspace{0.15em}%
  \includegraphics[width=0.24\linewidth,height=0.204\linewidth]{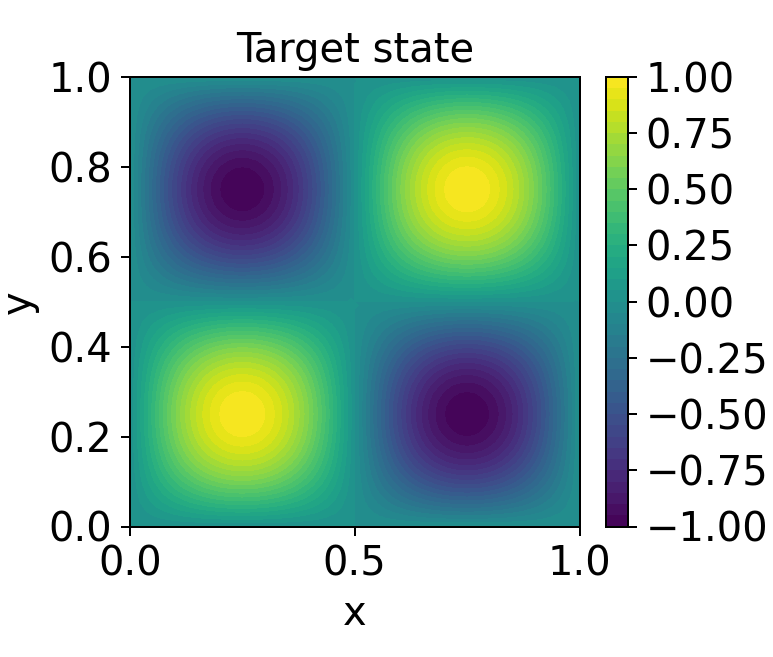}
  \caption{Mean--variance optimal fields for the mixture quadratic KLE surrogate.
    Left to right: optimal control source, well coefficients $z^\ast$,
    the resulting state $u(z^\ast)$ at parameter mean, and the target state.}
  \label{fig:semilinear-mv-kle-fields}
\end{figure}

Representative mixture quadratic KLE optimal controls, states, and target state for the mean--variance objective are shown in
\Cref{fig:semilinear-mv-kle-fields}; the
corresponding CVaR optimal fields and the optimal fields obtained by other methods look qualitatively similar and are provided in the supplementary material, together with parameter samples, CVaR tail samples, and full solution comparisons. 

To quantify improvement, we measure the true-objective gap relative to the SAA($N_s=10000$) reference:
\[
  \mathrm{Gap}(z^\ast)
  :=
  \frac{\bigl|J_{\mathrm{true}}(z^\ast) - J_{\mathrm{true}}(z^\ast_{\mathrm{SAA\,10k}})\bigr|}
       {\bigl|J_{\mathrm{true}}(z^\ast_{\mathrm{SAA\,10k}})\bigr|}.
\]
For mean--variance, the linear Taylor gap is $\sim\!15\%$, and the mixture linear surrogates reduce it to $\sim\!7\%$.
The quadratic Taylor gap is already small ($\sim\!0.07\%$), and the mixture quadratic surrogates narrow it to $\sim\!0.01\%$, below the $1.9{\times}10^{-3}$ relative Monte Carlo sampling error of the reference objective $J_{\mathrm{true}}(z^\ast)$.
For CVaR the improvement is far more pronounced: the linear Taylor gap is $\sim\!63\%$, and the mixture linear surrogates reduce it to $\sim\!24$--$26\%$.
The quadratic Taylor gap is $\sim\!20\%$, and the mixture quadratic surrogates reduce it to $\sim\!0.5\%$ (KLE) and $\sim\!0.9\%$ (HEP); that is, the mixture quadratic KLE surrogate lowers the true CVaR objective by 16\% relative to the quadratic Taylor surrogate, well above the $2.9{\times}10^{-3}$ relative Monte Carlo sampling error of $J_{\mathrm{true}}(z^\ast)$.
Against SAA, the mixture quadratic KLE surrogate attains a true objective comparable to SAA with $N_s=5000$--$10000$ for mean--variance (differences of at most $0.01\%$, unresolved), and between those of SAA with $N_s=2000$ and $N_s=5000$ for CVaR ($0.08\%$ below the former, unresolved, and $0.4\%$ above the latter, comparable to the sampling error of the reference).
We therefore do not rank the methods by differences at or below the Monte Carlo sampling error of $J_{\mathrm{true}}(z^\ast)$; we conclude only that the mixture quadratic KLE surrogate performs comparably to SAA with $N_s=5000$--$10000$ for mean--variance and with $N_s=2000$ for CVaR.

%% ─── NAVIER–STOKES ────────────────────────────────────────────────────────
\subsection{Navier--Stokes boundary control}\label{sec:experiments-navierstokes}
\begin{figure}[htbp]
\centering
\includegraphics[width=0.65\linewidth]{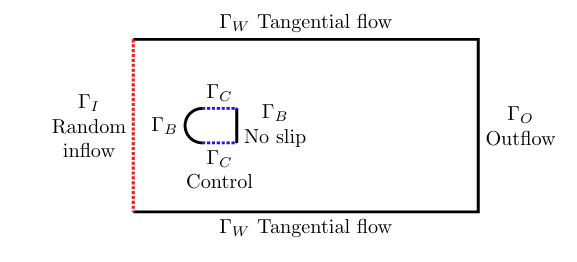}
\caption{Domain geometry and boundary decomposition for the Navier--Stokes
  experiment, adapted from~\cite{LuoOLearyRoseberryChenGhattas25}.  $\Gamma_I$: inflow (log-normal velocity); $\Gamma_O$: outflow
  (traction-free); $\Gamma_W$: slip channel walls; $\Gamma_B$: no-slip
  bluff-body surface; $\Gamma_C$: normal-actuation control boundary.}
\label{fig:navierstokes-setup}
\end{figure}

Next, we consider the control of incompressible flow in a two-dimensional channel with a bluff body obstacle. The domain
$\Omega=(0,2)\times(0,1)$ contains a square obstacle with side length $0.2$ and a semicircular nose of radius $0.1$, both centered near $(0.5,0.5)$; \Cref{fig:navierstokes-setup}, adapted from~\cite{LuoOLearyRoseberryChenGhattas25}, shows the domain geometry and boundary decomposition.  The velocity--pressure pair $(u,p)$ (here $u$ denotes the flow velocity, consistent with the state variable of \Cref{sec:setting}) satisfies the steady incompressible Navier--Stokes equations
\begin{equation}\label{eq:ns-pde}
  (u\cdot\nabla)u + \nabla p - \mu_{\mathrm{visc}}\,\Delta u = 0,\qquad
  \nabla\cdot u = 0 \quad\hbox{in }\Omega,
\end{equation}
with viscosity $\mu_{\mathrm{visc}}=0.005$, corresponding to a moderate Reynolds number $\mathrm{Re}=UL/\mu_{\mathrm{visc}}\approx 40$ based on the obstacle width $L=0.2$ and the mean inflow speed $U\approx 1$.The boundary $\partial\Omega$ decomposes into five disjoint parts: the inflow $\Gamma_I$, outflow $\Gamma_O$, channel walls
$\Gamma_W$, bluff-body surface $\Gamma_B$, and control boundary $\Gamma_C$
(see \Cref{fig:navierstokes-setup}).  The boundary conditions are:
\begin{alignat}{3}
  u &= \exp(m)\,e_1 && \quad\text{on }\Gamma_I, \label{eq:ns-bc-inflow}\\
  T(u,p)\,\mathbf{n} &= 0    && \quad\text{on }\Gamma_O, \label{eq:ns-bc-outflow}\\
  u\cdot\mathbf{n} = 0,\quad T(u,p)\,\mathbf{n}\cdot\tau &= 0
                     && \quad\text{on }\Gamma_W, \label{eq:ns-bc-wall}\\
  u &= 0             && \quad\text{on }\Gamma_B, \label{eq:ns-bc-body}\\
  u &= \varphi(z)\,\mathbf{n}   && \quad\text{on }\Gamma_C. \label{eq:ns-bc-control}
\end{alignat}
Here $e_1=(1,0)$; $\mathbf{n}$ is the outward unit normal; $\tau$ is the unit
tangent; $T(u,p)=-pI+\mu_{\mathrm{visc}}(\nabla u+\nabla u^T)$ is the stress tensor; and $\varphi(z)$ is the control profile we want to optimize.  The inflow velocity on $\Gamma_I$ is the trace of a two-dimensional log-normal random field, $u|_{\Gamma_I}=\exp(m)|_{\Gamma_I}\,e_1$, with
$m\sim\mathcal{N}(\bar m,\mathcal{C})$, $\bar m=0$, and covariance operator
$\mathcal{C}=\mathcal{A}^{-2}$, where $\mathcal{A}=-\gamma\Delta+\delta I$,
$\gamma=1.0$, $\delta=5.0$, with homogeneous Neumann boundary conditions on $\partial\Omega$. These covariance parameters are chosen so that the SAA ground-truth sample sizes remain tractable.
The resulting uncertainty is strongly correlated: the correlation length $\sqrt{8\gamma/\delta}\approx1.26$ exceeds the height of the inflow boundary. The spatial average of the pointwise standard deviation of \(m\) along \(\Gamma_I\) is approximately \(0.250\), which is computed from $1000$ samples of \(m\) with seed \(11\). 
The control
profile in~\eqref{eq:ns-bc-control} is parameterized by $18$ cubic B-spline basis functions $\{\varphi_i\}_{i=1}^{18}$ on the given knot vectors of the top and bottom control arcs of $\Gamma_C$,
\[
  \varphi(z)(\mathbf{x}) = \sum_{i=1}^{18} z_i\,\varphi_i(\mathbf{x}),
\]
with nine basis functions on each arc.  The control vector $z\in\mathbb{R}^{18}$ is subject to box constraints $z_i\in[-2,2]$.  The QoI is the velocity-tracking misfit
\[
  Q(u)=\int_{\Omega_0}|u-u_{\rm tar}|^2\,dx,\qquad
  \Omega_0=(0.6,2)\times(0,1),\quad u_{\rm tar}=(1,0).
\]
For both risk objectives the penalty is the squared $L^2(\Gamma_C)$ norm of the boundary profile,
\[
  P(z)=\int_{\Gamma_C}\lvert\varphi(z)\rvert^2\,ds.
\]
The state and parameter fields are discretized on a triangular mesh with spacing approximately $0.02$, using Taylor--Hood $P_2/P_1$
elements for $(u,p)$ and quadratic continuous Galerkin elements for $m$, giving a parameter dimension of $\dim(m)=18921$.
Since $m$ enters the state equation only through its trace on $\Gamma_I$, the parameter-to-QoI map depends only on the $101$  degrees of freedom of $m$ on $\Gamma_I$, and the effective parameter dimension of this problem is much smaller than $\dim(m)$; in particular, the $N=50$ retained Hessian eigenpairs (see below) amount to about half of the maximal possible rank of the Hessian.

We compute the KLE and HEP
decomposition directions and the $N=50$ dominant
eigenpairs in the same manner as the semilinear case, and once again, we use the smooth
approximation parameter $\varepsilon=10^{-4}$. To estimate
the conditional expectation part of the mixture quadratic CVaR surrogate, we use $K_i=5\times 10^3$ samples per component. The SAA baseline adopts the same
$\varepsilon=10^{-4}$, and the
ground-truth objective is evaluated by SAA with $5000$ samples.

\begin{figure}[htbp]
\centering
\includegraphics[width=\linewidth]{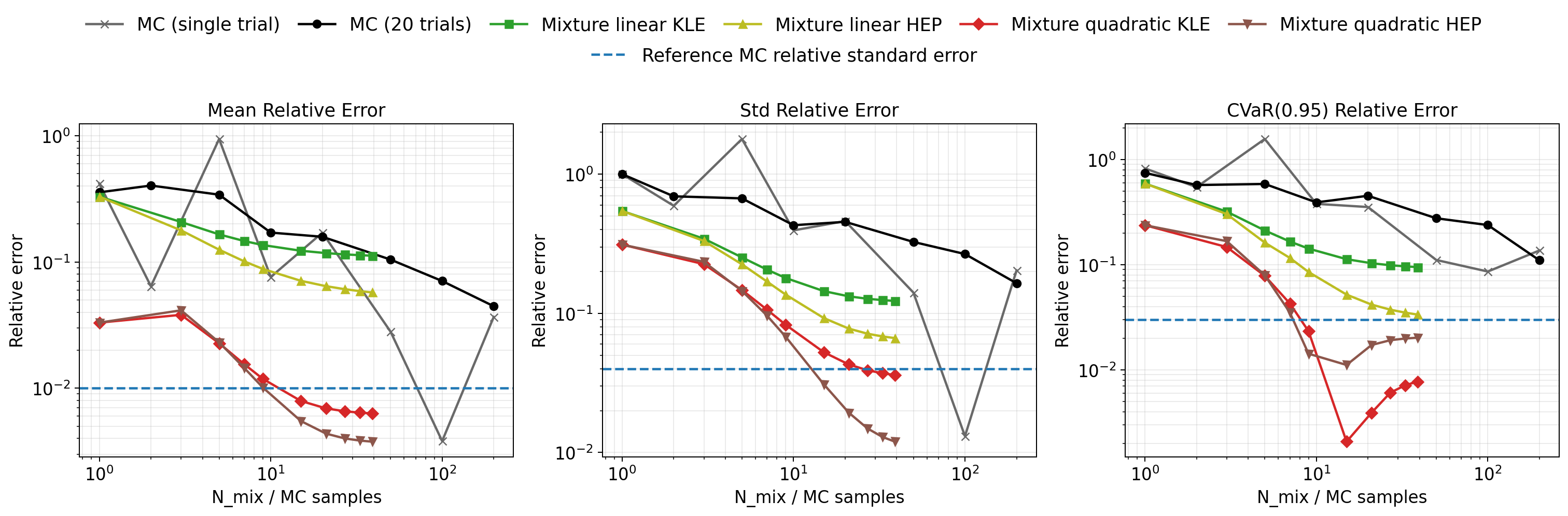}
\caption{Static approximation error for the Navier--Stokes boundary-control
  problem.
  Left to right: relative error in mean, standard deviation, and
  $\CVaR_{0.95}$ at the zero control $z=0$, as the mixture budget
  $N_{\mathrm{mix}}$ or SAA sample size $N_s$ increases.  Gray: single
  SAA trial; black: average relative error over $20$ repetitions; dashed: relative Monte Carlo
  sampling error of the $5000$-sample reference estimate of each statistic,
  computed by scaling the average relative error at SAA $N_s=100$ by
  $\sqrt{100/5000}$.}
\label{fig:navierstokes-approx-error}
\end{figure}

We first compare the approximation accuracy of different surrogates at the fixed control $z=0$.  \Cref{fig:navierstokes-approx-error} shows the relative
error in the mean, standard deviation, and $\CVaR_{0.95}$ as $N_{\rm mix}$ or
$N_s$ increases.  As $N_{\rm mix}$
grows, the mixture quadratic surrogates reduce the error substantially relative
to the single-expansion Taylor model.  In the CVaR panel the KLE quadratic
mixture attains the smallest error near intermediate budgets, while the HEP
quadratic curve remains consistently below the linear mixtures, reflecting the
stronger nonlinearity of the flow map.
The dashed line is the relative Monte Carlo sampling error of the $5000$-sample
reference estimate of each statistic. The dip of the KLE curve in the CVaR panel
is again an overshoot of the reference, as in \Cref{sec:experiments-semilinear}.

For the mean--variance optimization, we set $\beta=1$ and initialize all methods
at $z=0$, then optimize with L-BFGS-B (maximum iterations $600$, function
tolerance $10^{-12}$, gradient tolerance $10^{-4}$, maximum line-search steps
$20$).
At the SAA ($N_s=500$) optimizer, $\E[Q]=1.4460{\times}10^{-1}$ and
$\beta\Var[Q]=1.8700{\times}10^{-2}$.
All Taylor and mixture Taylor
surrogates converge smoothly; the SAA runs show less regular convergence histories, and
smaller sample sizes require more iterations to reach the prescribed
first-order tolerance.  The corresponding optimization history is shown in \Cref{fig:app-ns-mv-convergence} of the supplementary material.
Optimization results are collected in
\Cref{tab:navierstokes-mv-summary}, whose error measures are defined similarly to the semilinear case.

\begin{table}[htbp]
\centering\small
\caption{Navier--Stokes mean--variance optimization results ($\beta=1$).
  True objective evaluated by SAA with $5000$ samples.
  The relative Monte Carlo sampling error of the $5000$-sample reference
  objective $J_{\mathrm{true}}(z^\ast)$ is $1.5{\times}10^{-2}$
  (SAA $N_s=100$ average relative error over $20$ trials, seeds $10001$--$10020$,
  scaled by $\sqrt{100/5000}$).
  Total solves: nonlinear state solves\,/\,linear solves over the run (k${}=10^3$),
  computed as the number of objective evaluations (including line search) times
  the per-evaluation counts of \Cref{tab:work-mv}.
  A horizontal rule separates Taylor/mixture from SAA methods.
  SAA rows are single random trials.}
\label{tab:navierstokes-mv-summary}
\begin{tabular}{@{}lccccc@{}}
\toprule
Method & Iter. & State solves/iter. & Total solves & Opt.\ rel.\ err. & $J_{\rm true}(z^\ast)$ \\ \midrule
Linear Taylor           & 32 &   1 & 35\,/\,105          & $6.882{\times}10^{-1}$ & $1.7121{\times}10^{-1}$ \\
Quadratic Taylor        & 22 &   1 & 26\,/\,8\,918       & $1.029{\times}10^{-1}$ & $1.6497{\times}10^{-1}$ \\
Mixture linear KLE      & 27 &  11 & 363\,/\,1\,089      & $2.730{\times}10^{-1}$ & $1.6451{\times}10^{-1}$ \\
Mixture linear HEP      & 30 &  11 & 363\,/\,1\,089      & $1.821{\times}10^{-1}$ & $1.6403{\times}10^{-1}$ \\
Mixture quadratic KLE   & 26 &  11 & 352\,/\,121k        & $2.683{\times}10^{-2}$ & $1.6377{\times}10^{-1}$ \\
Mixture quadratic HEP   & 23 &  11 & 308\,/\,106k        & $1.932{\times}10^{-2}$ & $1.6373{\times}10^{-1}$ \\ \midrule
SAA, $N_s=10$           & 49 &  10 & 620\,/\,620         & $2.417{\times}10^{-1}$ & $1.6586{\times}10^{-1}$ \\
SAA, $N_s=20$           & 30 &  20 & 700\,/\,700         & $2.597{\times}10^{-2}$ & $1.6439{\times}10^{-1}$ \\
SAA, $N_s=50$           & 27 &  50 & 1\,450\,/\,1\,450   & $5.199{\times}10^{-2}$ & $1.6413{\times}10^{-1}$ \\
SAA, $N_s=100$          & 26 & 100 & 3\,000\,/\,3\,000   & $2.549{\times}10^{-2}$ & $1.6426{\times}10^{-1}$ \\
SAA, $N_s=200$          & 23 & 200 & 5\,200\,/\,5\,200   & $8.816{\times}10^{-2}$ & $1.6530{\times}10^{-1}$ \\
SAA, $N_s=500$          & 35 & 500 & 21.0k\,/\,21.0k     & $9.100{\times}10^{-2}$ & $1.6430{\times}10^{-1}$ \\
\bottomrule
\end{tabular}
\end{table}

For CVaR optimization, we choose $\alpha=0.95$ and employ the same sequential warm-starting as in the semilinear
CVaR experiments.  We optimize with L-BFGS-B (maximum iterations $1200$,
function tolerance $10^{-20}$, gradient tolerance $10^{-4}$, maximum
line-search steps $50$).  All Taylor-based models exhibit stable
descent throughout, while low-sample SAA runs
exhibit large projected-gradient oscillations, which we attribute to the near-nonsmoothness of the low-sample objective discussed in \Cref{sec:experiments-semilinear}. The corresponding optimization history is shown in \Cref{fig:app-ns-cvar-convergence} of the supplementary material.
Specifically, the runs with
$N_s\in\{10,20,50\}$ terminate early due to line-search failure, leaving
projected-gradient norms near $10^{-1}$; all remaining SAA runs ($N_s\ge 100$)
and all Taylor-based methods converge to the prescribed tolerance.  Results are
summarized in \Cref{tab:navierstokes-cvar-summary}; as in \Cref{sec:experiments-semilinear}, iteration counts and optimization histories exclude the warm-start initializer.

\begin{table}[htbp]
\centering\small
\caption{Navier--Stokes CVaR optimization results ($\alpha=0.95$).
  True objective evaluated by SAA with $5000$ samples.
  The relative Monte Carlo sampling error of the $5000$-sample reference
  objective $J_{\mathrm{true}}(z^\ast)$ is $2.6{\times}10^{-2}$
  (SAA $N_s=100$ average relative error over $20$ trials, seeds $10001$--$10020$,
  scaled by $\sqrt{100/5000}$).
  Total solves: nonlinear state solves\,/\,linear solves over the run (k${}=10^3$),
  computed as the number of objective evaluations (including line search) times
  the per-evaluation counts of \Cref{tab:work-mv}, and including the warm-start runs
  (linear Taylor and, for the mixture quadratic runs, quadratic Taylor).
  A horizontal rule separates Taylor/mixture from SAA methods.
  SAA rows are single random trials; mixture/Taylor runs use sequential warm-starting.}
\label{tab:navierstokes-cvar-summary}
\begin{tabular}{@{}lccccc@{}}
\toprule
Method & Iter. & State solves/iter. & Total solves & Opt.\ rel.\ err. & $J_{\rm true}(z^\ast)$ \\ \midrule
Linear Taylor           &  89 &   1 & 124\,/\,372         & $9.087{\times}10^{-1}$ & $6.5519{\times}10^{-1}$ \\
Quadratic Taylor        &  50 &   1 & 204\,/\,27.8k       & $2.096{\times}10^{-1}$ & $5.9041{\times}10^{-1}$ \\
Mixture linear KLE      &  20 &  11 & 388\,/\,1\,164      & $1.818{\times}10^{-1}$ & $5.3206{\times}10^{-1}$ \\
Mixture linear HEP      &  20 &  11 & 377\,/\,1\,131      & $1.104{\times}10^{-1}$ & $5.2613{\times}10^{-1}$ \\
Mixture quadratic KLE   &  77 &  11 & 1\,271\,/\,394k     & $3.567{\times}10^{-2}$ & $5.2321{\times}10^{-1}$ \\
Mixture quadratic HEP   &  76 &  11 & 1\,128\,/\,345k     & $2.536{\times}10^{-2}$ & $5.2332{\times}10^{-1}$ \\ \midrule
SAA, $N_s=10$           & 191 &  10 & 4\,690\,/\,4\,690   & $6.152{\times}10^{-1}$ & $6.1660{\times}10^{-1}$ \\
SAA, $N_s=20$           & 119 &  20 & 5\,240\,/\,5\,240   & $1.372{\times}10^{-1}$ & $5.5919{\times}10^{-1}$ \\
SAA, $N_s=50$           & 224 &  50 & 24.4k\,/\,24.4k     & $1.427{\times}10^{-1}$ & $5.2450{\times}10^{-1}$ \\
SAA, $N_s=100$          & 259 & 100 & 40.0k\,/\,40.0k     & $2.797{\times}10^{-2}$ & $5.2382{\times}10^{-1}$ \\
SAA, $N_s=200$          & 228 & 200 & 82.8k\,/\,82.8k     & $1.064{\times}10^{-1}$ & $5.2525{\times}10^{-1}$ \\
SAA, $N_s=500$          & 154 & 500 & 133k\,/\,133k       & $1.072{\times}10^{-1}$ & $5.2509{\times}10^{-1}$ \\
\bottomrule
\end{tabular}
\end{table}

\begin{figure}[htbp]
\centering
\begin{subfigure}[t]{0.28\textwidth}
  \centering
  \includegraphics[width=\linewidth]{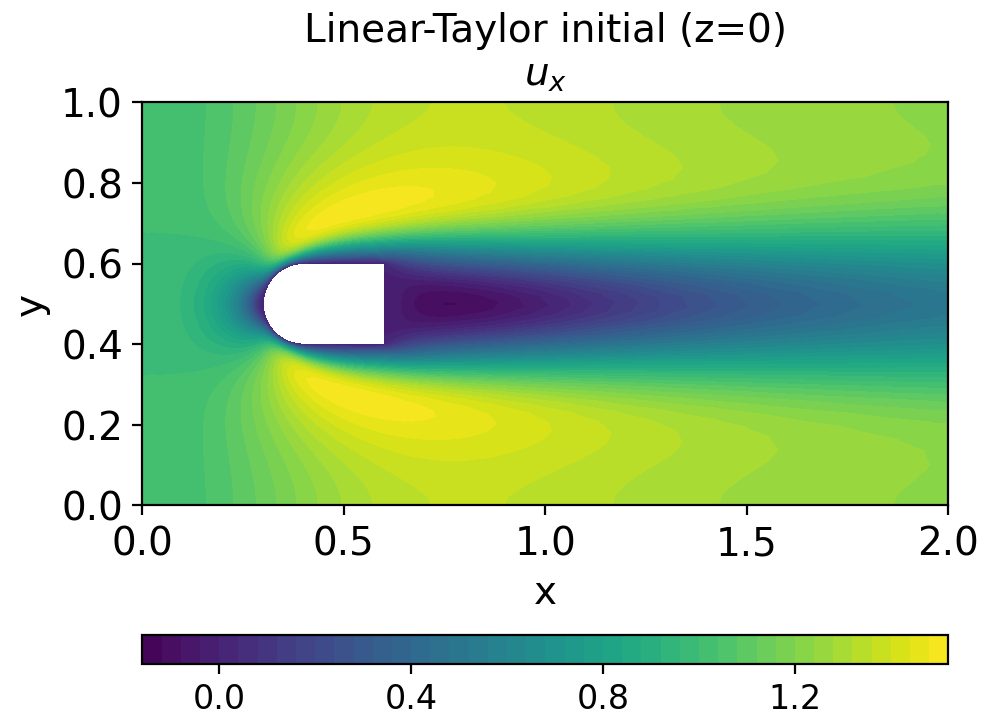}
\end{subfigure}\hfill
\begin{subfigure}[t]{0.28\textwidth}
  \centering
  \includegraphics[width=\linewidth]{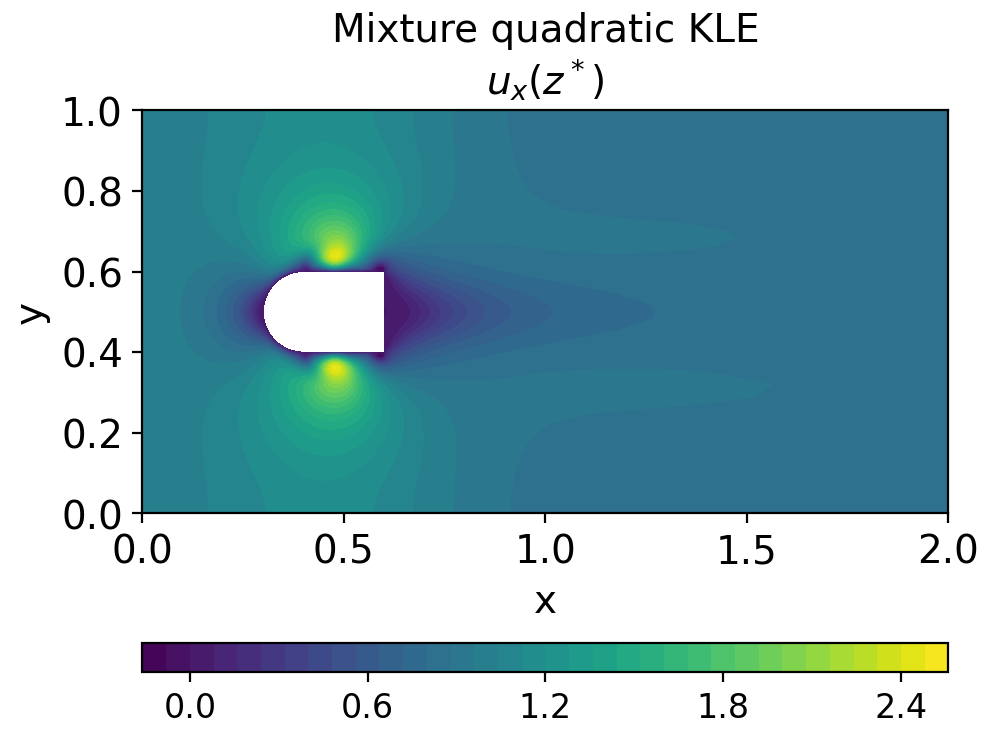}
\end{subfigure}\hfill
\begin{subfigure}[t]{0.28\textwidth}
  \centering
  \includegraphics[width=\linewidth]{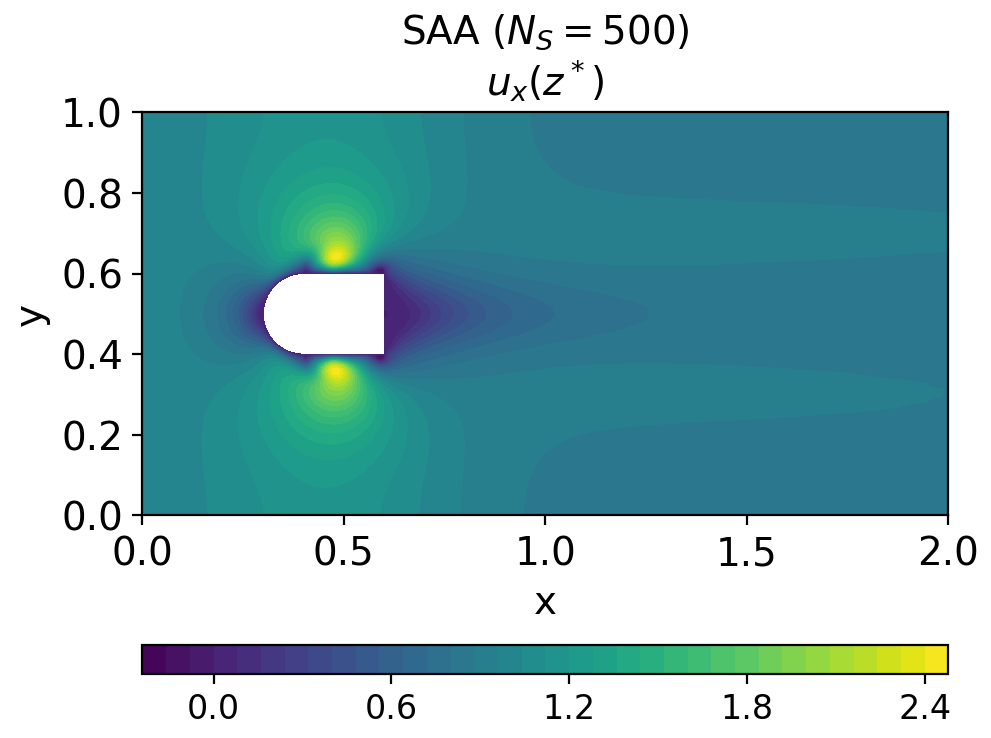}
\end{subfigure}

\begin{subfigure}[t]{0.28\textwidth}
  \centering
  \includegraphics[width=\linewidth]{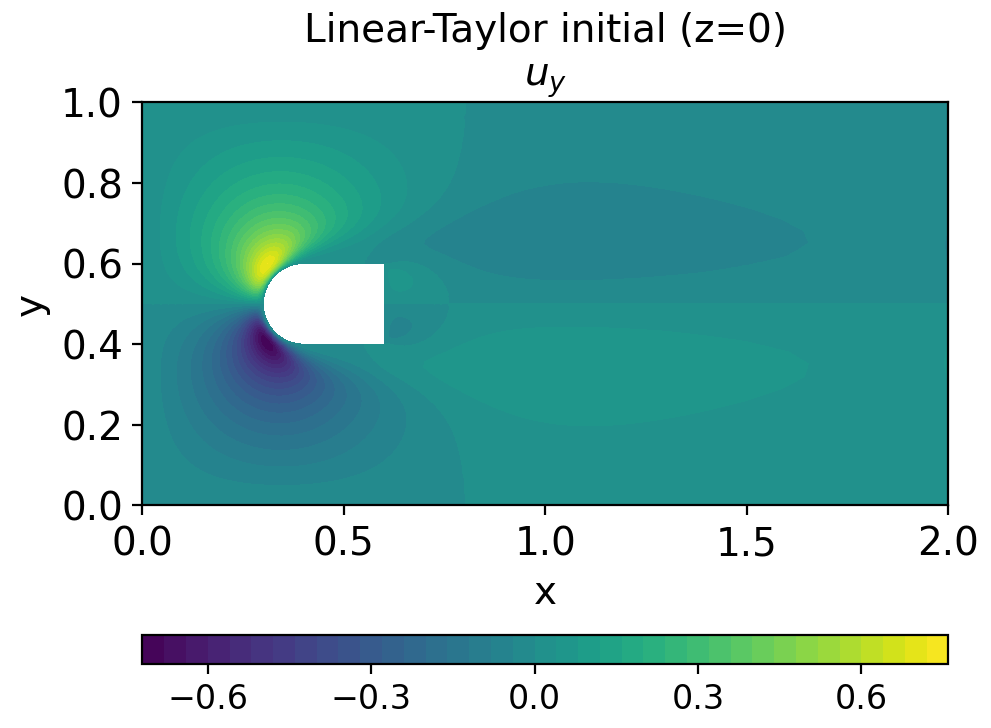}
\end{subfigure}\hfill
\begin{subfigure}[t]{0.28\textwidth}
  \centering
  \includegraphics[width=\linewidth]{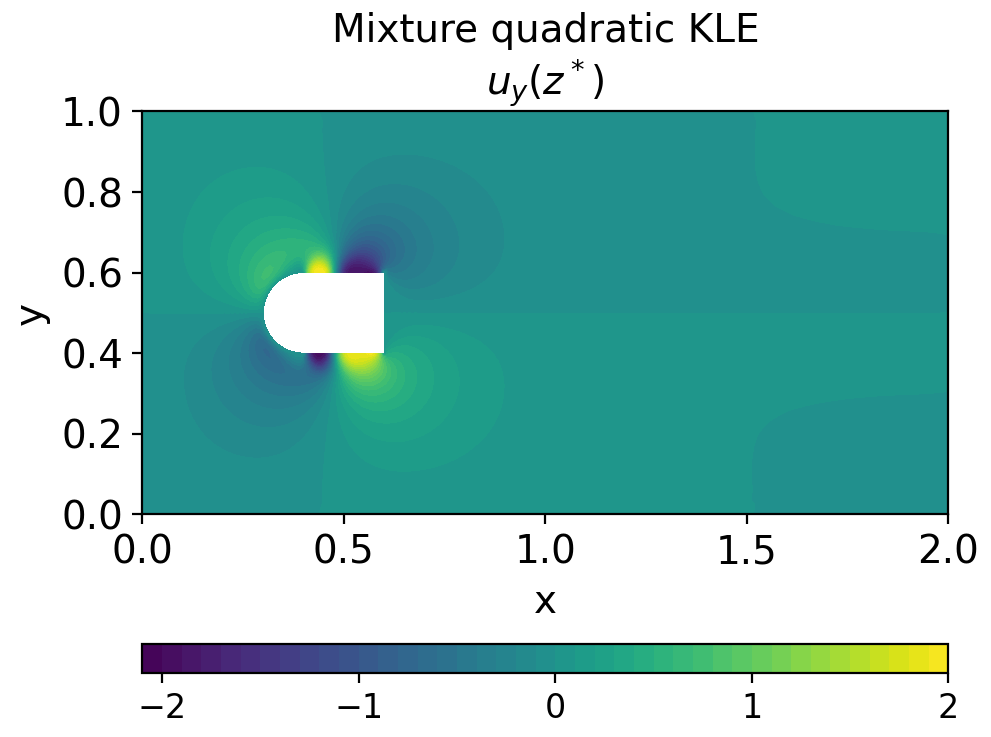}
\end{subfigure}\hfill
\begin{subfigure}[t]{0.28\textwidth}
  \centering
  \includegraphics[width=\linewidth]{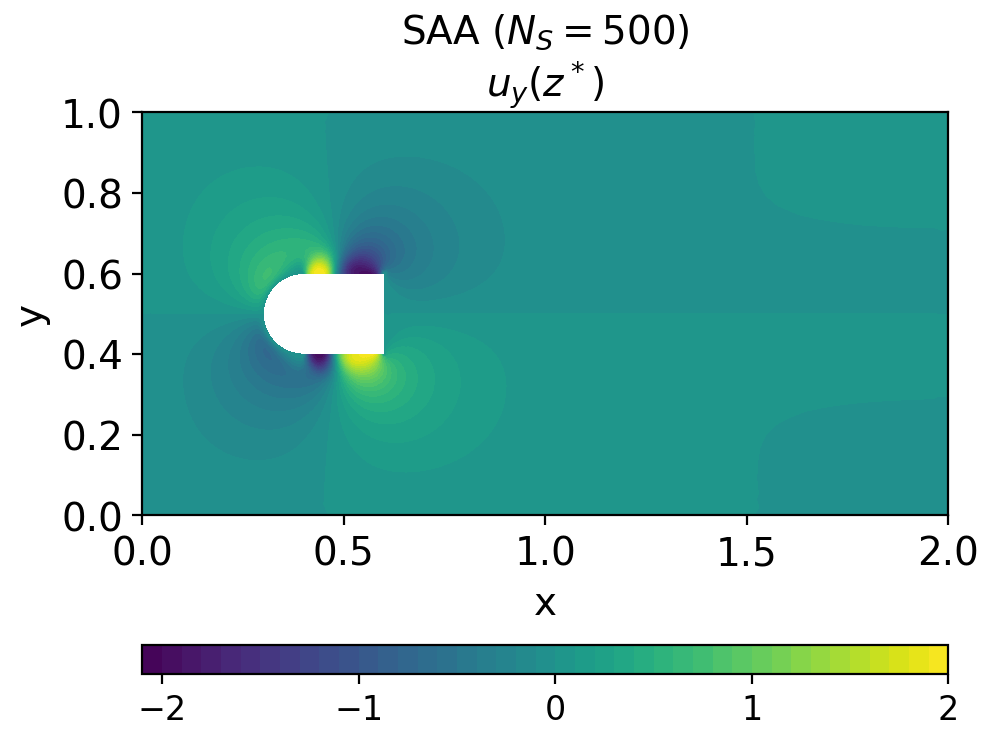}
\end{subfigure}
\caption{CVaR Navier--Stokes velocity field at $z = 0$ and optimal velocity fields obtained by mixture Taylor and SAA models.
  Columns: $z=0$, mixture quadratic KLE, SAA ($N_s=500$). Rows: $u_x$, $u_y$.}
\label{fig:app-ns-cvar-all-vxvy}
\end{figure}

CVaR optimal velocity components for the mixture quadratic KLE surrogate, SAA with $N_s=500$, and the $z=0$ initial state are shown in \Cref{fig:app-ns-cvar-all-vxvy}.
The mixture and SAA optima are close to each other and distinctly different from the uncontrolled flow.
Representative mixture quadratic HEP optimal boundary profiles and velocity components for the mean--variance objective, inflow-parameter samples, CVaR tail samples, and additional comparisons are provided in the supplementary material (\Cref{sm:navierstokes}).

For mean--variance, the mixture quadratic surrogates ($1.6373$--$1.6377{\times}10^{-1}$) and SAA with $N_s\in\{20,50,100,500\}$ ($1.6413$--$1.6439{\times}10^{-1}$) reach true objectives within $0.4\%$ of each other, well below the $1.5{\times}10^{-2}$ relative Monte Carlo sampling error of $J_{\mathrm{true}}(z^\ast)$; the single SAA run with $N_s=200$ ($1.6530{\times}10^{-1}$) illustrates the run-to-run variability of SAA. With $\beta=1$ and the small uncertainty of this example, the mean--variance problem thus does not discriminate between the methods.

For CVaR, the single-point Taylor surrogates perform poorly: the linear Taylor true objective ($6.5519{\times}10^{-1}$) is worse than SAA with $N_s=10$ ($6.1660{\times}10^{-1}$), and the quadratic Taylor ($5.9041{\times}10^{-1}$) is worse than SAA with $N_s=20$ ($5.5919{\times}10^{-1}$).
The mixture surrogates recover this loss: the mixture quadratic surrogates reach $5.2321$--$5.2332{\times}10^{-1}$, $11\%$ below the quadratic Taylor surrogate (well above the $2.6{\times}10^{-2}$ relative Monte Carlo sampling error of $J_{\mathrm{true}}(z^\ast)$) and within $0.4\%$ of the SAA runs with $N_s=50$--$500$ ($5.2382$--$5.2525{\times}10^{-1}$), which is not resolved, and the mixture linear HEP surrogate reaches $5.2613{\times}10^{-1}$, better than SAA with $N_s=20$, with about one-seventh of its total number of solves (\Cref{tab:navierstokes-cvar-summary}).
Despite the small uncertainty level and moderate nonlinearity of the current problem (the Newton solver for the Navier--Stokes state PDE converges in fewer than $5$ iterations on average; we set up the problem this way for more manageable experimental cost), we expect our methods to be more advantageous in the case of larger uncertainty and smaller viscosity (corresponding to larger Reynolds number), which are the cases in which the single-point Taylor surrogate suffers from the locality issue and fails to be accurate. A more nonlinear problem and a finer mesh will also make the computational cost of SAA prohibitively high and the Gaussian mixture Taylor approximation more useful.

\subsection{Cost comparison}\label{sec:experiments-cost}
\Cref{tab:cost-compare} compares the total solve counts of the mixture quadratic KLE runs with those of SAA runs that reach comparable true objective values, without amortization: every linear solve is counted as a full linear solve. All totals include line-search evaluations.
The semilinear mean--variance mixture run is already cheaper than SAA with $N_s=5000$ for any $r\ge1$. Denoting by $r$ the cost of one nonlinear state solve relative to that of one full linear solve, a mixture run with $S_{\mathrm{mix}}$ nonlinear and $L_{\mathrm{mix}}$ linear solves is cheaper than an SAA run with $S_{\mathrm{SAA}}$ and $L_{\mathrm{SAA}}$ solves if $r$ exceeds the break-even ratio
\[
  r^\ast = \frac{L_{\mathrm{mix}}-L_{\mathrm{SAA}}}{S_{\mathrm{SAA}}-S_{\mathrm{mix}}}.
\]
Without amortization, $r^\ast\approx 2.8$ for semilinear CVaR relative to SAA with $N_s=2000$, and $r^\ast\approx 4.8$ and $2.0$ for Navier--Stokes mean--variance and CVaR relative to SAA with $N_s=500$.

These counts, however, overstate the mixture linear cost. Each evaluation of the mixture quadratic surrogate factorizes only $3N_{\mathrm{mix}}=33$ linearized operators, and the remaining linear equations are cheap back substitutions (\Cref{sec:costmodel}).
\Cref{tab:lin-amort-timing} reports the wall-clock time of the first incremental forward and adjoint solve of each type during a regular quadratic mean--variance run. A full linear solve is at least six times as expensive as a back substitution in the semilinear problem and at least fifteen times as expensive in the Navier--Stokes problem. 
\Cref{tab:cost-compare-amort} therefore recounts the mixture linear totals as equivalent full linear solves, keeping the $33$ factorizations per evaluation and dividing the rest by $6$ (semilinear) or $15$ (Navier--Stokes). SAA adjoints are unchanged. With this amortization the mixture quadratic KLE run is cheaper than the listed SAA runs for any $r\ge1$.

\begin{table}[htbp]
\centering\small
\caption{Total solve counts without amortization (nonlinear state solves\,/\,linear solves; k${}=10^3$) of the mixture quadratic KLE runs and of SAA runs with comparable true objective values, from \Cref{tab:semilinear-mv-summary,tab:semilinear-cvar-summary,tab:navierstokes-mv-summary,tab:navierstokes-cvar-summary}. Every linear solve is counted as a full linear solve.
$\Delta J_{\rm true}$: true objective of the SAA run minus that of the mixture run, relative to the latter.
$r^\ast$: break-even ratio of the cost of a nonlinear solve to that of a full linear solve, above which the mixture run is cheaper; ``any'': the mixture run requires fewer solves for any $r\ge1$.}
\label{tab:cost-compare}
\begin{tabular}{@{}llccccc@{}}
\toprule
Problem & Objective & Mixture quad.\ KLE & SAA run & SAA & $\Delta J_{\rm true}$ & $r^\ast$ \\ \midrule
Semilinear     & MV   & 110\,/\,37.7k     & $N_s=5000$ & 40k\,/\,40k           & $+0.005\%$ & any \\
Semilinear     & CVaR & 4.10k\,/\,1\,383k & $N_s=2000$ & 368k\,/\,368k         & $+0.08\%$  & 2.8 \\
Navier--Stokes & MV   & 352\,/\,121k      & $N_s=500$  & 21.0k\,/\,21.0k       & $+0.32\%$  & 4.8 \\
Navier--Stokes & CVaR & 1\,271\,/\,394k   & $N_s=500$  & 133k\,/\,133k         & $+0.36\%$  & 2.0 \\
\bottomrule
\end{tabular}
\end{table}

\begin{table}[htbp]
\centering\small
\caption{Wall-clock times (seconds) of the first incremental forward and incremental adjoint solves during optimization of the regular quadratic mean--variance surrogate. Full linear solve: factorization plus substitution. Back substitution: reuse of an existing factorization. }
\label{tab:lin-amort-timing}
\begin{tabular}{@{}llcc@{}}
\toprule
Problem & Equation & Full linear solve & Back substitution \\ \midrule
Semilinear     & Incremental forward & $8.26{\times}10^{-3}$ & $1.31{\times}10^{-3}$ \\
               & Incremental adjoint & $8.11{\times}10^{-3}$ & $1.30{\times}10^{-3}$ \\
Navier--Stokes & Incremental forward & $3.94{\times}10^{-1}$ & $1.67{\times}10^{-2}$ \\
               & Incremental adjoint & $4.03{\times}10^{-1}$ & $2.67{\times}10^{-2}$ \\
\bottomrule
\end{tabular}
\end{table}

\begin{table}[htbp]
\centering\small
\caption{Total solve counts with amortization (nonlinear state solves\,/\,equivalent full linear solves; k${}=10^3$). For the mixture quadratic KLE surrogate, $3N_{\mathrm{mix}}=33$ linear solves per evaluation are counted as full linear solves and the rest as $1/6$ (semilinear) or $1/15$ (Navier--Stokes) of a full linear solve, from \Cref{tab:lin-amort-timing}. SAA adjoints are unchanged. $\Delta J_{\rm true}$ and $r^\ast$ are as in \Cref{tab:cost-compare}.}
\label{tab:cost-compare-amort}
\begin{tabular}{@{}llccccc@{}}
\toprule
Problem & Objective & Mixture quad.\ KLE & SAA run & SAA & $\Delta J_{\rm true}$ & $r^\ast$ \\ \midrule
Semilinear     & MV   & 110\,/\,6.56k     & $N_s=5000$ & 40k\,/\,40k           & $+0.005\%$ & any \\
Semilinear     & CVaR & 4.10k\,/\,241k    & $N_s=2000$ & 368k\,/\,368k         & $+0.08\%$  & any \\
Navier--Stokes & MV   & 352\,/\,9.05k     & $N_s=500$  & 21.0k\,/\,21.0k       & $+0.32\%$  & any \\
Navier--Stokes & CVaR & 1\,271\,/\,29.8k  & $N_s=500$  & 133k\,/\,133k         & $+0.36\%$  & any \\
\bottomrule
\end{tabular}
\end{table}

\section{Conclusions and future work}\label{sec:conclusion}
We proposed a computational framework for risk-averse PDE-constrained optimization under uncertainty with uncertain parameters modeled as Gaussian random fields and possibly nonlinear governing PDEs, based on Gaussian mixture Taylor surrogates of the mean--variance and CVaR objectives and their adjoint-based gradients. Splitting the parameter distribution along one dominant direction and expanding the parameter-to-QoI map about each component mean improves the accuracy of single-point Taylor surrogates at a per-iteration cost of $N_{\mathrm{mix}}$ nonlinear state solves and a number of linear solves set by the retained Hessian rank rather than by the parameter dimension. The component computations are independent apart from scalar reductions and can be distributed across processors.
In two examples with moderate uncertainty, the improvement over single-point surrogates was most pronounced for CVaR, where accurate tail approximation is crucial: the mixture quadratic surrogates lowered the true optimal objective by 11--16\% relative to the single-point quadratic surrogate. With $11$ nonlinear state solves per iteration, they reached true objective values comparable to SAA with thousands of samples per iteration in the semilinear problem and with up to $500$ samples in the Navier--Stokes problem. After amortizing LU factorizations, the mixture quadratic KLE runs are cheaper than these SAA runs for any nonlinear-to-linear cost ratio $r\ge1$.

Several limitations of the present framework suggest directions for future work. First, increasing the number of mixture components along a single decomposition direction exhibits diminishing returns: once the Taylor truncation error along that direction has been reduced, the remaining error is bottlenecked by the Taylor truncation error along the other, undecomposed directions. Achieving a more significant reduction in error therefore calls for multidimensional mixture decompositions.
Second, our experiments consider moderate uncertainty, and in the Navier--Stokes example the parameter enters only through its trace on the inflow boundary. The regime of large uncertainty and strong nonlinearity that motivates the method, and the dependence of the cost on the mesh resolution, remain to be tested. The comparisons of optimal objective values are also limited by the Monte Carlo sampling error of the reference objectives (relative errors $1.9{\times}10^{-3}$ and $2.9{\times}10^{-3}$ for the semilinear mean--variance and CVaR objectives, and $1.5{\times}10^{-2}$ and $2.6{\times}10^{-2}$ for Navier--Stokes) and by single SAA trials.
Third, the gradient of the quadratic CVaR surrogate neglects the component of the eigenvector multipliers outside the retained eigenspace (Remark~\ref{rem:psistar-complement}), and the HEP variants recompute $\psi_{\rm HEP}$ at every evaluation, so the adjoint gradient is not that of the composite map and L-BFGS-B is applied to a sequence of $z$-dependent surrogates (Remark~\ref{rem:hep-z}).
Fourth, reduced-order models could replace the full PDE solves at the component means, further reducing the computational cost, and the mixture surrogates could serve as control variates in Monte Carlo estimators~\cite{ChenVillaGhattas19}, combining their low cost with unbiased estimates.
Finally, higher-order Taylor expansions, made tractable via tensor-train representations by~\cite{AlgerChenGhattas20}, and more systematic multifidelity optimization frameworks, which warm-start expensive surrogates with cheaper ones, can be explored. Extending the Navier--Stokes example to larger Reynolds numbers, as suggested in \Cref{sec:experiments-navierstokes}, will likely require time-dependent state equations, since the flow past the obstacle eventually becomes unsteady.

\section*{Code Availability}
The implementation of the Gaussian mixture Taylor surrogates and the scripts
for all numerical experiments are publicly
available in the \texttt{mixture-taylor-OUU} repository at
\href{https://github.com/whao36/mixture-taylor-OUU/tree/a4f1a0ab84814a149f74c2ce729b5794031aee67}{commit \texttt{a4f1a0a}}.

\section*{Acknowledgments}
This work was supported by the US National Science Foundation under awards DMS-2245674 and DMS-2245111.
Claude and ChatGPT were used in manuscript editing. The authors assume responsibility for all content.

\bibliographystyle{siamplain}
\bibliography{references}

\begin{thebibliography}{10}

\bibitem{AlexanderianPetraStadlerEtAl17}
{\sc A.~Alexanderian, N.~Petra, G.~Stadler, and O.~Ghattas}, {\em Mean-variance
  risk-averse optimal control of systems governed by {PDEs} with random
  parameter fields using quadratic approximations}, SIAM/ASA Journal on
  Uncertainty Quantification, 5 (2017), pp.~1166--1192,
  \url{https://doi.org/10.1137/16M106306X}.

\bibitem{AlgerChenGhattas20}
{\sc N.~Alger, P.~Chen, and O.~Ghattas}, {\em Tensor train construction from
  tensor actions, with application to compression of large high order
  derivative tensors}, SIAM Journal on Scientific Computing, 42 (2020),
  pp.~A3516--A3539, \url{https://doi.org/10.1137/20M131936X}.

\bibitem{AliUllmannHinze17}
{\sc A.~A. Ali, E.~Ullmann, and M.~Hinze}, {\em Multilevel {M}onte {C}arlo
  analysis for optimal control of elliptic {PDEs} with random coefficients},
  SIAM/ASA Journal on Uncertainty Quantification, 5 (2017), pp.~466--492.

\bibitem{AntilDolgovOnwunta23}
{\sc H.~Antil, S.~Dolgov, and A.~Onwunta}, {\em {TTRISK}: {T}ensor train
  decomposition algorithm for risk averse optimization}, Numerical Linear
  Algebra with Applications, 30 (2023), p.~e2481,
  \url{https://doi.org/10.1002/nla.2481}.

\bibitem{petsc-user-ref}
{\sc S.~Balay, S.~Abhyankar, M.~F. Adams, et~al.}, {\em {PETSc}/{TAO} users
  manual}, Tech. Report ANL-21/39 - Revision 3.21, Argonne National Laboratory,
  2024, \url{https://petsc.org/release/manualpages/}.

\bibitem{BennerGugercinWillcox15}
{\sc P.~Benner, S.~Gugercin, and K.~Willcox}, {\em A survey of projection-based
  model reduction methods for parametric dynamical systems}, SIAM Review, 57
  (2015), pp.~483--531.

\bibitem{BennerOnwuntaStoll16}
{\sc P.~Benner, A.~Onwunta, and M.~Stoll}, {\em Block-diagonal preconditioning
  for optimal control problems constrained by {PDEs} with uncertain inputs},
  SIAM Journal on Matrix Analysis and Applications, 37 (2016), pp.~491--518.

\bibitem{BorziSchulz11}
{\sc A.~Borz{\`i} and V.~Schulz}, {\em Computational Optimization of Systems
  Governed by Partial Differential Equations}, vol.~8, SIAM, 2011.

\bibitem{BorziSchulzSchillingsEtAl10}
{\sc A.~Borz{\`i}, V.~Schulz, C.~Schillings, and G.~von Winckel}, {\em On the
  treatment of distributed uncertainties in {PDE}-constrained optimization},
  GAMM-Mitteilungen, 33 (2010), pp.~230--246.

\bibitem{Brent73}
{\sc R.~P. Brent}, {\em Algorithms for Minimization without Derivatives},
  Prentice-Hall, Englewood Cliffs, NJ, 1973.

\bibitem{ByrdLuNocedalEtAl95}
{\sc R.~H. Byrd, P.~Lu, J.~Nocedal, and C.~Zhu}, {\em A limited memory
  algorithm for bound constrained optimization}, SIAM Journal on Scientific
  Computing, 16 (1995), pp.~1190--1208.

\bibitem{ChaudhuriPeherstorferWillcox20}
{\sc A.~Chaudhuri, B.~Peherstorfer, and K.~Willcox}, {\em Multifidelity
  cross-entropy estimation of conditional value-at-risk for risk-averse design
  optimization}, in AIAA Scitech 2020 Forum, 2020, pp.~AIAA 2020--2129,
  \url{https://doi.org/10.2514/6.2020-2129}.

\bibitem{ChenGhattas19sparse}
{\sc P.~Chen and O.~Ghattas}, {\em Sparse polynomial approximation for optimal
  control problems constrained by elliptic {PDEs} with lognormal random
  coefficients}, arXiv preprint arXiv:1903.05547,  (2019).
\newblock \url{https://arxiv.org/abs/1903.05547}.

\bibitem{ChenGhattas20chance}
{\sc P.~Chen and O.~Ghattas}, {\em Taylor approximation for chance constrained
  optimization problems governed by partial differential equations with
  high-dimensional random parameters}, arXiv preprint arXiv:2011.09985,
  (2020).
\newblock \url{https://arxiv.org/abs/2011.09985}.

\bibitem{ChenHabermanGhattas21}
{\sc P.~Chen, M.~R. Haberman, and O.~Ghattas}, {\em Optimal design of acoustic
  metamaterial cloaks under uncertainty}, Journal of Computational Physics, 431
  (2021), p.~110114, \url{https://doi.org/10.1016/j.jcp.2020.110114}.

\bibitem{ChenQuarteroni14}
{\sc P.~Chen and A.~Quarteroni}, {\em Weighted reduced basis method for
  stochastic optimal control problems with elliptic {PDE} constraints},
  SIAM/ASA Journal on Uncertainty Quantification, 2 (2014), pp.~364--396.

\bibitem{ChenQuarteroniRozza13}
{\sc P.~Chen, A.~Quarteroni, and G.~Rozza}, {\em Stochastic optimal {R}obin
  boundary control problems of advection-dominated elliptic equations}, SIAM
  Journal on Numerical Analysis, 51 (2013), pp.~2700--2722.

\bibitem{ChenQuarteroniRozza16}
{\sc P.~Chen, A.~Quarteroni, and G.~Rozza}, {\em Multilevel and weighted
  reduced basis method for stochastic optimal control problems constrained by
  {S}tokes equations}, Numerische Mathematik, 133 (2016), pp.~67--102.

\bibitem{ChenVillaGhattas18}
{\sc P.~Chen, U.~Villa, and O.~Ghattas}, {\em Taylor approximation for
  {PDE}-constrained optimization under uncertainty: Application to turbulent
  jet flow}, Proceedings in Applied Mathematics and Mechanics, 18 (2018),
  p.~e201800466.

\bibitem{ChenVillaGhattas19}
{\sc P.~Chen, U.~Villa, and O.~Ghattas}, {\em Taylor approximation and variance
  reduction for {PDE}-constrained optimal control under uncertainty}, Journal
  of Computational Physics, 385 (2019), pp.~163--186,
  \url{https://doi.org/10.1016/j.jcp.2019.01.047}.

\bibitem{CobbHaoLiu26}
{\sc H.~Cobb, W.~Hao, and Y.~Liu}, {\em Neural networks with local converging
  inputs for efficient options pricing models}, arXiv preprint
  arXiv:2608.02778,  (2026).
\newblock \url{https://arxiv.org/abs/2608.02778}.

\bibitem{Giles15}
{\sc M.~B. Giles}, {\em Multilevel monte carlo methods}, Acta Numerica, 24
  (2015), pp.~259--328, \url{https://doi.org/10.1017/s096249291500001x}.

\bibitem{GoChen25}
{\sc J.~Go and P.~Chen}, {\em Accurate, scalable, and efficient {B}ayesian
  optimal experimental design with derivative-informed neural operators},
  Computer Methods in Applied Mechanics and Engineering, 437 (2025), p.~117845,
  \url{https://doi.org/10.1016/j.cma.2025.117845}.

\bibitem{GunzburgerLeeLee11}
{\sc M.~D. Gunzburger, H.-C. Lee, and J.~Lee}, {\em Error estimates of
  stochastic optimal {N}eumann boundary control problems}, SIAM Journal on
  Numerical Analysis, 49 (2011), pp.~1532--1552.

\bibitem{GuthKaarniojaKuoSchillingsSloan21}
{\sc P.~A. Guth, V.~Kaarnioja, F.~Y. Kuo, C.~Schillings, and I.~H. Sloan}, {\em
  A quasi-{M}onte {C}arlo method for optimal control under uncertainty},
  SIAM/ASA Journal on Uncertainty Quantification, 9 (2021), pp.~354--383.

\bibitem{GuthSchillingsWeissmann24}
{\sc P.~A. Guth, C.~Schillings, and S.~Weissmann}, {\em One-shot learning of
  surrogates in {PDE}-constrained optimization under uncertainty}, SIAM/ASA
  Journal on Uncertainty Quantification, 12 (2024), pp.~614--645,
  \url{https://doi.org/10.1137/23M1553170}.

\bibitem{HeinkenschlossKramerTakhtaganovWillcox18}
{\sc M.~Heinkenschloss, B.~Kramer, T.~Takhtaganov, and K.~Willcox}, {\em
  Conditional-value-at-risk estimation via reduced-order models}, SIAM/ASA
  Journal on Uncertainty Quantification, 6 (2018), pp.~1395--1423,
  \url{https://doi.org/10.1137/17M1160069}.

\bibitem{HesthavenRozzaStamm15}
{\sc J.~S. Hesthaven, G.~Rozza, and B.~Stamm}, {\em Certified Reduced Basis
  Methods for Parametrized Partial Differential Equations}, SpringerBriefs in
  Mathematics, Springer, 2015.

\bibitem{HinzePinnauUlbrichEtAl08}
{\sc M.~Hinze, R.~Pinnau, M.~Ulbrich, and S.~Ulbrich}, {\em Optimization with
  {PDE} Constraints}, vol.~23, Springer, 2008.

\bibitem{HongHuLiu14}
{\sc L.~J. Hong, Z.~Hu, and G.~Liu}, {\em {M}onte {C}arlo methods for
  value-at-risk and conditional value-at-risk: A review}, ACM Transactions on
  Modeling and Computer Simulation, 24 (2014), pp.~22:1--22:37.

\bibitem{HouLeeManouzi11}
{\sc L.~S. Hou, J.~Lee, and H.~Manouzi}, {\em Finite element approximations of
  stochastic optimal control problems constrained by stochastic elliptic
  {PDEs}}, Journal of Mathematical Analysis and Applications, 384 (2011),
  pp.~87--103.

\bibitem{KouriHeinkenschlossRidzalEtAl14}
{\sc D.~P. Kouri, M.~Heinkenschloss, D.~Ridzal, and B.~van Bloemen~Waanders},
  {\em Inexact objective function evaluations in a trust-region algorithm for
  {PDE}-constrained optimization under uncertainty}, SIAM Journal on Scientific
  Computing, 36 (2014), pp.~A3011--A3029.

\bibitem{KouriHeinkenschlossRidzalEtAl13}
{\sc D.~P. Kouri, M.~Heinkenschloss, D.~Ridzal, and B.~G. van
  Bloemen~Waanders}, {\em A trust-region algorithm with adaptive stochastic
  collocation for {PDE} optimization under uncertainty}, SIAM Journal on
  Scientific Computing, 35 (2013), pp.~A1847--A1879.

\bibitem{KouriSurowiec16}
{\sc D.~P. Kouri and T.~M. Surowiec}, {\em Risk-averse {PDE}-constrained
  optimization using the conditional value-at-risk}, SIAM Journal on
  Optimization, 26 (2016), pp.~365--396,
  \url{https://doi.org/10.1137/140954556}.

\bibitem{KouriSurowiec18}
{\sc D.~P. Kouri and T.~M. Surowiec}, {\em Existence and optimality conditions
  for risk-averse {PDE}-constrained optimization}, SIAM/ASA Journal on
  Uncertainty Quantification, 6 (2018), pp.~787--815,
  \url{https://doi.org/10.1137/16M1086613}.

\bibitem{KunothSchwab13}
{\sc A.~Kunoth and C.~Schwab}, {\em Analytic regularity and {GPC} approximation
  for control problems constrained by linear parametric elliptic and parabolic
  {PDEs}}, SIAM Journal on Control and Optimization, 51 (2013), pp.~2442--2471.

\bibitem{KunothSchwab16}
{\sc A.~Kunoth and C.~Schwab}, {\em Sparse adaptive tensor {G}alerkin
  approximations of stochastic {PDE}-constrained control problems}, SIAM/ASA
  Journal on Uncertainty Quantification, 4 (2016), pp.~1034--1059.

\bibitem{LindgrenRueLindstroem11}
{\sc F.~Lindgren, H.~Rue, and J.~Lindstr{\"o}m}, {\em An explicit link between
  {G}aussian fields and {G}aussian {M}arkov random fields: the stochastic
  partial differential equation approach}, Journal of the Royal Statistical
  Society: Series B (Statistical Methodology), 73 (2011), pp.~423--498,
  \url{https://doi.org/10.1111/j.1467-9868.2011.00777.x}.

\bibitem{LoggMardalWells12}
{\sc A.~Logg, K.-A. Mardal, and G.~N. Wells}, eds., {\em Automated Solution of
  Differential Equations by the Finite Element Method}, vol.~84 of Lecture
  Notes in Computational Science and Engineering, Springer, 2012,
  \url{https://doi.org/10.1007/978-3-642-23099-8}.

\bibitem{LuPestourieYaoEtAl21}
{\sc L.~Lu, R.~Pestourie, W.~Yao, Z.~Wang, F.~Verdugo, and S.~G. Johnson}, {\em
  Physics-informed neural networks with hard constraints for inverse design},
  SIAM Journal on Scientific Computing, 43 (2021), pp.~B1105--B1132,
  \url{https://doi.org/10.1137/21M1397908}.

\bibitem{LuoChenChenGhattas24}
{\sc D.~Luo, J.~Chen, P.~Chen, and O.~Ghattas}, {\em {Gaussian} mixture
  {Taylor} approximations of risk measures constrained by {PDEs} with
  {Gaussian} random field inputs}, arXiv preprint arXiv:2408.06615,  (2024).
\newblock \url{https://arxiv.org/abs/2408.06615}.

\bibitem{luo2024soupy}
{\sc D.~Luo, P.~Chen, T.~O'Leary-Roseberry, U.~Villa, and O.~Ghattas}, {\em
  {SOUPy}: Stochastic {PDE}-constrained optimization under high-dimensional
  uncertainty in {Python}}, Journal of Open Source Software, 9 (2024), p.~6101,
  \url{https://doi.org/10.21105/joss.06101}.

\bibitem{LuoOLearyRoseberryChenGhattas25}
{\sc D.~Luo, T.~O'Leary-Roseberry, P.~Chen, and O.~Ghattas}, {\em Efficient
  {PDE}-constrained optimization under high-dimensional uncertainty using
  derivative-informed neural operators}, SIAM Journal on Scientific Computing,
  47 (2025), pp.~C899--C931, \url{https://doi.org/10.1137/23M1569292}.

\bibitem{LuoOLearyRoseberryChenGhattas25dim}
{\sc D.~Luo, T.~O'Leary-Roseberry, P.~Chen, and O.~Ghattas}, {\em Dimension
  reduction for derivative-informed operator learning: An analysis of
  approximation errors}, Journal of Machine Learning Research, 27 (2026),
  pp.~1--94, \url{http://jmlr.org/papers/v27/25-1861.html}.

\bibitem{NgWillcox14}
{\sc L.~W.~T. Ng and K.~E. Willcox}, {\em Multifidelity approaches for
  optimization under uncertainty}, International Journal for Numerical Methods
  in Engineering, 100 (2014), pp.~746--772.

\bibitem{OLearyRoseberryChenVillaGhattas24}
{\sc T.~O'Leary-Roseberry, P.~Chen, U.~Villa, and O.~Ghattas}, {\em
  Derivative-informed neural operator: An efficient framework for
  high-dimensional parametric derivative learning}, Journal of Computational
  Physics, 496 (2024), p.~112555,
  \url{https://doi.org/10.1016/j.jcp.2023.112555}.

\bibitem{PagnoncelliAhmedShapiro09}
{\sc B.~K. Pagnoncelli, S.~Ahmed, and A.~Shapiro}, {\em Sample average
  approximation method for chance constrained programming: Theory and
  applications}, Journal of Optimization Theory and Applications, 142 (2009),
  pp.~399--416.

\bibitem{PeherstorferWillcoxGunzburger16}
{\sc B.~Peherstorfer, K.~Willcox, and M.~Gunzburger}, {\em Optimal model
  management for multifidelity monte carlo estimation}, {SIAM} Journal on
  Scientific Computing, 38 (2016), pp.~A3163--A3194,
  \url{https://doi.org/10.1137/15M1046472}.

\bibitem{QiuBridgesChen24}
{\sc Y.~Qiu, N.~Bridges, and P.~Chen}, {\em Derivative-enhanced deep operator
  network}, in Advances in Neural Information Processing Systems, vol.~37,
  2024.

\bibitem{QuarteroniManzoniNegri15}
{\sc A.~Quarteroni, A.~Manzoni, and F.~Negri}, {\em Reduced Basis Methods for
  Partial Differential Equations: An Introduction}, vol.~92, Springer, 2015.

\bibitem{RasmussenWilliams06}
{\sc C.~E. Rasmussen and C.~K.~I. Williams}, {\em Gaussian Processes for
  Machine Learning}, MIT Press, Cambridge, MA, 2006.

\bibitem{RockafellarUryasev00}
{\sc R.~T. Rockafellar and S.~Uryasev}, {\em Optimization of conditional
  value-at-risk}, The Journal of Risk, 2 (2000), pp.~21--41,
  \url{https://doi.org/10.21314/jor.2000.038}.

\bibitem{RosseelWells12}
{\sc E.~Rosseel and G.~N. Wells}, {\em Optimal control with stochastic {PDE}
  constraints and uncertain controls}, Computer Methods in Applied Mechanics
  and Engineering, 213--216 (2012), pp.~152--167.

\bibitem{RozzaHuynhPatera08}
{\sc G.~Rozza, D.~B.~P. Huynh, and A.~T. Patera}, {\em Reduced basis
  approximation and a posteriori error estimation for affinely parametrized
  elliptic coercive partial differential equations}, Archives of Computational
  Methods in Engineering, 15 (2008), pp.~229--275.

\bibitem{SaibabaLeeKitanidis16}
{\sc A.~K. Saibaba, J.~Lee, and P.~K. Kitanidis}, {\em Randomized algorithms
  for generalized {H}ermitian eigenvalue problems with application to computing
  {K}arhunen{\textendash}{L}o{\`{e}}ve expansion}, Numerical Linear Algebra
  with Applications, 23 (2016), pp.~314--339,
  \url{https://doi.org/10.1002/nla.2026}.

\bibitem{SchillingsSchmidtSchulz11}
{\sc C.~Schillings, S.~Schmidt, and V.~Schulz}, {\em Efficient shape
  optimization for certain and uncertain aerodynamic design}, Computers \&
  Fluids, 46 (2011), pp.~78--87.

\bibitem{ShapiroDentchevaRuszczynski09}
{\sc A.~Shapiro, D.~Dentcheva, and A.~Ruszczy{\'n}ski}, {\em Lectures on
  Stochastic Programming: Modeling and Theory}, Society for Industrial and
  Applied Mathematics, 2009.

\bibitem{Stuart10}
{\sc A.~M. Stuart}, {\em Inverse problems: {A} {B}ayesian perspective}, Acta
  Numerica, 19 (2010), pp.~451--559,
  \url{https://doi.org/10.1017/S0962492910000061}.

\bibitem{TianShenHaoSiChenZhu26}
{\sc Z.~Tian, K.~Shen, W.~Hao, P.~Si, P.~Chen, and W.~Zhu}, {\em {LD-EnFF}:
  Latent-dynamics ensemble flow filtering for data assimilation with sparse
  observations}, arXiv preprint arXiv:2610.04034,  (2026).
\newblock \url{https://arxiv.org/abs/2610.04034}.

\bibitem{TieslerKirbyXiuEtAl12}
{\sc H.~Tiesler, R.~M. Kirby, D.~Xiu, and T.~Preusser}, {\em Stochastic
  collocation for optimal control problems with stochastic {PDE} constraints},
  SIAM Journal on Control and Optimization, 50 (2012), pp.~2659--2682.

\bibitem{TongLuDingWang25}
{\sc Y.~Tong, Q.~Lu, S.~Ding, and X.~Wang}, {\em A parametric reduced-order
  model based on tensor decomposition for unstructured mesh data}, Journal of
  Computational Physics, 541 (2025), p.~114300,
  \url{https://doi.org/10.1016/j.jcp.2025.114300}.

\bibitem{VanBarelVandewalle19}
{\sc A.~Van~Barel and S.~Vandewalle}, {\em Robust optimization of {PDE}s with
  random coefficients using a multilevel {M}onte {C}arlo method}, SIAM/ASA
  Journal on Uncertainty Quantification, 7 (2019), pp.~174--202,
  \url{https://doi.org/10.1137/17M1155892}.

\bibitem{VillaPetraGhattas21}
{\sc U.~Villa, N.~Petra, and O.~Ghattas}, {\em {HIPPYlib}: An extensible
  software framework for large-scale inverse problems governed by {PDE}s:
  {P}art {I}: Deterministic inversion and linearized {B}ayesian inference}, ACM
  Transactions on Mathematical Software, 47 (2021),
  \url{https://doi.org/10.1145/3428447}.

\bibitem{virtanen2020scipy}
{\sc P.~Virtanen, R.~Gommers, T.~E. Oliphant, et~al.}, {\em {SciPy} 1.0:
  Fundamental algorithms for scientific computing in {Python}}, Nature Methods,
  17 (2020), pp.~261--272, \url{https://doi.org/10.1038/s41592-020-0772-5}.

\bibitem{VittaldevRussell16}
{\sc V.~Vittaldev and R.~P. Russell}, {\em Multidirectional {G}aussian
  {M}ixture models for nonlinear uncertainty propagation}, Computer Modeling in
  Engineering \& Sciences, 111 (2016), pp.~83--117,
  \url{https://doi.org/10.3970/cmes.2016.111.083}.

\bibitem{WangBhouriPerdikaris21}
{\sc S.~Wang, M.~A. Bhouri, and P.~Perdikaris}, {\em Fast {PDE}-constrained
  optimization via self-supervised operator learning}, arXiv preprint
  arXiv:2110.13297,  (2021).
\newblock \url{https://arxiv.org/abs/2110.13297}.

\bibitem{ZouKouriAquino22}
{\sc Z.~Zou, D.~P. Kouri, and W.~Aquino}, {\em A locally adapted reduced-basis
  method for solving risk-averse {PDE}-constrained optimization problems},
  SIAM/ASA Journal on Uncertainty Quantification, 10 (2022), pp.~1629--1651,
  \url{https://doi.org/10.1137/21M1411342}.

\end{thebibliography}

\clearpage
\phantomsection
\section*{Supplementary Material}
\addcontentsline{toc}{section}{Supplementary Material}
\setcounter{section}{0}
\renewcommand{\thesection}{S\arabic{section}}
\renewcommand{\thesubsection}{\thesection.\arabic{subsection}}

\FloatBarrier
\section{Univariate splitting parameters}\label{sm:split-library}
The mixture construction in the main text uses the library of \cite{VittaldevRussell16}, obtained by minimizing the $L^2$ distance
between $\sum_{i=1}^{N_{\mathrm{mix}}} w_i\,\cN(\mu_i,\sigma^2)$ and
$\cN(0,1)$ subject to a common component variance $\sigma^2$ prescribed as a
function of $N_{\mathrm{mix}}$. We use their Rule~1,
$\sigma^2=1/N_{\mathrm{mix}}$, for odd $N_{\mathrm{mix}}\le 39$.
\Cref{sm:tab-split-nmix11} lists the weights, means, and common standard
deviation for the value $N_{\mathrm{mix}}=11$ used in all numerical
experiments.

\begin{table}[htbp]
\centering
\caption{Univariate splitting parameters from the Rule~1 library of
\cite{VittaldevRussell16} for $N_{\mathrm{mix}}=11$: weights $w_i$, means
$\mu_i$, where $i$ is the cluster index, and common standard deviation $\sigma=1/\sqrt{11}\approx0.3015113446$.}
\label{sm:tab-split-nmix11}
\begin{tabular}{crr}
\toprule
$i$ & $w_i$ & $\mu_i$ \\
\midrule
$1$  & $0.006119905830$ & $-2.6705371803$ \\
$2$  & $0.025450156637$ & $-2.0286898729$ \\
$3$  & $0.066271547803$ & $-1.4776974828$ \\
$4$  & $0.124222315214$ & $-0.9679707299$ \\
$5$  & $0.177920903737$ & $-0.4793716643$ \\
$6$  & $0.200030341560$ & $\phantom{-}0.0000000000$ \\
$7$  & $0.177920903737$ & $\phantom{-}0.4793716643$ \\
$8$  & $0.124222315214$ & $\phantom{-}0.9679707299$ \\
$9$  & $0.066271547803$ & $\phantom{-}1.4776974828$ \\
$10$ & $0.025450156637$ & $\phantom{-}2.0286898729$ \\
$11$ & $0.006119905830$ & $\phantom{-}2.6705371803$ \\
\bottomrule
\end{tabular}
\end{table}

\FloatBarrier
\section{Adjoint-based gradients of the mixture mean--variance surrogates}\label{sm:mv-grad}
This section records the variations of the mean--variance Lagrangians \eqref{eq:lag-mv-lin} and \eqref{eq:lag-mv-quad} of the main text, the resulting multiplier equations, and the computational procedure. The control gradients themselves are \eqref{eq:zgrad-mv-lin} and \eqref{eq:zgrad-mv-quad}.

\subsection{Mixture linear mean--variance}
\label{sm:grad-mv-lin}
Setting the variations of \eqref{eq:lag-mv-lin} with respect to the multipliers to zero recovers the
component state equations
\begin{equation}\label{eq:state-mv-lin}
  \inner{v_i^*}{\partial_v \bar r_i} = 0
  \quad \forall v_i^*,\ \forall i,
\end{equation}
which are solved for the states $u_i$, and the adjoint equations
\begin{equation}\label{eq:adj-mv-lin}
  \inner{u_i^*}{\partial_u \bar r_i + \partial_u \bar Q_i} = 0
  \quad \forall u_i^*,\ \forall i,
\end{equation}
which are solved for the adjoints $v_i$.

Next, taking the variation of
\eqref{eq:lag-mv-lin} with respect to $v_i$ gives the equation for $u_i^*$,
\begin{equation}\label{eq:ustar-mv-lin}
  \inner{\tilde v_i}{\partial_{vu}\bar r_i\, u_i^*}
  = -2\beta \inner{\tilde v_i}{\partial_{vm}\bar r_i\,(\cC_i \partial_m \bar r_i)}
  \quad \forall \tilde v_i,\ \forall i,
\end{equation}
and the variation with respect to $u_i$ gives the equation for $v_i^*$,
\begin{equation}\label{eq:vstar-mv-lin}
\begin{aligned}
  \inner{\tilde u_i}{\partial_{uv}\bar r_i\, v_i^*}
  = & -\inner{\tilde u_i}{\Bigl(1 + 2\beta \bar Q_i - 2\beta \textstyle\sum_{l=1}^{N_{\mathrm{mix}}} w_l \bar Q_l\Bigr)\partial_u \bar Q_i}
  \\
  & - 2\beta \inner{\tilde u_i}{\partial_{um}\bar r_i\,(\cC_i \partial_m \bar r_i)}
  - \inner{\tilde u_i}{(\partial_{uu}\bar r_i + \partial_{uu}\bar Q_i)\, u_i^*}
  \quad \forall \tilde u_i,\ \forall i.
\end{aligned}
\end{equation}
With the states, adjoints, and multipliers in hand, the control gradient is
\eqref{eq:zgrad-mv-lin}.
Evaluating \eqref{eq:zgrad-mv-lin} requires solving $N_{\mathrm{mix}}$ nonlinear
state equations \eqref{eq:state-mv-lin} together with $3N_{\mathrm{mix}}$ linear
equations \eqref{eq:adj-mv-lin}, \eqref{eq:ustar-mv-lin}, and
\eqref{eq:vstar-mv-lin}.

\subsection{Mixture quadratic mean--variance}
\label{sm:grad-mv-quad}
To compute the $z$-gradient, we first set the variations of \eqref{eq:lag-mv-quad} with respect to the state and
adjoint multipliers to zero, which recovers the same state equation \eqref{eq:state-mv-lin}
and adjoint equation \eqref{eq:adj-mv-lin} as in the linear case, which are solved
for $u_i$ and $v_i$, respectively.

With $u_i$ and $v_i$ available, the GEP \eqref{eq:geig-mv-quad} must be solved for
the eigenpairs $(d_{i,j},\psi_{ij})$.  Since $Q_{mm}(\bar m_i)$ is accessible only
through its action on a direction $\psi_{ij}$, we solve this GEP using the double-pass
randomized algorithm of \cite{ChenVillaGhattas19}, which draws $N+p$ random
directions, where $p$ is an oversampling parameter, and applies the Hessian action
twice to each (once per pass) to compute the top $N$ eigenpairs.
Beyond the normalization $\inner{\psi_{ij}}{\cC_i^{-1}\psi_{ij}}=1$ in
\eqref{eq:geig-mv-quad}, the eigenvectors are $\cC_i^{-1}$-orthonormal,
$\inner{\psi_{ij}}{\cC_i^{-1}\psi_{il}}=\delta_{jl}$: since $Q_{mm}(\bar m_i)$ and
$\cC_i^{-1}$ are self-adjoint, eigenvectors of \eqref{eq:geig-mv-quad} with distinct
eigenvalues are $\cC_i^{-1}$-orthogonal, and the randomized eigensolver returns a
$\cC_i^{-1}$-orthonormal set by construction. We use this property below and in the CVaR
derivation of \Cref{sm:cvar-grad}.
Each Hessian action along a direction $\psi_{ij}$ is evaluated matrix-free via
\eqref{eq:hess-action-mv-quad}: we first solve the incremental state equation
\begin{equation}\label{eq:incstate-mv-quad}
  \inner{\hat v_{ij}^*}{\partial_{vu}\bar r_i\,\hat u_{ij} + \partial_{vm}\bar r_i\,\psi_{ij}} = 0
  \quad \forall \hat v_{ij}^*
\end{equation}
for $\hat u_{ij}\in\cU$, and then the incremental adjoint equation
\begin{equation}\label{eq:incadj-mv-quad}
  \inner{\hat u_{ij}^*}{\partial_{uv}\bar r_i\,\hat v_{ij} + \bigl(\partial_{uu}\bar r_i + \partial_{uu}\bar Q_i\bigr)\hat u_{ij} + \partial_{um}\bar r_i\,\psi_{ij}} = 0
  \quad \forall \hat u_{ij}^*
\end{equation}
for $\hat v_{ij}\in\cV$.  Since the algorithm uses $N+p$ random directions, each
requiring two Hessian actions, solving the GEP costs $2(N+p)$ incremental state
solves and $2(N+p)$ incremental adjoint solves per component.

Next, we proceed with solving the multipliers $\{\psi_{ij}^*,\hat u_{ij}^*,\hat v_{ij}^*\}$.
We assume eigenvalues of distinct magnitude, $|d_{i,j}|\ne |d_{i,l}|$ for $j\ne l$, which is often the case in practice.

Let $M_{\mathrm{q}} := \sum_{i=1}^{N_{\mathrm{mix}}} w_i\,\mu_i^{\mathrm{quad}}$
denote the mixture mean \eqref{eq:mix-mean-quad}.
Then, the variation of
$\cL_{\mathrm{quad}}^{\mathrm{MV}}$ with respect to $d_{i,j}$ gives
\begin{equation}\label{eq:dJ-dd-mv-quad}
\inner{\psi_{ij}^*}{\cC_i^{-1}\psi_{ij}}
= \tfrac12+\beta d_{i,j}+\beta(\mu_i^{\mathrm{quad}}-M_{\mathrm{q}}).
\end{equation}
To determine $\psi_{ij}^*$, we expand it in the retained eigenbasis
\begin{equation}\label{eq:coeff-psi-mv-quad-expand}
  \psi_{ij}^* = \sum_{l=1}^{N} c_{ijl}\,\psi_{il},
\end{equation}
where $c_{ijl}$ are scalar coefficients to be determined.
Since $J_{\mathrm{quad}}^{\mathrm{MV}}$ depends on $\psi_{ij}$ only through the eigenvalue $d_{i,j}$, the $\psi_{ij}$-variation has no source term and this representation is exact: stationarity holds for all test directions in $\cM$, not only in $\mathrm{span}\{\psi_{il}\}$.
Expanding the Hessian action in the eigenvalue term of \eqref{eq:lag-mv-quad} via \eqref{eq:hess-action-mv-quad} and holding $\hat u_{ij}$ and $\hat v_{ij}$ fixed, the variation of $\cL_{\mathrm{quad}}^{\mathrm{MV}}$ with respect to $\psi_{ij}$ in the direction $\tilde\psi\in\cM$ is
\begin{equation}\label{eq:dL-dpsi-mv-quad}
\begin{aligned}
  0 &= \inner{\psi_{ij}^*}{\partial_{mm}\bar r_i\,\tilde\psi - d_{i,j}\cC_i^{-1}\tilde\psi}
  + 2 d_{i,j}^* \inner{\tilde\psi}{\cC_i^{-1}\psi_{ij}}
  \\
  &\quad
  + \inner{\hat v_{ij}^*}{\partial_{vm}\bar r_i\,\tilde\psi}
  + \inner{\hat u_{ij}^*}{\partial_{um}\bar r_i\,\tilde\psi}
  \qquad \forall \tilde\psi\in\cM.
\end{aligned}
\end{equation}
The first pairing comes from the expanded eigenvalue constraint; the last two pairings come from the $\psi_{ij}$-terms in the last two lines of \eqref{eq:lag-mv-quad}.
When the incremental state and adjoint equations hold for the direction $\psi_{ij}^*$, i.e., when \eqref{eq:uhatstar-mv-quad}--\eqref{eq:vhatstar-mv-quad} below hold, the Hessian action satisfies
\begin{equation}\label{eq:hess-action-mv-quad-star}
  \inner{\psi_{ij}^*}{Q_{mm}(\bar m_i)\,\tilde\psi}
  =
  \inner{\psi_{ij}^*}{\partial_{mm}\bar r_i\,\tilde\psi}
  + \inner{\hat u_{ij}^*}{\partial_{um}\bar r_i\,\tilde\psi}
  + \inner{\hat v_{ij}^*}{\partial_{vm}\bar r_i\,\tilde\psi}.
\end{equation}
Substituting \eqref{eq:hess-action-mv-quad-star} into \eqref{eq:dL-dpsi-mv-quad} therefore yields
\begin{equation}\label{eq:dL-dpsi-mv-quad-red}
  \inner{\psi_{ij}^*}{\bigl(Q_{mm}(\bar m_i)-d_{i,j}\cC_i^{-1}\bigr)\tilde\psi}
  + 2 d_{i,j}^* \inner{\tilde\psi}{\cC_i^{-1}\psi_{ij}}
  = 0
  \qquad \forall \tilde\psi\in\cM.
\end{equation}
Testing \eqref{eq:dL-dpsi-mv-quad-red} against $\psi_{il}$, and using the GEP~\eqref{eq:geig-mv-quad} together with $\cC_i^{-1}$-orthonormality, gives
\begin{equation}\label{eq:coeff-psi-mv-quad}
  (d_{i,l}-d_{i,j})\,c_{ijl} + 2d_{i,j}^*\,\delta_{lj} = 0.
\end{equation}
For $l\neq j$, the assumption of distinct eigenvalue magnitudes ($|d_{i,l}|\neq|d_{i,j}|$) forces $c_{ijl}=0$.
For $l=j$, the first term vanishes, giving $d_{i,j}^*=0$.
Hence $\psi_{ij}^* = c_{ijj}\,\psi_{ij}$, and \eqref{eq:dJ-dd-mv-quad} with $\inner{\psi_{ij}}{\cC_i^{-1}\psi_{ij}}=1$ supplies $c_{ijj}$:
\begin{equation}\label{eq:mult-psi-mv-quad}
  \psi_{ij}^*
  = \Bigl(\tfrac12+\beta d_{i,j}+\beta\bigl(\mu_i^{\mathrm{quad}}-M_{\mathrm{q}}\bigr)\Bigr)\psi_{ij},
  \qquad \forall j.
\end{equation}

Setting the variation of $\cL_{\mathrm{quad}}^{\mathrm{MV}}$
with respect to $\hat v_{ij}$ to zero and substituting
\eqref{eq:hess-action-mv-quad} gives the equation for $\hat u_{ij}^*$:
\begin{equation}\label{eq:uhatstar-mv-quad}
  \inner{\tilde v_i}{\partial_{vu}\bar r_i\,\hat u_{ij}^*}
  = -\inner{\tilde v_i}{\partial_{vm}\bar r_i\,\psi_{ij}^*}
  \qquad \forall \tilde v_i \in \cV,
\end{equation}
which has the same structure as the incremental state equation
\eqref{eq:incstate-mv-quad} with $\psi_{ij}$ replaced by $\psi_{ij}^*$.
By linearity and uniqueness, using \eqref{eq:mult-psi-mv-quad},
\begin{equation}\label{eq:uhatstar-mv-quad-result}
  \hat u_{ij}^*
  = \Bigl(\tfrac12+\beta d_{i,j}+\beta\bigl(\mu_i^{\mathrm{quad}}-M_{\mathrm{q}}\bigr)\Bigr)\hat u_{ij},
  \forall j.
\end{equation}
Setting the variation with respect to $\hat u_{ij}$ to zero gives the equation for $\hat v_{ij}^*$:
\begin{equation}\label{eq:vhatstar-mv-quad}
  \inner{\tilde u_i}{\partial_{uv}\bar r_i\,\hat v_{ij}^*}
  = -\inner{\tilde u_i}{\bigl(\partial_{uu}\bar r_i+\partial_{uu}\bar Q_i\bigr)\hat u_{ij}^*
    + \partial_{um}\bar r_i\,\psi_{ij}^*}
  \qquad \forall \tilde u_i \in \cU,
\end{equation}
which has the same structure as the incremental adjoint equation
\eqref{eq:incadj-mv-quad} with $\psi_{ij}$ replaced by $\psi_{ij}^*$ and
$\hat u_{ij}$ replaced by $\hat u_{ij}^*$.
By uniqueness and \eqref{eq:mult-psi-mv-quad}--\eqref{eq:uhatstar-mv-quad-result},
\begin{equation}\label{eq:vhatstar-mv-quad-result}
  \hat v_{ij}^*
  = \Bigl(\tfrac12+\beta d_{i,j}+\beta\bigl(\mu_i^{\mathrm{quad}}-M_{\mathrm{q}}\bigr)\Bigr)\hat v_{ij},
  \qquad j=1,\ldots,N.
\end{equation}
No additional solves are needed for these multipliers.  The remaining
multipliers $u_i^*$ and $v_i^*$ are obtained by taking the variations of
\eqref{eq:lag-mv-quad} with respect to $v_i$ and $u_i$, respectively.
Taking the variation with respect to $v_i$ yields the equation for $u_i^*$:
find $u_i^*\in\cU$ such that
\begin{equation}\label{eq:ustar-mv-quad}
\begin{aligned}
  \inner{\tilde v_i}{\partial_{vu}\bar r_i\, u_i^*}
  &= -2\beta\inner{\tilde v_i}{\partial_{vm}\bar r_i\,(\cC_i\partial_m\bar r_i)}
  \\
  &\quad
  -\sum_{j=1}^{N}\Bigl[
    \inner{\tilde v_i}{\partial_{vmu}\bar r_i\,\hat u_{ij}\,\psi_{ij}^*
    +\partial_{vmm}\bar r_i\,\psi_{ij}\,\psi_{ij}^*}
  \Bigr]
  \\
  &\quad
  -\sum_{j=1}^{N}\Bigl[
    \inner{\tilde v_i}{\partial_{vuu}\bar r_i\,\hat u_{ij}\,\hat u_{ij}^*
    +\partial_{vum}\bar r_i\,\psi_{ij}\,\hat u_{ij}^*}
  \Bigr]
  \quad\forall\tilde v_i\in\cV,\ \forall i.
\end{aligned}
\end{equation}
Taking the variation with respect to $u_i$ yields the equation for $v_i^*$: find $v_i^*\in\cV$ such that
\begin{equation}\label{eq:vstar-mv-quad}
\begin{aligned}
  \inner{\tilde u_i}{\partial_{uv}\bar r_i\, v_i^*}
  &= -\Bigl(1 + 2\beta\bigl(\mu_i^{\mathrm{quad}} - M_{\mathrm{q}}\bigr)\Bigr)\inner{\tilde u_i}{\partial_u\bar Q_i}
  -2\beta\inner{\tilde u_i}{\partial_{um}\bar r_i\,(\cC_i\partial_m\bar r_i)}
  \\& \quad
  -\inner{\tilde u_i}{(\partial_{uu}\bar r_i+\partial_{uu}\bar Q_i)\,u_i^*}
  \\
  &\quad
  -\sum_{j=1}^{N}\Bigl[
    \inner{\tilde u_i}{\partial_{umv}\bar r_i\,\hat v_{ij}\,\psi_{ij}^*
    +\partial_{umu}\bar r_i\,\hat u_{ij}\,\psi_{ij}^*
    +\partial_{umm}\bar r_i\,\psi_{ij}\,\psi_{ij}^*}
  \Bigr]
  \\
  &\quad
  -\sum_{j=1}^{N}\Bigl[
    \inner{\tilde u_i}{\partial_{uvu}\bar r_i\,\hat u_{ij}\,\hat v_{ij}^*
    +\partial_{uvm}\bar r_i\,\psi_{ij}\,\hat v_{ij}^*}
  \Bigr]
  \\
  &\quad
  -\sum_{j=1}^{N}\Bigl[
    \inner{\tilde u_i}{\partial_{uuv}\bar r_i\,\hat v_{ij}\,\hat u_{ij}^*
    +\partial_{uuu}\bar r_i\,\hat u_{ij}\,\hat u_{ij}^*
    +\partial_{uuu}\bar Q_i\,\hat u_{ij}\,\hat u_{ij}^*
    +\partial_{uum}\bar r_i\,\psi_{ij}\,\hat u_{ij}^*}
  \Bigr]
  \\ & \quad \forall\tilde u_i\in\cU,\ \forall i,
\end{aligned}
\end{equation}
where all third-order derivative tensors are evaluated at $(u_i,v_i,\bar m_i,z)$,
and the coefficient $1 + 2\beta(\mu_i^{\mathrm{quad}} - M_{\mathrm{q}})$ of the
first right-hand-side term arises from
$\partial J_{\mathrm{quad}}^{\mathrm{MV}}/\partial \bar Q_i
= w_i\bigl(1 + 2\beta(\mu_i^{\mathrm{quad}} - M_{\mathrm{q}})\bigr)$,
in analogy with the coefficient of $\partial_u \bar Q_i$ in \eqref{eq:vstar-mv-lin}.

The control gradient is then \eqref{eq:zgrad-mv-quad}.
The double-pass algorithm applies the Hessian to an orthonormal test basis rather
than to the computed eigenvectors $\psi_{ij}$ themselves; after
\texttt{doublePassG} returns the eigenpairs, the implementation therefore
reapplies the Hessian to each retained eigenvector to obtain
$\hat u_{ij}$ and $\hat v_{ij}$.
The full procedure is summarized in \Cref{alg:mv-quad-grad}.

\begin{algorithm}[H]
\caption{Per-iteration gradient computation for $J_{\mathrm{quad}}^{\mathrm{MV}}(z)$}
\label{alg:mv-quad-grad}
\begin{algorithmic}[1]
\REQUIRE Current iterate $z$; mixture parameters $\{(w_i,\bar m_i,\cC_i)\}_{i=1}^{N_{\mathrm{mix}}}$;
         number of Hessian eigenmodes $N$; risk parameter $\beta$.
\FOR{$i = 1,\ldots,N_{\mathrm{mix}}$}
  \STATE Solve state equation \eqref{eq:state-generic} for $u_i\in\cU$.
  \STATE Solve adjoint equation \eqref{eq:adjoint-generic} for $v_i\in\cV$.
  \STATE Solve the GEP \eqref{eq:geig-mv-quad} via the randomized double-pass algorithm
         \cite{SaibabaLeeKitanidis16,AlexanderianPetraStadlerEtAl17,ChenVillaGhattas19}
         using $N+p$ random directions and $2(N+p)$ Hessian actions (each requiring one
         solve of \eqref{eq:incstate-mv-quad} and one of \eqref{eq:incadj-mv-quad});
         obtain the $\cC_i^{-1}$-orthonormal eigenpairs $\{(d_{i,j},\psi_{ij})\}_{j=1}^N$.
  \FOR{$j = 1,\ldots,N$}
    \STATE Apply the Hessian to $\psi_{ij}$ (one solve of \eqref{eq:incstate-mv-quad} and one of \eqref{eq:incadj-mv-quad}) to obtain $\hat u_{ij},\hat v_{ij}$.
    \STATE Set multipliers $\psi_{ij}^*,\hat u_{ij}^*,\hat v_{ij}^*$ via \eqref{eq:mult-psi-mv-quad}, \eqref{eq:uhatstar-mv-quad-result}, and \eqref{eq:vhatstar-mv-quad-result}.
  \ENDFOR
  \STATE Solve for $u_i^*\in\cU$ from \eqref{eq:ustar-mv-quad} and
         $v_i^*\in\cV$ from \eqref{eq:vstar-mv-quad}.
\ENDFOR
\STATE Assemble objective $J_{\mathrm{quad}}^{\mathrm{MV}}(z)$ via \eqref{eq:mv-quad-obj}
       and gradient $D_z J_{\mathrm{quad}}^{\mathrm{MV}}$ via \eqref{eq:zgrad-mv-quad}.
\end{algorithmic}
\end{algorithm}

\clearpage
\FloatBarrier
\section{Adjoint-based gradients of the mixture CVaR surrogates}\label{sm:cvar-grad}
This section derives the adjoint-based $z$-gradients of the mixture linear and quadratic CVaR surrogates, together with the $t$-gradient of the quadratic CVaR objective. The corresponding Lagrangians and gradient formulas are \eqref{eq:lag-cvar-lin}--\eqref{eq:tgrad-cvar-quad} in the main text. Notation and the corresponding mean--variance derivations follow \Cref{sm:mv-grad}.

\subsection{z-gradient for mixture linear surrogates of CVaR objective}
\label{sec:grad-cvar-lin}
For the linear CVaR objective \eqref{eq:cvar-lin-obj}, the VaR $t^*$
depends on $z$ implicitly through $(\bar Q_i, s_i)$, where
$s_i^2 = \inner{\partial_m\bar r_i}{\cC_i\partial_m\bar r_i}$ after the adjoint
substitution $Q_m(\bar m_i)\to\partial_m\bar r_i$.
This implicit dependence, however, contributes nothing to the gradient:
differentiating \eqref{eq:cvar-lin-obj} with respect to $t^*$ gives
\begin{equation}\label{eq:tstar-envelope}
  1 - \frac{1}{1-\alpha}
  \sum_{i=1}^{N_{\mathrm{mix}}} w_i
  \left(1-\Phi\!\left(\frac{t^* - \bar Q_i}{s_i}\right)\right),
\end{equation}
where we have used the identity $\phi'(x)=-x\phi(x)$ in differentiating the
Gaussian tail terms.
This expression vanishes by the VaR equation \eqref{eq:var-mix-lin}, so
$t^*$ may be treated as fixed when differentiating with respect to $z$.
With the state and adjoint constraints appended through multipliers
$\{u_i^*\},\{v_i^*\}$, the Lagrangian is \eqref{eq:lag-cvar-lin}.
We first solve the state equation \eqref{eq:state-mv-lin} for $u_i$ and the adjoint
equation \eqref{eq:adj-mv-lin} for $v_i$, as in the linear mean-variance case.
Then, taking the variation with respect to $v_i$ gives
\begin{equation}\label{eq:ustar-cvar-lin}
  \inner{\tilde v_i}{\partial_{vu}\bar r_i\, u_i^*}
  = -\frac{\phi\!\left(\frac{t^*-\bar Q_i}{s_i}\right)}{(1-\alpha)\,s_i}
  \inner{\tilde v_i}{\partial_{vm}\bar r_i\,(\cC_i \partial_m \bar r_i)}
  \quad \forall \tilde v_i,\ \forall i,
\end{equation}
which is solved for $u_i^*$, while the variation with respect to $u_i$ gives
\begin{equation}\label{eq:vstar-cvar-lin}
\begin{aligned}
  \inner{\tilde u_i}{\partial_{uv}\bar r_i\, v_i^*}
  = & -\frac{1-\Phi\!\left(\frac{t^*-\bar Q_i}{s_i}\right)}{1-\alpha}
  \inner{\tilde u_i}{\partial_u \bar Q_i}
  \\
  & - \frac{\phi\!\left(\frac{t^*-\bar Q_i}{s_i}\right)}{(1-\alpha)\,s_i}
  \inner{\tilde u_i}{\partial_{um}\bar r_i\,(\cC_i \partial_m \bar r_i)}
  \\
  & - \inner{\tilde u_i}{(\partial_{uu}\bar r_i + \partial_{uu}\bar Q_i)\, u_i^*}
  \quad \forall \tilde u_i,\ \forall i,
\end{aligned}
\end{equation}
which is solved for $v_i^*$.

Finally, the control gradient is \eqref{eq:zgrad-cvar-lin}.
As in the linear mean--variance case, evaluating \eqref{eq:zgrad-cvar-lin}
requires $N_{\mathrm{mix}}$ nonlinear state solves and $3N_{\mathrm{mix}}$ linear
solves, plus the negligible scalar root finding for $t^*$ in
\eqref{eq:var-mix-lin}.

\subsection{z-gradient and t-gradient for mixture quadratic surrogates of CVaR objective}
\label{sec:grad-cvar-quad}
The quadratic CVaR objective \eqref{eq:cvar-quad-obj} jointly optimizes over the control $z$ and the auxiliary scalar $t$; we therefore treat $(z,t)$ as an augmented optimization variable and derive both z- and t-gradients.  Different from the quadratic mean-variance case, the quadratic CVaR objective has no closed-form expression. To evaluate the quadratic approximation of the CVaR, we must explicitly sample from the GRF and use the samplewise quadratic Taylor approximation
\begin{equation}\label{eq:quad-sample}
  Q_{\mathrm{quad},i}^{(k)}
  = \bar Q_i
  + \inner{\partial_m \bar r_i}{m_i^{(k)} - \bar m_i}_\cM
  + \frac12 \sum_{j=1}^{N} d_{i,j} \inner{\cC_i^{-1}\psi_{ij}}{m_i^{(k)} - \bar m_i}_\cM^2,
\end{equation}
with $(d_{i,j},\psi_{ij})$ given by \eqref{eq:geig-mv-quad} and the adjoint substitution $Q_m(\bar m_i)\to\partial_m\bar r_i$ applied. See \eqref{eq:cvar-quad-obj} for the complete objective expression. To make the objective differentiable, the positive-part function is replaced by the smooth approximation \eqref{eq:smooth-plus}. Differentiating the smooth approximation gives
\begin{equation}\label{eq:smooth-plus-deriv}
  \frac{d}{dx}(x)_\varepsilon^+
  =
  \begin{cases}
    0, & x \le 0,\\[4pt]
    \dfrac{3x^2}{\varepsilon^2} - \dfrac{2x^3}{\varepsilon^3}, & 0 < x < \varepsilon,\\[6pt]
    1, & x \ge \varepsilon,
  \end{cases}
\end{equation}
and we define
\begin{equation}\label{eq:Eik}
  E_{ik}(t) := \left.\frac{d}{dx}(x)_\varepsilon^+\right|_{x = Q_{\mathrm{quad},i}^{(k)} - t}, 
\end{equation}
which appears repeatedly below.

Introducing multipliers as in \Cref{sec:grad-mv-quad}, the Lagrangian is \eqref{eq:lag-cvar-quad},
where $\hat{J}_{\mathrm{quad}}^{\mathrm{CVaR}}(z,t)$ is defined in \eqref{eq:cvar-quad-obj}.  As in \Cref{sec:grad-mv-quad}, we first
solve the state and adjoint equations for $u_i$ and $v_i$, then solve the GEP
\eqref{eq:geig-mv-quad} via the randomized double-pass algorithm using the
matrix-free Hessian action \eqref{eq:hess-action-mv-quad}; this costs $2(N+p)$
incremental state solves and $2(N+p)$ incremental adjoint solves per component, after
which the $\cC_i^{-1}$-orthonormal eigenpairs $(d_{i,j},\psi_{ij})$ are available.

Next, we turn our attention to the adjoint pair $(d_{i,j}^*,\psi_{ij}^*)$.
Unlike the MV-quadratic case, where this expansion is exact, we approximate $\psi_{ij}^*$ by its projection onto the retained eigenspace,
\begin{equation}\label{eq:psistar-expand}
  \psi_{ij}^* \approx \sum_{l=1}^{N} c_{ijl}\,\psi_{il},
\end{equation}
where the $N$ coefficients $c_{ijl}$ and the scalar $d_{i,j}^*$ are to be determined.

Taking the variation with respect to $d_{i,j}$ and using the
$\cC_i^{-1}$-orthonormality $\inner{\psi_{il}}{\cC_i^{-1}\psi_{il'}}=\delta_{ll'}$
gives
\begin{equation}\label{eq:dij-cvar-quad}
  \inner{\psi_{ij}^*}{\cC_i^{-1}\psi_{ij}}
  = \frac{1}{2(1-\alpha)K_i} \sum_{k=1}^{K_i} E_{ik}(t)\,\inner{\cC_i^{-1}\psi_{ij}}{m_i^{(k)} - \bar m_i}_\cM^2,
\end{equation}
which by the orthonormality directly yields $c_{ijj}$, the coefficient of $\psi_{ij}^*$
along $\psi_{ij}$ itself.
Unlike the MV-quadratic case, $\hat{J}_{\mathrm{quad}}^{\mathrm{CVaR}}$ depends on $\psi_{ij}$ through the samplewise quadratic \eqref{eq:quad-sample}, so the $\psi_{ij}$-variation has a source term.
Expanding the Hessian action in the eigenvalue term of \eqref{eq:lag-cvar-quad} via \eqref{eq:hess-action-mv-quad} and holding $\hat u_{ij}$ and $\hat v_{ij}$ fixed, the variation of $\cL_{\mathrm{quad}}^{\mathrm{CVaR}}$ with respect to $\psi_{ij}$ in the direction $\tilde\psi\in\cM$ is
\begin{equation}\label{eq:dL-dpsi-cvar-quad}
\begin{aligned}
  0 &= \frac{1}{(1-\alpha)K_i} \sum_{k=1}^{K_i} E_{ik}(t)\, d_{i,j}\,
  \inner{\cC_i^{-1}\psi_{ij}}{m_i^{(k)} - \bar m_i}_\cM\,
  \inner{\cC_i^{-1}\tilde\psi}{m_i^{(k)} - \bar m_i}_\cM
  \\
  &\quad
  + \inner{\psi_{ij}^*}{\partial_{mm}\bar r_i\,\tilde\psi - d_{i,j}\cC_i^{-1}\tilde\psi}
  + 2 d_{i,j}^* \inner{\tilde\psi}{\cC_i^{-1}\psi_{ij}}
  \\
  &\quad
  + \inner{\hat v_{ij}^*}{\partial_{vm}\bar r_i\,\tilde\psi}
  + \inner{\hat u_{ij}^*}{\partial_{um}\bar r_i\,\tilde\psi}
  \qquad \forall \tilde\psi\in\cM.
\end{aligned}
\end{equation}
The first line is the source from $\hat{J}_{\mathrm{quad}}^{\mathrm{CVaR}}$; the remaining pairings are the same constraint contributions as in \eqref{eq:dL-dpsi-mv-quad}.
When the incremental state and adjoint equations hold for the direction $\psi_{ij}^*$, i.e., when \eqref{eq:uhatstar-cvar-quad}--\eqref{eq:vhatstar-cvar-quad} below hold, the Hessian action satisfies
\begin{equation}\label{eq:hess-action-cvar-quad-star}
  \inner{\psi_{ij}^*}{Q_{mm}(\bar m_i)\,\tilde\psi}
  =
  \inner{\psi_{ij}^*}{\partial_{mm}\bar r_i\,\tilde\psi}
  + \inner{\hat u_{ij}^*}{\partial_{um}\bar r_i\,\tilde\psi}
  + \inner{\hat v_{ij}^*}{\partial_{vm}\bar r_i\,\tilde\psi}.
\end{equation}
Substituting \eqref{eq:hess-action-cvar-quad-star} into \eqref{eq:dL-dpsi-cvar-quad} therefore yields
\begin{equation}\label{eq:psiij-cvar-quad}
\begin{aligned}
  0 = & \frac{1}{(1-\alpha)K_i} \sum_{k=1}^{K_i} E_{ik}(t)\, d_{i,j}\,
  \inner{\cC_i^{-1}\psi_{ij}}{m_i^{(k)} - \bar m_i}_\cM\,
  \inner{\cC_i^{-1}\tilde\psi}{m_i^{(k)} - \bar m_i}_\cM
  \\
  & + \inner{\psi_{ij}^*}{Q_{mm}(\bar m_i)\tilde\psi - d_{i,j}\cC_i^{-1}\tilde\psi}
  + 2 d_{i,j}^* \inner{\tilde\psi}{\cC_i^{-1}\psi_{ij}}
  \quad \forall \tilde\psi\in\cM.
\end{aligned}
\end{equation}
Testing \eqref{eq:psiij-cvar-quad} against $\psi_{il}$, and using $Q_{mm}(\bar m_i)\psi_{il} = d_{i,l}\,\cC_i^{-1}\psi_{il}$ together with orthonormality,
the $l$-th equation reduces to
$(d_{i,l}-d_{i,j})\,c_{ijl} + 2d_{i,j}^*\delta_{lj} = -S_{ijl}$,
where the source is
\begin{equation}\label{eq:Sijl-cvar-quad}
  S_{ijl}
  :=
  \frac{d_{i,j}}{(1-\alpha)K_i}\sum_{k=1}^{K_i} E_{ik}(t)\,
  \xi_{ij}^{(k)}\,\xi_{il}^{(k)},
  \qquad
  \xi_{ij}^{(k)}
  :=
  \inner{\cC_i^{-1}\psi_{ij}}{m_i^{(k)}-\bar m_i}_\cM.
\end{equation}
Hence, for $l\neq j$ each equation yields $c_{ijl}$ explicitly, and the $l=j$
equation yields $d_{i,j}^*$ explicitly; all are diagonal when the eigenvalues are
distinct.
In total, \eqref{eq:dij-cvar-quad} and \eqref{eq:psiij-cvar-quad} form an
$(N+1)\times(N+1)$ linear system: $N+1$ equations for the $N$ expansion
coefficients $\{c_{ijl}\}_{l=1}^N$ and the scalar $d_{i,j}^*$.

This system determines only the projection of $\psi_{ij}^*$ onto
$\mathrm{span}\{\psi_{il}\}_{l=1}^N$. Let
$P_i^\perp h := h-\sum_{l=1}^N\inner{\cC_i^{-1}\psi_{il}}{h}\,\psi_{il}$
denote the $\cC_i^{-1}$-orthogonal projector onto the complement of that span, and
write $\psi_{ij,\perp}^*:=P_i^\perp\psi_{ij}^*$. Testing \eqref{eq:psiij-cvar-quad}
with $\tilde\psi=P_i^\perp h$ annihilates the $d_{i,j}^*$ term and the contribution
of the in-span part of $\psi_{ij}^*$, and yields
\begin{equation}\label{eq:psiij-cvar-quad-perp}
\begin{aligned}
  0 =\;& \frac{1}{(1-\alpha)K_i}\sum_{k=1}^{K_i} E_{ik}(t)\, d_{i,j}\,
  \xi_{ij}^{(k)}\,\inner{\cC_i^{-1}P_i^\perp h}{m_i^{(k)}-\bar m_i}_\cM
  \\
  &+ \inner{\psi_{ij,\perp}^*}{Q_{mm}(\bar m_i)\,P_i^\perp h}
  - d_{i,j}\inner{\psi_{ij,\perp}^*}{\cC_i^{-1}P_i^\perp h}
  \qquad\forall h\in\cM.
\end{aligned}
\end{equation}
The source on the first line does not vanish for generic samples $m_i^{(k)}$, so
$\psi_{ij,\perp}^*$ is generally nonzero and \eqref{eq:psistar-expand} is an
approximation. Under the assumption that already justifies the rank-$N$
truncation in \eqref{eq:quad-sample}, the generalized eigenvalues of
$Q_{mm}(\bar m_i)$ on the complement are small compared with $|d_{i,j}|$, and the
term $\inner{\psi_{ij,\perp}^*}{Q_{mm}(\bar m_i)\,P_i^\perp h}$ may be neglected.
The remaining identity then cancels $d_{i,j}$ (for $d_{i,j}\neq 0$) and, in the
discretized setting, is solved by
\begin{equation}\label{eq:psistar-perp}
  \psi_{ij,\perp}^*
  \approx
  \frac{1}{(1-\alpha)K_i}\sum_{k=1}^{K_i} E_{ik}(t)\,\xi_{ij}^{(k)}\,
  P_i^\perp\bigl(m_i^{(k)}-\bar m_i\bigr).
\end{equation}
Forming \eqref{eq:psistar-perp} requires no PDE solves. Because
$\psi_{ij,\perp}^*$ lies outside the span of the eigensolver directions, however,
the incremental fields in \eqref{eq:uhatstar-cvar-quad}--\eqref{eq:vhatstar-cvar-quad}
then require two additional linear solves per mode. The experiments in the main
paper use \eqref{eq:psistar-expand} without this correction.

The variation with respect
to $\hat v_{ij}$ gives the equation for $\hat u_{ij}^*$,
\begin{equation}\label{eq:uhatstar-cvar-quad}
  \inner{\tilde v}{\partial_{vu}\bar r_i\,\hat u_{ij}^*}
  = -\inner{\tilde v}{\partial_{vm}\bar r_i\,\psi_{ij}^*}
  \quad \forall \tilde v,
\end{equation}
and the variation with respect to $\hat u_{ij}$ gives the equation for
$\hat v_{ij}^*$,
\begin{equation}\label{eq:vhatstar-cvar-quad}
  \inner{\tilde u}{\partial_{uv}\bar r_i\,\hat v_{ij}^*}
  = -\inner{\tilde u}{\partial_{um}\bar r_i\,\psi_{ij}^* + \bigl(\partial_{uu}\bar r_i + \partial_{uu}\bar Q_i\bigr)\hat u_{ij}^*}
  \quad \forall \tilde u.
\end{equation}
The variation with respect to the adjoint $v_i$ gives the equation for $u_i^*$,
\begin{equation}\label{eq:ustar-cvar-quad}
\begin{aligned}
  \inner{\tilde v}{\partial_{vu}\bar r_i\, u_i^*}
  = & -\frac{1}{(1-\alpha)K_i} \sum_{k=1}^{K_i} E_{ik}(t)\, \inner{\tilde v}{\partial_{vm}\bar r_i\,(m_i^{(k)} - \bar m_i)}_\cM
  \\
  & - \sum_{j=1}^{N} \inner{\tilde v}{\partial_{vmm}\bar r_i\,\psi_{ij}\psi_{ij}^* + \partial_{vmu}\bar r_i\,\hat u_{ij}\psi_{ij}^*}
  \\
  & - \sum_{j=1}^{N} \inner{\tilde v}{\partial_{vuu}\bar r_i\,\hat u_{ij}\hat u_{ij}^* + \partial_{vum}\bar r_i\,\psi_{ij}\hat u_{ij}^*}
  \quad \forall \tilde v,
\end{aligned}
\end{equation}
and the variation with respect to the state $u_i$ gives the equation for $v_i^*$,
\begin{equation}\label{eq:vstar-cvar-quad}
\begin{aligned}
  \inner{\tilde u}{\partial_{uv}\bar r_i\, v_i^*}
  = & -\frac{1}{(1-\alpha)K_i} \sum_{k=1}^{K_i} E_{ik}(t)\, \inner{\tilde u}{\partial_u \bar Q_i + \partial_{um}\bar r_i\,(m_i^{(k)} - \bar m_i)}
  \\
  &- \inner{\tilde u}{(\partial_{uu}\bar r_i + \partial_{uu}\bar Q_i)\, u_i^*}
  \\
  & - \sum_{j=1}^{N} \inner{\tilde u}{\partial_{umv}\bar r_i\,\hat v_{ij}\psi_{ij}^* + \partial_{umu}\bar r_i\,\hat u_{ij}\psi_{ij}^* + \partial_{umm}\bar r_i\,\psi_{ij}\psi_{ij}^*}
  \\
  & - \sum_{j=1}^{N} \inner{\tilde u}{\partial_{uvu}\bar r_i\,\hat u_{ij}\hat v_{ij}^* + \partial_{uvm}\bar r_i\,\psi_{ij}\hat v_{ij}^*}
  \\
  & - \sum_{j=1}^{N} \inner{\tilde u}{\partial_{uuu}\bar r_i\,\hat u_{ij}\hat u_{ij}^* + \partial_{uuu}\bar Q_i\,\hat u_{ij}\hat u_{ij}^* + \partial_{uuv}\bar r_i\,\hat v_{ij}\hat u_{ij}^* + \partial_{uum}\bar r_i\,\psi_{ij}\hat u_{ij}^*}
  \quad \forall \tilde u.
\end{aligned}
\end{equation}
The control gradient is then \eqref{eq:zgrad-cvar-quad},
and the gradient with respect to the auxiliary variable $t$ is \eqref{eq:tgrad-cvar-quad}.
The augmented gradient $(D_z \hat{J}_{\mathrm{quad}}^{\mathrm{CVaR}}, D_t \hat{J}_{\mathrm{quad}}^{\mathrm{CVaR}})$
is used to update $(z,t)$ jointly at each iteration.

In total, evaluating the objective and gradient requires one nonlinear state solve and one adjoint solve per component ($N_{\mathrm{mix}}$ of each in total), $2(N+p)$ incremental
state and $2(N+p)$ incremental adjoint solves for the randomized GEP, $N$ incremental
state and $N$ incremental adjoint solves for the Hessian action on the retained
eigenvectors, and two further linear solves for $u_i^*$ and $v_i^*$.
The eigenvector multipliers $(d_{i,j}^*,\psi_{ij}^*)$ are obtained from $N$ small
dense $(N+1)\times(N+1)$ systems that involve no PDE solves; with
\eqref{eq:psistar-expand}, the incremental multipliers
$\{\hat u_{ij}^*,\hat v_{ij}^*\}$ are then linear combinations of the incremental
fields of the retained eigenvectors.
The $K_i$ samples $\{Q_{\mathrm{quad},i}^{(k)}\}$ are evaluated on the
algebraic surrogate \eqref{eq:quad-sample} at negligible cost.  The full procedure is
summarized in \Cref{alg:cvar-quad-grad}.

\begin{algorithm}[t]
\caption{Per-iteration gradient computation for $\hat{J}_{\mathrm{quad}}^{\mathrm{CVaR}}(z,t)$}
\label{alg:cvar-quad-grad}
\begin{algorithmic}[1]
\REQUIRE Current iterate $(z,t)$; mixture parameters $\{(w_i,\bar m_i,\cC_i)\}_{i=1}^{N_{\mathrm{mix}}}$;
         number of Hessian eigenmodes $N$; samples per component $K_i$; smoothing parameter $\varepsilon$.
\FOR{$i = 1,\ldots,N_{\mathrm{mix}}$}
  \STATE Solve state equation \eqref{eq:state-generic} for $u_i\in\cU$ and adjoint equation \eqref{eq:adjoint-generic} for $v_i\in\cV$.
  \STATE Solve the GEP \eqref{eq:geig-mv-quad} via the randomized double-pass algorithm
         using $N+p$ random directions and $2(N+p)$ Hessian actions (each requiring one
         solve of \eqref{eq:incstate-mv-quad} and one of \eqref{eq:incadj-mv-quad});
         obtain the $\cC_i^{-1}$-orthonormal eigenpairs $\{(d_{i,j},\psi_{ij})\}_{j=1}^N$.
  \FOR{$j = 1,\ldots,N$}
    \STATE Apply the Hessian to $\psi_{ij}$ (one solve of \eqref{eq:incstate-mv-quad} and one of \eqref{eq:incadj-mv-quad}) to obtain $\hat u_{ij},\hat v_{ij}$.
  \ENDFOR
  \STATE Draw $\{m_i^{(k)}\}_{k=1}^{K_i}\sim\cN(\bar m_i,\cC_i)$, evaluate samples $Q_{\mathrm{quad},i}^{(k)}$ via \eqref{eq:quad-sample} and weights $E_{ik}(t)$ via \eqref{eq:Eik}.
  \FOR{$j = 1,\ldots,N$}
    \STATE Solve the $(N+1)\times(N+1)$ system \eqref{eq:dij-cvar-quad}--\eqref{eq:psiij-cvar-quad} for the coefficients $\{c_{ijl}\}_{l=1}^N$ of $\psi_{ij}^*$ and $d_{i,j}^*$.
    \STATE Set $\hat u_{ij}^*=\sum_{l=1}^N c_{ijl}\hat u_{il}$ and $\hat v_{ij}^*=\sum_{l=1}^N c_{ijl}\hat v_{il}$.
  \ENDFOR
  \STATE Solve \eqref{eq:ustar-cvar-quad} for $u_i^*\in\cU$ and \eqref{eq:vstar-cvar-quad} for $v_i^*\in\cV$.
\ENDFOR
\STATE Assemble the $z$-gradient via \eqref{eq:zgrad-cvar-quad} and the $t$-gradient via \eqref{eq:tgrad-cvar-quad}.
\end{algorithmic}
\end{algorithm}

\clearpage
\FloatBarrier
\section{Finite-difference gradient verification}\label{sm:grad-check}

In this section, we verify the adjoint-based gradient formulas for all four surrogate types
(mean--variance linear, mean--variance quadratic, CVaR linear, and CVaR
quadratic) using one-sided finite-difference~(FD) consistency checks.

The problem setup and model configuration are identical to the semilinear
elliptic experiments described in the main text: same PDE, GRF
parameterization ($\gamma=0.1$, $\delta=5.0$), spatial
discretization ($64\!\times\!64$ mesh), and mixture parameters
($N_{\rm mix}=11$, $N=50$ eigenpairs, oversampling $p=10$, $K_i=10^4$ samples per component for
the quadratic CVaR).  Throughout, the random test matrices of the randomized
eigensolver and, for the quadratic CVaR surrogates, the samples
$\{m_i^{(k)}\}$ are held fixed across all objective evaluations in a given
check, so that a perturbation of $z$ (or $t$) does not introduce a new
Krylov subspace or a new Monte Carlo set.

\paragraph{Random controls and directions}
The check is carried out at two independent random controls and, at each control, along three independent random directions in the well-coefficient coordinates of $z$.
The two controls are generated by drawing every well coefficient independently from $\mathcal{N}(0,1)$ using NumPy's PCG64 generator with seed $2026$; the two rows of the resulting $2\times n_z$ array are the controls labeled $1$ and $2$ below.
Each direction $\tilde z$ is generated by drawing every component independently from $\mathcal{N}(0,1)$ with NumPy's \texttt{RandomState} and then normalizing to unit $\ell^2$ norm.
The three directions use seeds $100$, $101$, and $102$.
The CVaR checks use the auxiliary variable $t=0$.
The one-sided step sizes are $16$ logarithmically spaced values from $\varepsilon=10^{-1}$ to $\varepsilon=10^{2}$.

\paragraph{Mean--variance $z$-direction check}
The one-sided FD estimate and the absolute error are
\begin{equation*}
  \mathrm{FD}(\varepsilon)
  = \frac{J(z+\varepsilon\tilde z)-J(z)}{\varepsilon},
  \qquad
  \mathrm{abs.\ err.}
    = \bigl|\mathrm{FD}(\varepsilon) - \langle\tilde z,\,D_z J\rangle\bigr|.
\end{equation*}
The relative error is obtained by dividing the absolute error by
$\max(|\langle\tilde z,\,D_z J\rangle|,\,10^{-14})$.

For the quadratic CVaR surrogates the optimization variable is the augmented
pair $(z,t)\in\cZ\times\R$.  Two separate checks are performed.

\paragraph{CVaR $z$-direction check}  The augmented test direction is
  $(\tilde z,\,0)$, with the $t$-component set to zero:
  \[
    \mathrm{FD}_z(\varepsilon)
    = \frac{J(z+\varepsilon\tilde z,\;t)-J(z,\;t)}{\varepsilon},
    \qquad
    \mathrm{abs.\ err.}
      = \bigl|\mathrm{FD}_z(\varepsilon) - \langle\tilde z,\,D_z J\rangle\bigr|.
  \]
\paragraph{CVaR $t$-direction check}  The augmented test direction is $(0,\,1)$, a unit step in $t$:
  \[
    \mathrm{FD}_t(\varepsilon)
    = \frac{J(z,\;t+\varepsilon)-J(z,\;t)}{\varepsilon},
    \qquad
    \mathrm{abs.\ err.}
      = \bigl|\mathrm{FD}_t(\varepsilon) - D_t J\bigr|.
  \]
The relative error is obtained in the same manner as the $z$-gradient by dividing the absolute error by
$\max(|D_t J|,\,10^{-14})$.

\begin{figure}[H]
  \centering
  \includegraphics[width=\linewidth]{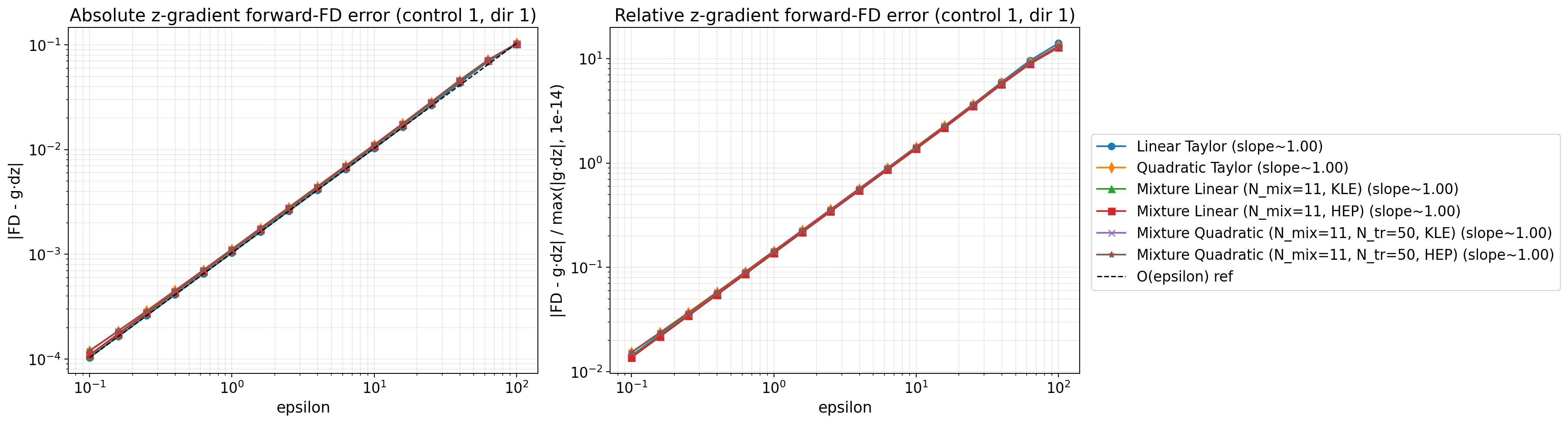}\\[0.35em]
  \includegraphics[width=\linewidth]{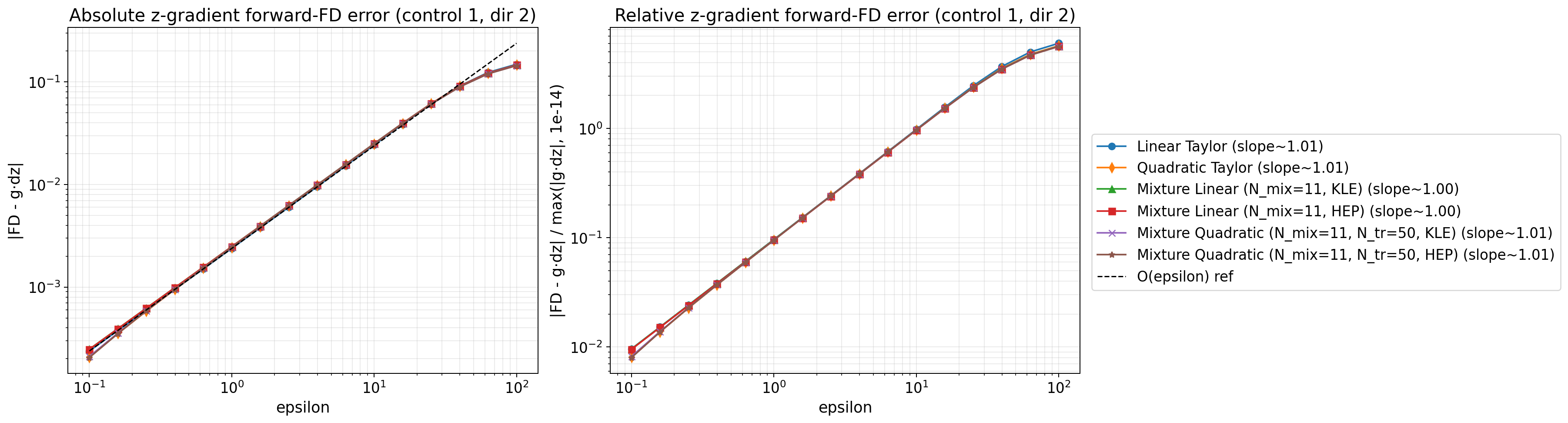}\\[0.35em]
  \includegraphics[width=\linewidth]{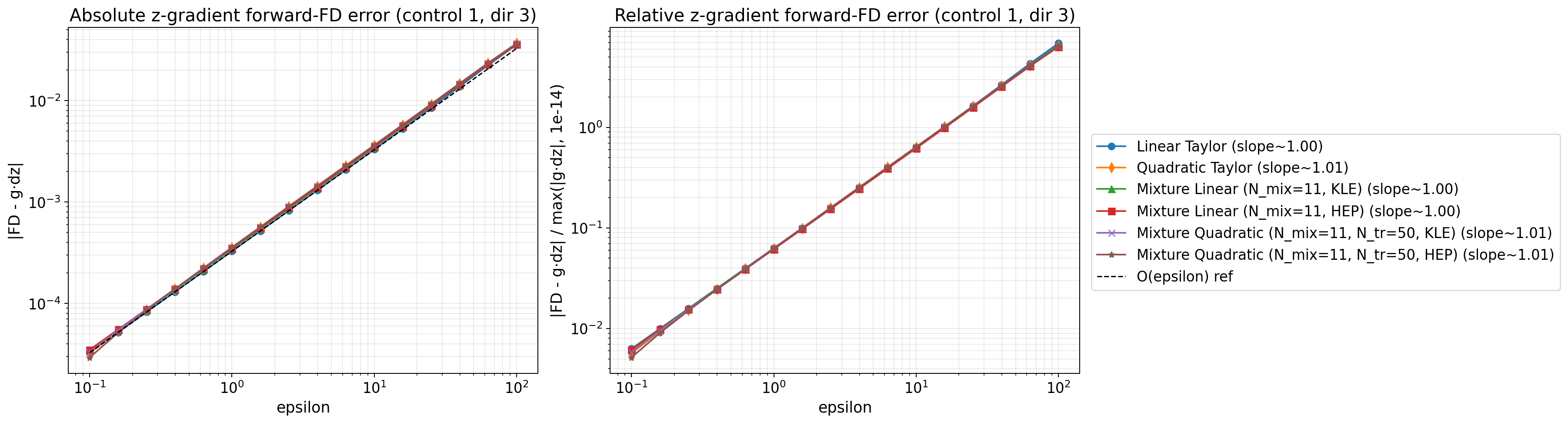}
  \caption{Finite-difference $z$-gradient consistency check for the
    mean--variance surrogates at control~$1$.
    From top to bottom: random directions with seeds $100$, $101$, and $102$.
    Each row shows absolute error (left) and relative error (right).
    The dashed line is the $O(\varepsilon)$ reference.}
  \label{fig:sm-grad-mv-z}
\end{figure}

\begin{figure}[H]
  \centering
  \includegraphics[width=\linewidth]{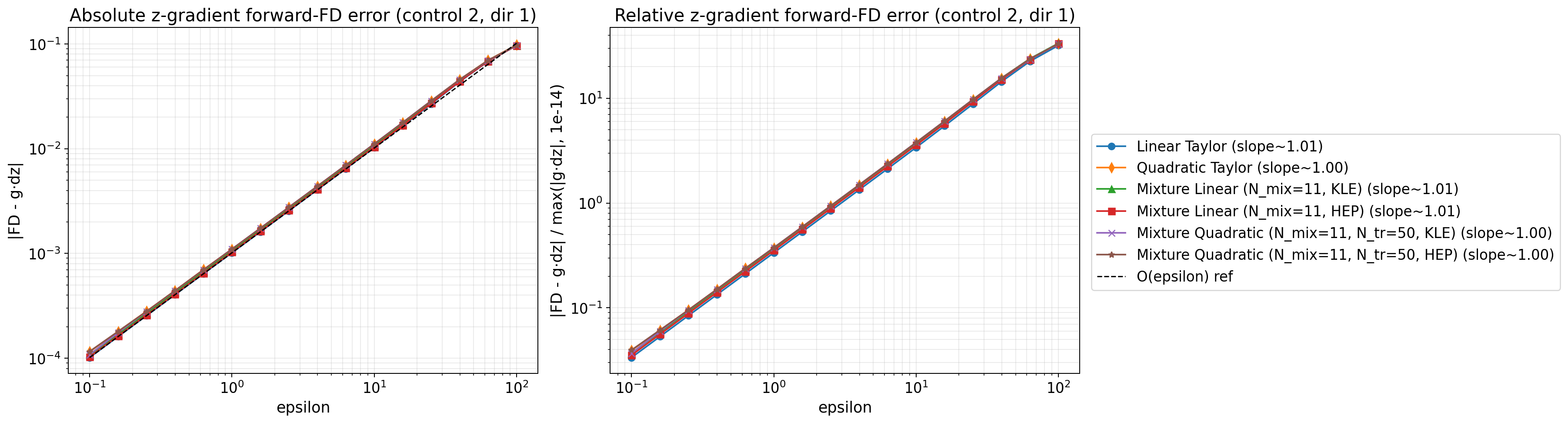}\\[0.35em]
  \includegraphics[width=\linewidth]{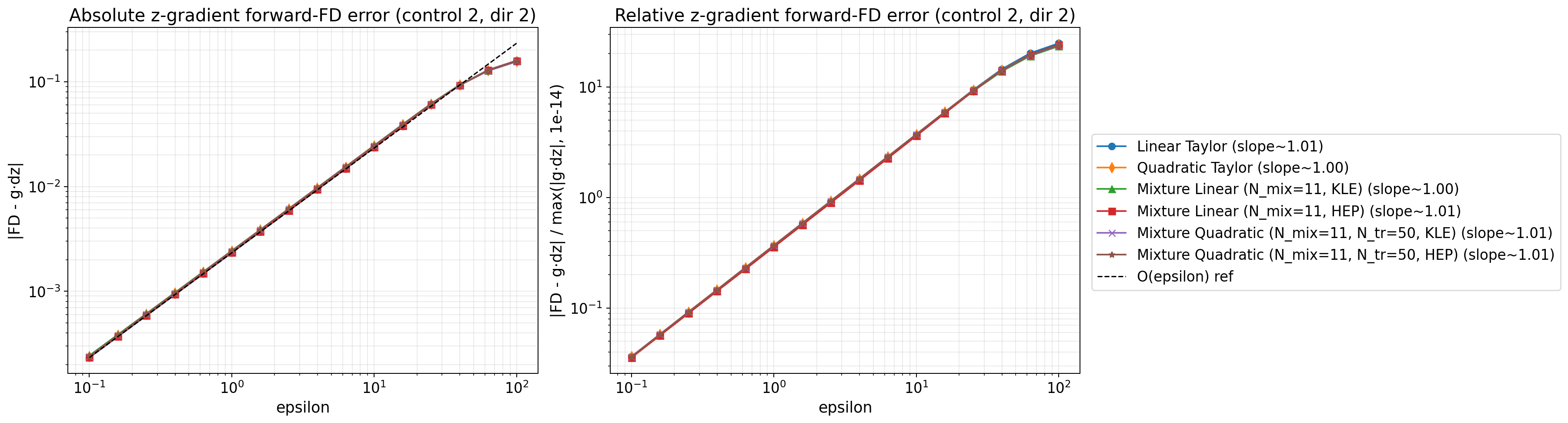}\\[0.35em]
  \includegraphics[width=\linewidth]{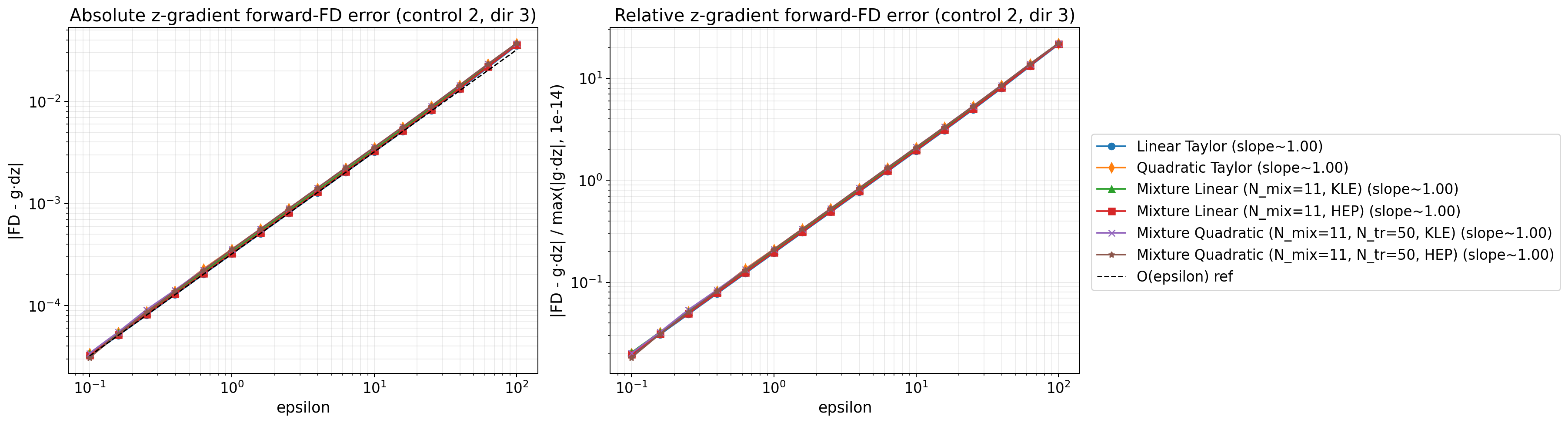}
  \caption{Finite-difference $z$-gradient consistency check for the
    mean--variance surrogates at control~$2$.
    From top to bottom: random directions with seeds $100$, $101$, and $102$.
    Layout as in \Cref{fig:sm-grad-mv-z}.}
  \label{fig:sm-grad-mv-z-c2}
\end{figure}

\begin{figure}[H]
  \centering
  \includegraphics[width=\linewidth]{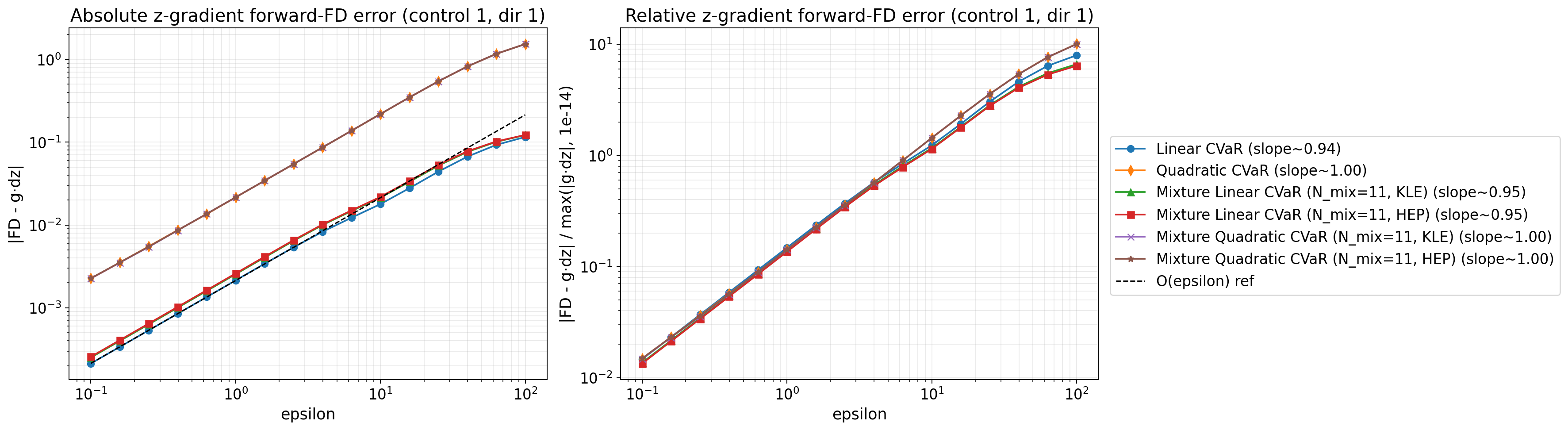}\\[0.35em]
  \includegraphics[width=\linewidth]{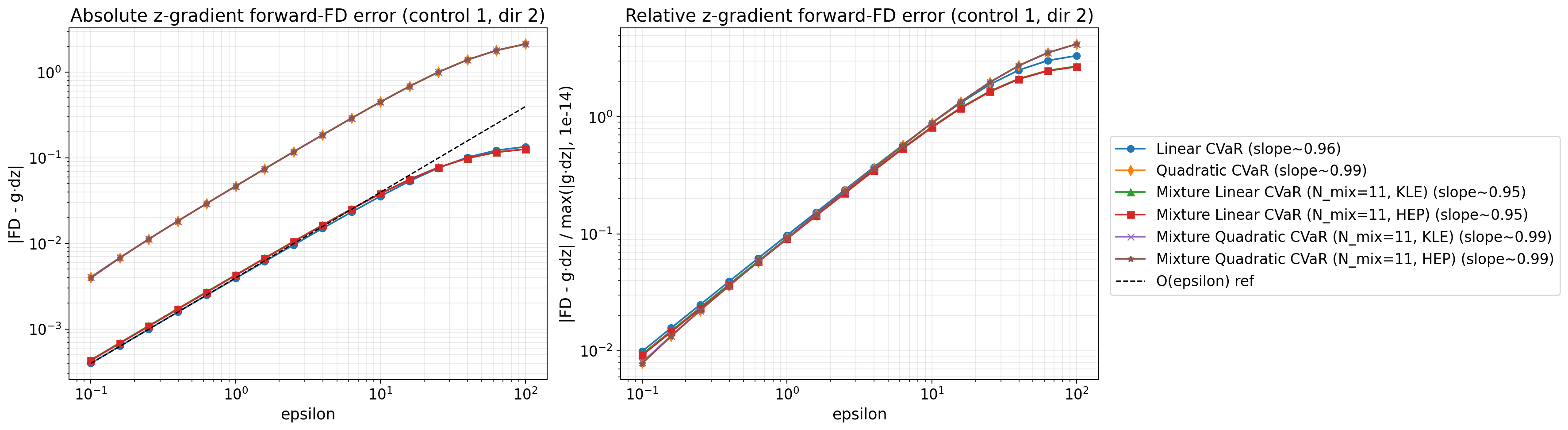}\\[0.35em]
  \includegraphics[width=\linewidth]{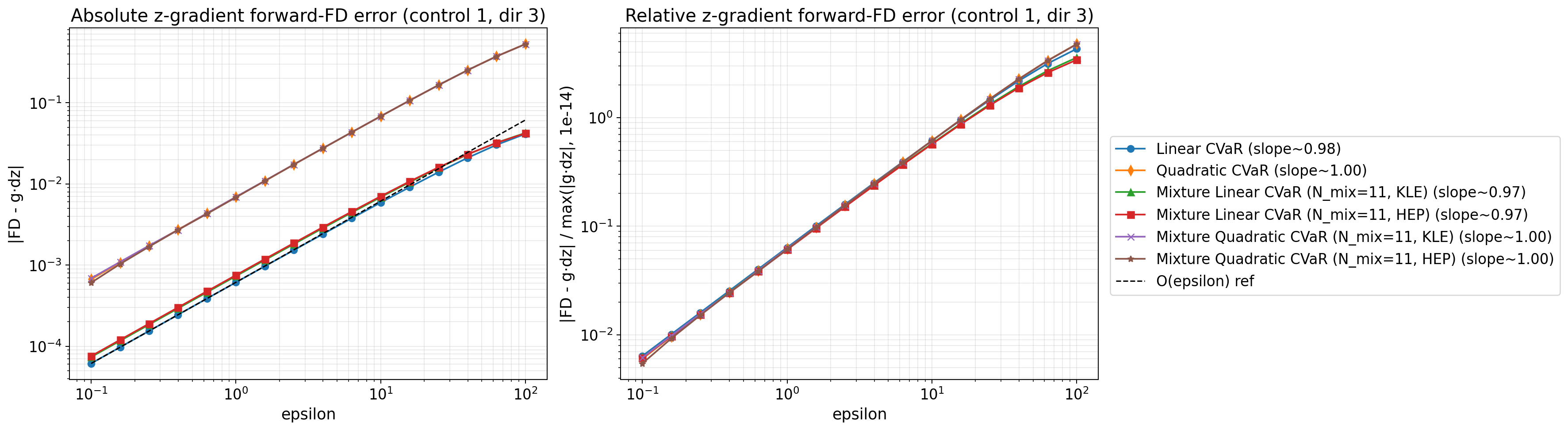}
  \caption{Finite-difference $z$-gradient consistency check for the CVaR
    surrogates at control~$1$.
    From top to bottom: random directions with seeds $100$, $101$, and $102$.
    Layout as in \Cref{fig:sm-grad-mv-z}.}
  \label{fig:sm-grad-cvar-z}
\end{figure}

\begin{figure}[H]
  \centering
  \includegraphics[width=\linewidth]{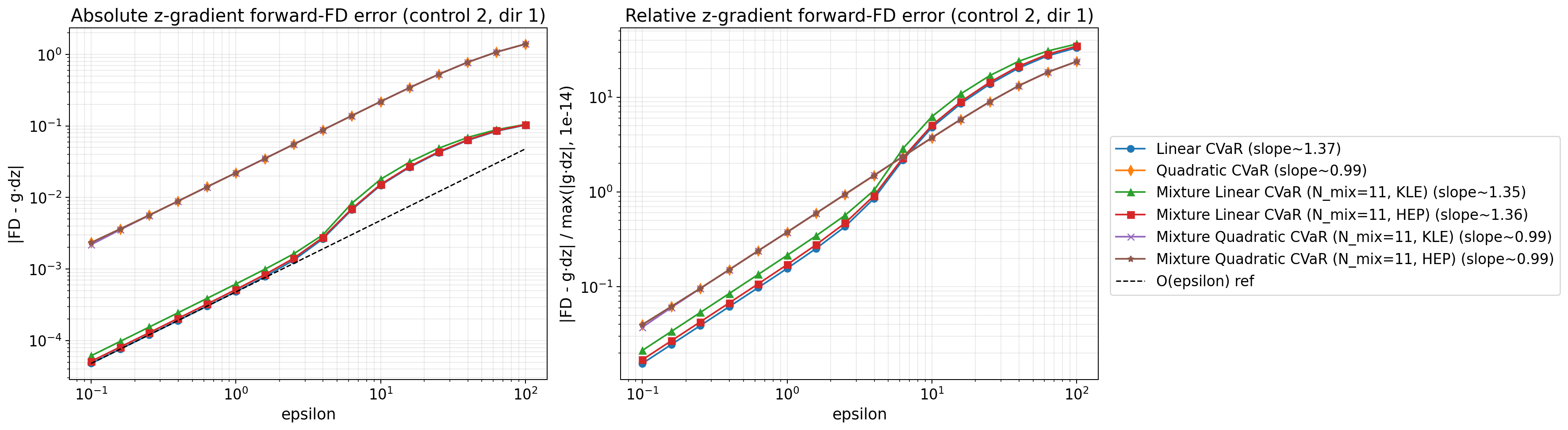}\\[0.35em]
  \includegraphics[width=\linewidth]{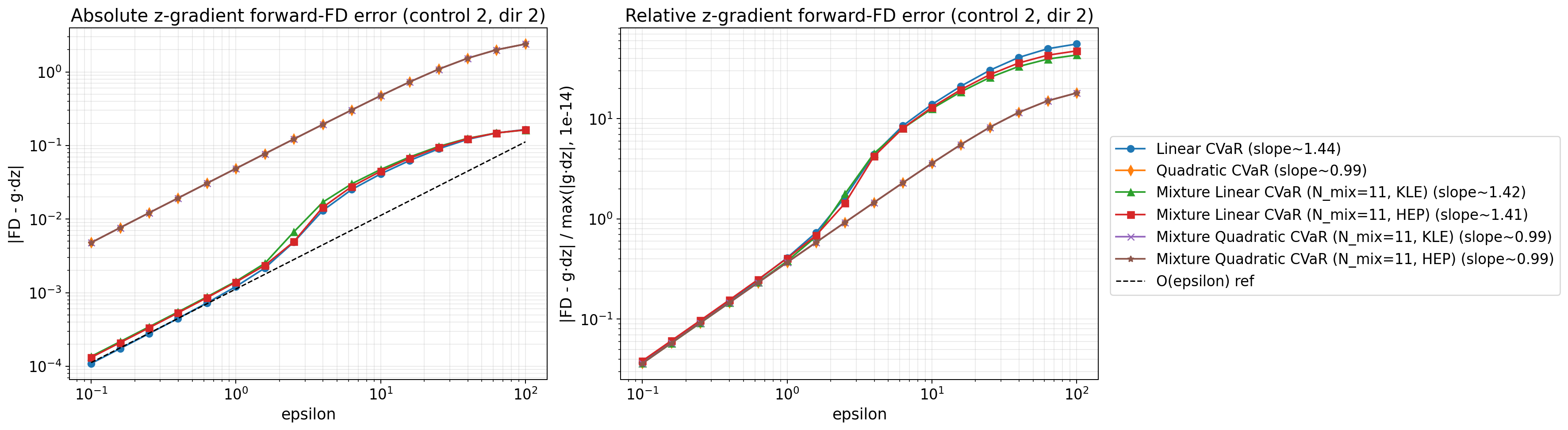}\\[0.35em]
  \includegraphics[width=\linewidth]{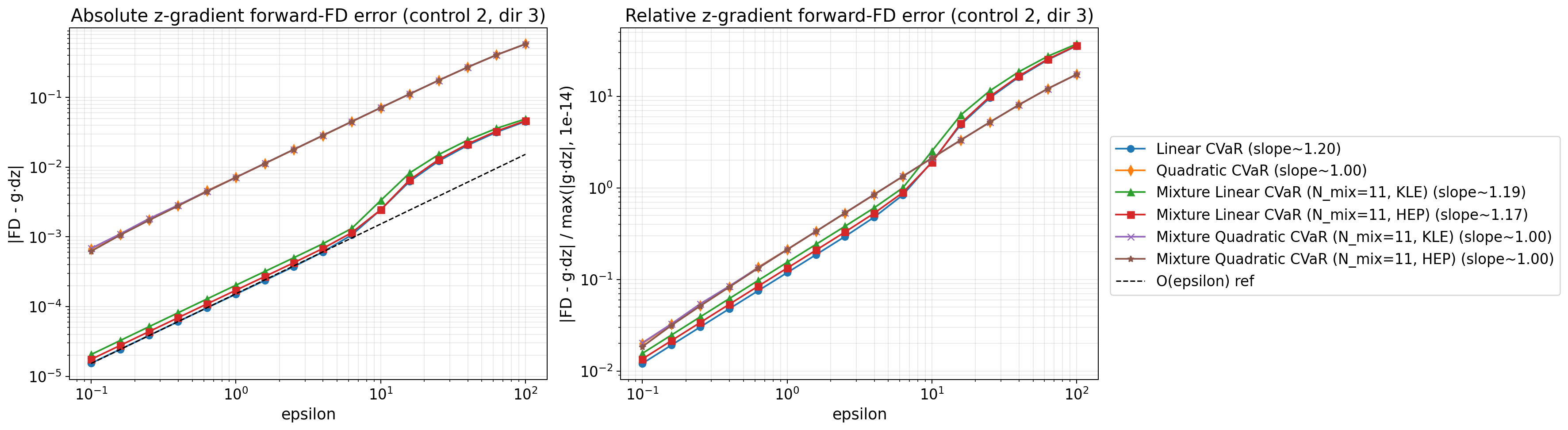}
  \caption{Finite-difference $z$-gradient consistency check for the CVaR
    surrogates at control~$2$.
    From top to bottom: random directions with seeds $100$, $101$, and $102$.
    Layout as in \Cref{fig:sm-grad-mv-z}.}
  \label{fig:sm-grad-cvar-z-c2}
\end{figure}

\begin{figure}[H]
  \centering
  \includegraphics[width=\linewidth]{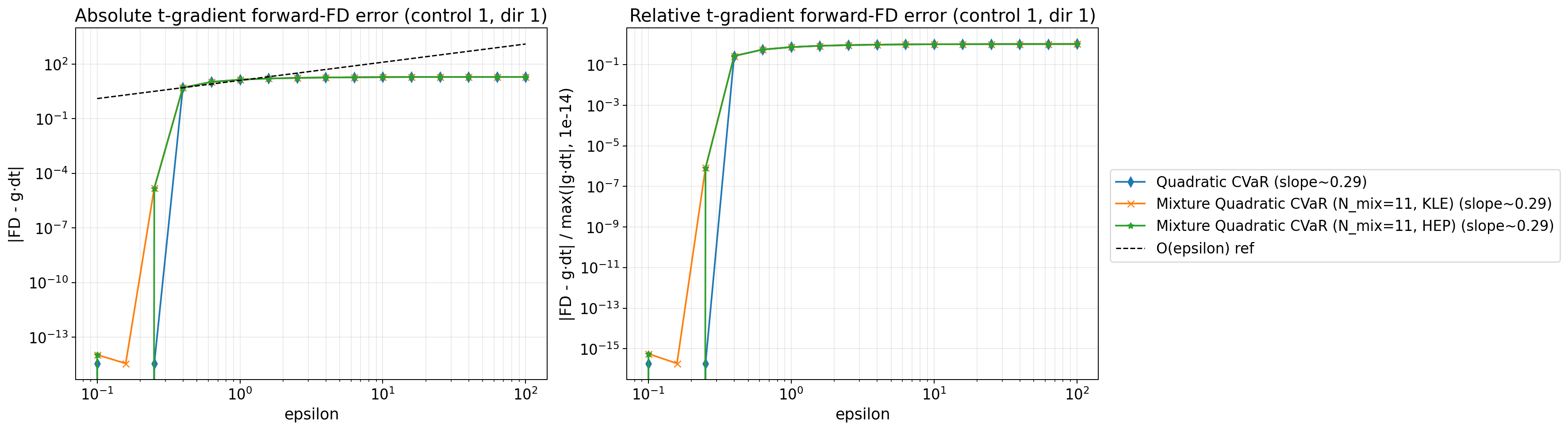}\\[0.35em]
  \includegraphics[width=\linewidth]{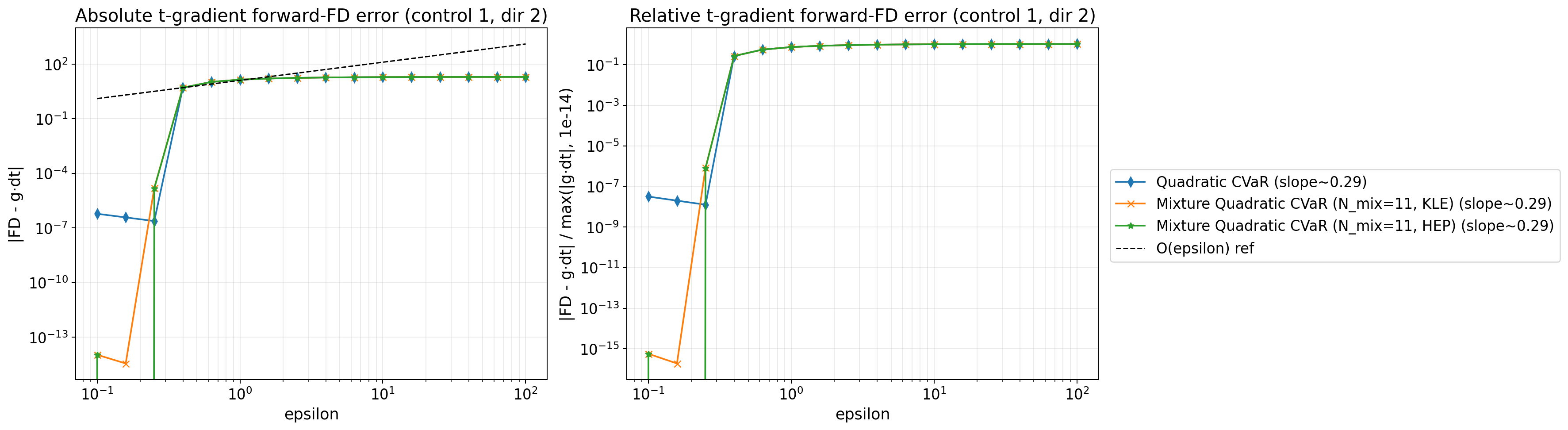}\\[0.35em]
  \includegraphics[width=\linewidth]{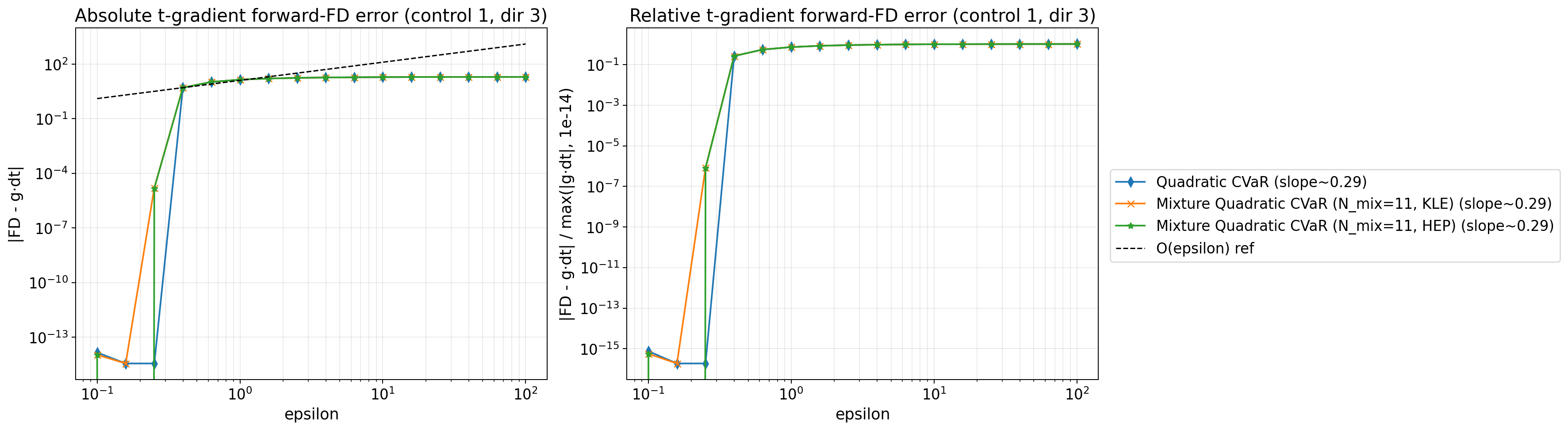}
  \caption{Finite-difference $t$-gradient consistency check for the
    quadratic CVaR surrogates at control~$1$.
    From top to bottom: random $z$-directions with seeds $100$, $101$, and $102$
    (the $t$-check is independent of $\tilde z$).
    Each row shows absolute error $|\mathrm{FD}_t(\varepsilon)-D_t J|$ (left)
    and relative error (right).}
  \label{fig:sm-grad-cvar-t}
\end{figure}

\begin{figure}[H]
  \centering
  \includegraphics[width=\linewidth]{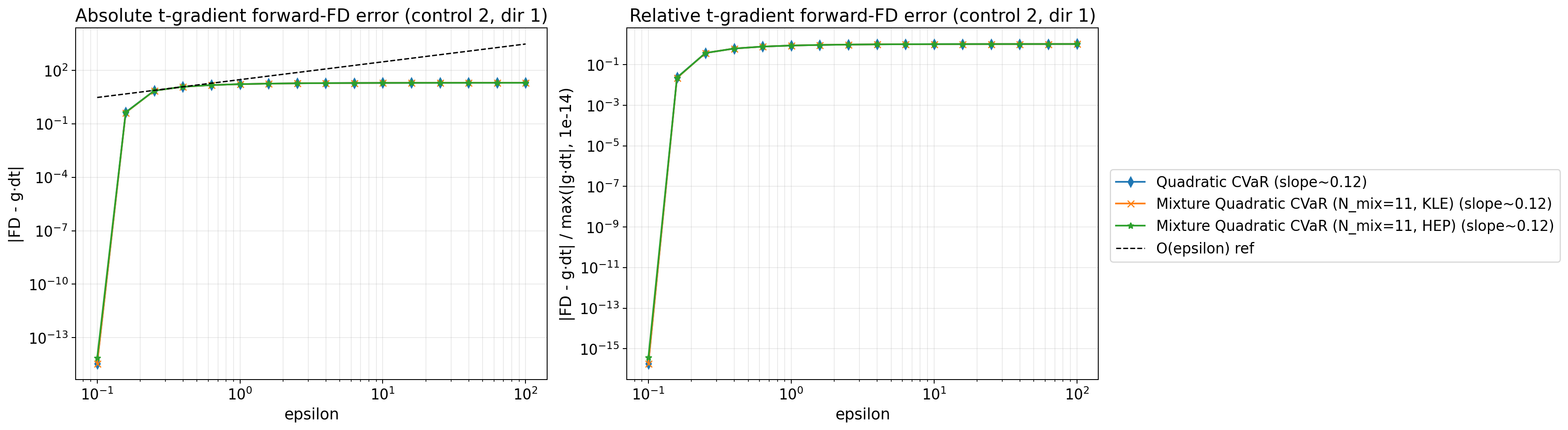}\\[0.35em]
  \includegraphics[width=\linewidth]{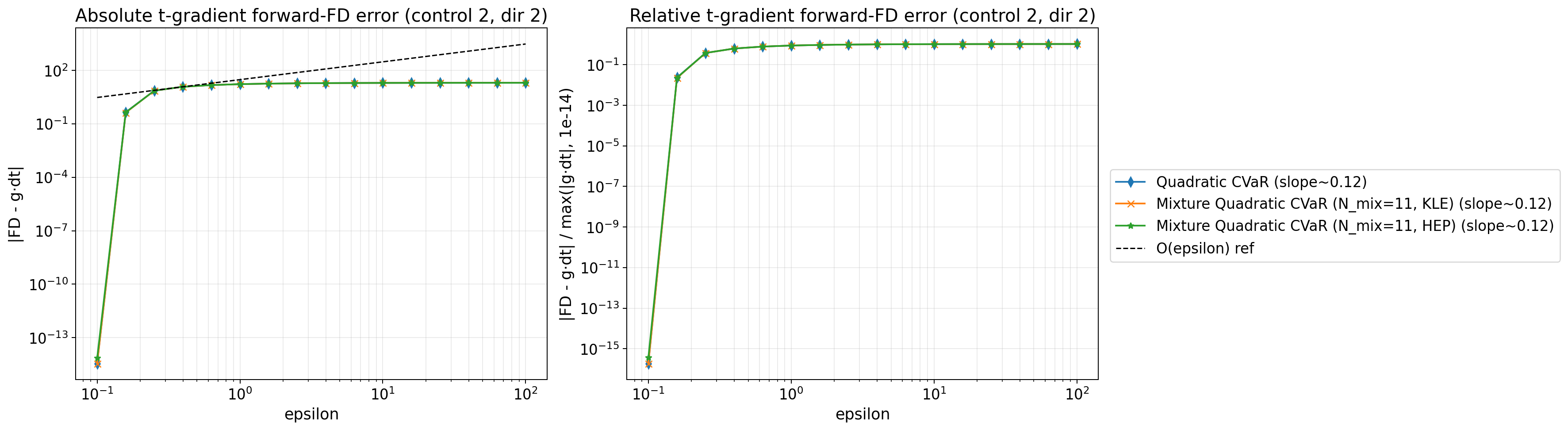}\\[0.35em]
  \includegraphics[width=\linewidth]{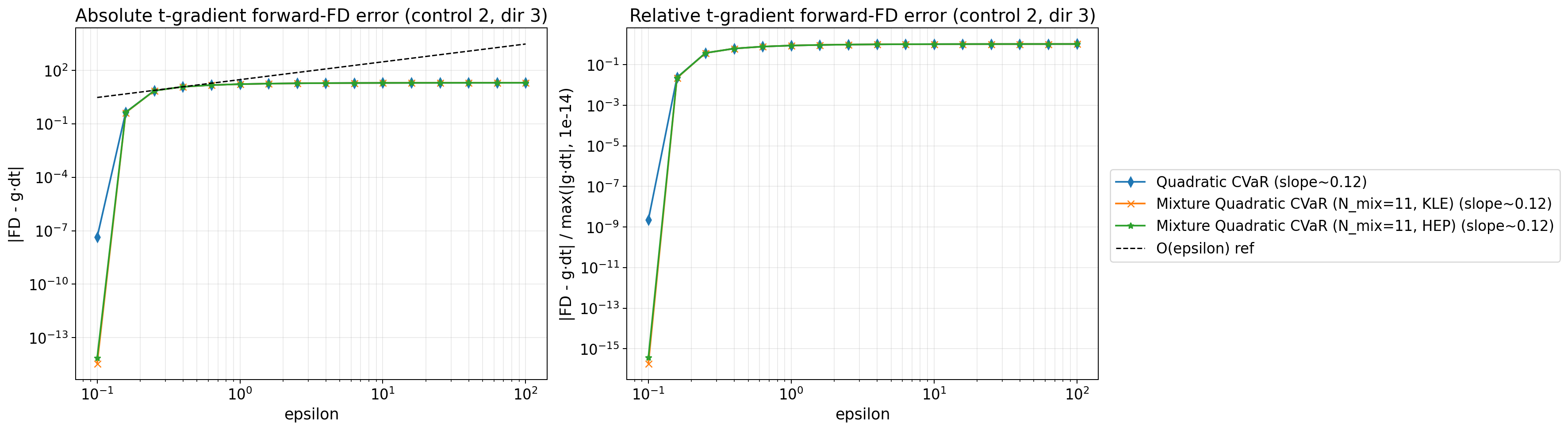}
  \caption{Finite-difference $t$-gradient consistency check for the
    quadratic CVaR surrogates at control~$2$.
    From top to bottom: random $z$-directions with seeds $100$, $101$, and $102$
    (the $t$-check is independent of $\tilde z$).
    Layout as in \Cref{fig:sm-grad-cvar-t}.}
  \label{fig:sm-grad-cvar-t-c2}
\end{figure}

\Cref{fig:sm-grad-mv-z,fig:sm-grad-mv-z-c2} show the FD errors for the six mean--variance
surrogates (linear Taylor, quadratic Taylor, and four mixture Taylor
variants with KLE/HEP directions) at the two random controls, with the three directions stacked in each figure.
\Cref{fig:sm-grad-cvar-z,fig:sm-grad-cvar-z-c2} show the same for the CVaR $z$-gradient.
\Cref{fig:sm-grad-cvar-t,fig:sm-grad-cvar-t-c2} show the $t$-gradient check for the three quadratic CVaR surrogates
(the $t$-direction does not depend on $\tilde z$).
\Cref{tab:sm-grad-slopes} reports the fitted log-log slopes of the $z$-gradient error versus $\varepsilon$.

\begin{table}[H]
\centering
\caption{Log-log slopes of the one-sided FD $z$-gradient error versus $\varepsilon$
  for the two random controls and three random directions (seeds $100$, $101$, $102$).}
\label{tab:sm-grad-slopes}
{\small
\begin{tabular}{lcccccc}
\toprule
& \multicolumn{3}{c}{Control 1} & \multicolumn{3}{c}{Control 2}\\
\cmidrule(lr){2-4}\cmidrule(lr){5-7}
Surrogate & $100$ & $101$ & $102$ & $100$ & $101$ & $102$\\
\midrule
\multicolumn{7}{l}{\emph{Mean--variance}}\\
linear & $0.999$ & $1.006$ & $1.004$ & $1.005$ & $1.006$ & $1.001$\\
quadratic & $0.997$ & $1.011$ & $1.009$ & $1.001$ & $1.004$ & $1.000$\\
mixture linear, KLE & $0.999$ & $1.003$ & $1.004$ & $1.005$ & $1.004$ & $1.000$\\
mixture linear, HEP & $1.000$ & $1.003$ & $1.003$ & $1.005$ & $1.005$ & $1.001$\\
mixture quadratic, KLE & $0.997$ & $1.010$ & $1.011$ & $1.003$ & $1.005$ & $1.000$\\
mixture quadratic, HEP & $0.997$ & $1.010$ & $1.012$ & $1.002$ & $1.005$ & $1.004$\\
\midrule
\multicolumn{7}{l}{\emph{CVaR}}\\
linear & $0.944$ & $0.960$ & $0.984$ & $1.372$ & $1.439$ & $1.198$\\
quadratic & $1.003$ & $0.987$ & $0.996$ & $0.992$ & $0.989$ & $0.999$\\
mixture linear, KLE & $0.948$ & $0.952$ & $0.974$ & $1.347$ & $1.425$ & $1.191$\\
mixture linear, HEP & $0.948$ & $0.953$ & $0.973$ & $1.358$ & $1.412$ & $1.168$\\
mixture quadratic, KLE & $1.004$ & $0.986$ & $0.997$ & $0.994$ & $0.990$ & $0.998$\\
mixture quadratic, HEP & $1.004$ & $0.986$ & $0.999$ & $0.994$ & $0.990$ & $1.003$\\
\bottomrule
\end{tabular}}
\end{table}

The $z$-gradient checks (\Cref{fig:sm-grad-mv-z,fig:sm-grad-mv-z-c2,fig:sm-grad-cvar-z,fig:sm-grad-cvar-z-c2}) follow the $O(\varepsilon)$ reference
over the tested window, with mean--variance slopes indistinguishable from one
and CVaR quadratic slopes likewise close to one (\Cref{tab:sm-grad-slopes}).
The linear CVaR slopes at control~$2$ are somewhat steeper than one, but the
error still decreases monotonically with $\varepsilon$.
Several sources of inconsistency remain between the surrogate objective and the
adjoint gradient: the gradient formulas differentiate exact eigenpairs of the
covariance-preconditioned Hessian, whereas the objective is evaluated with the
approximate eigenpairs returned by hIPPYlib \texttt{doublePassG}; the projected
CVaR multipliers discussed in the main text; and, for the mixture models, the
$z$-dependence of the decomposition direction.
Despite these discrepancies, the one-sided FD error decreases linearly with the
step size down to a relative error of about $10^{-2}$, a level at which the
gradient error has no effect on the subsequent optimizations.

For the $t$-gradient check (\Cref{fig:sm-grad-cvar-t,fig:sm-grad-cvar-t-c2}), the absolute error
sits near machine precision ($\approx 10^{-12}$--$10^{-14}$) at the smallest
steps in the window, confirming that the analytical formula for $D_t J$ is
evaluated exactly on the discrete sample set.  The error then rises once the
step size exceeds the smoothing parameter $\varepsilon_{\rm smooth}=10^{-4}$ of
the smooth positive-part approximation used in the main text: beyond this
scale the one-sided FD quotient no longer faithfully represents the smooth
derivative.

We emphasize that the errors reported above are for the \emph{approximate
surrogate objective} and its analytical derivative, not for the gradient of
the true objective.  A surrogate-to-truth comparison would require
independent Monte Carlo estimation of the exact gradient and is beyond the
scope of this check.  The FD check here is consistent with the adjoint
formulas being implemented in agreement with the surrogate objective
evaluations.

\clearpage
\FloatBarrier
\section{Implementation details}\label{sm:reproducibility}
The experiments were run on a 32-core AMD EPYC~9334 processor with $1.5$\,TiB RAM.

All four experiments used SAA seed $1$. Randomized eigensolver test vectors and quadratic CVaR Monte Carlo samples used seed $1$; samples drawn only for plotting used seed $11$.
The finite-difference gradient checks of \Cref{sm:grad-check} used random-control seed $2026$ and direction seeds $100$, $101$, and $102$.
The relative Monte Carlo sampling error of the reference objective $J_{\mathrm{true}}(z^\ast)$ was estimated by recomputing the SAA objective at a nearby SAA control on $20$ independent sample sets (seeds $10001$--$10020$) and scaling the average relative error by $\sqrt{N_s/N_{\mathrm{ref}}}$: $N_s=1000$ and $N_{\mathrm{ref}}=10^5$ for the semilinear problem, and $N_s=100$ and $N_{\mathrm{ref}}=5000$ for Navier--Stokes.
Each SAA risk-measure object drew its parameter samples once at construction and reused that set throughout the optimization; the same seed was used when reconstructing SAA objects for the reference evaluations. Quadratic CVaR samples $\{m_i^{(k)}\}$ were cached. They remained fixed for KLE. For HEP, which is recomputed with $z$, the component covariances and transformed samples were rebuilt from the same underlying Gaussian draws.

SciPy L-BFGS-B was used with the default memory \texttt{maxcor}${}=10$.
Quadratic CVaR was warm-started from the linear-surrogate optimizer, with $t_0$ equal to that surrogate's VaR; mixture quadratic CVaR was then started from the quadratic optimizer and its $t^\ast$. SAA CVaR started from zero control and $t_0=0$.
Reference CVaR used the empirical quantile and the exact positive part $\max(Q-t,0)$. The optimized quadratic and SAA CVaR objectives used the quartic smoothing of the main text with $\varepsilon=10^{-4}$.

Reference SAA used $10^5$ samples for the semilinear problem and $5\times 10^3$ for Navier--Stokes. Quadratic CVaR surrogates used $K_i=10^4$ Monte Carlo samples per component (semilinear) and $K_i=5\times 10^3$ (Navier--Stokes).

Semilinear forward solves used Newton with relative/absolute tolerances $10^{-8}$/$10^{-10}$, at most $50$ iterations, and FEniCS LU; remaining linear systems used PETSc LU with MUMPS.
Navier--Stokes forward solves used viscous continuation and backtracking Newton with effective relative/absolute tolerances $10^{-8}$/$10^{-12}$, at most $20$ iterations, and PETSc LU with its default method. A $10^{-10}$ continuation-tolerance array in the Navier--Stokes PDE class is not applied by the backtracking solver used here.

\clearpage
\FloatBarrier
\section{Additional figures for the semilinear elliptic problem}\label{sm:semilinear}
This section collects additional figures for the semilinear elliptic experiment shown in the main text, including typical samples of the parameter fields and the corresponding state solutions, the optimal control plots, and the solution fields at the optimal control of different methods.  

\FloatBarrier
\subsection{Parameter and solution samples}
\begin{figure}[htbp]
\centering
\begin{subfigure}[t]{0.32\textwidth}
  \centering
  \includegraphics[width=\linewidth]{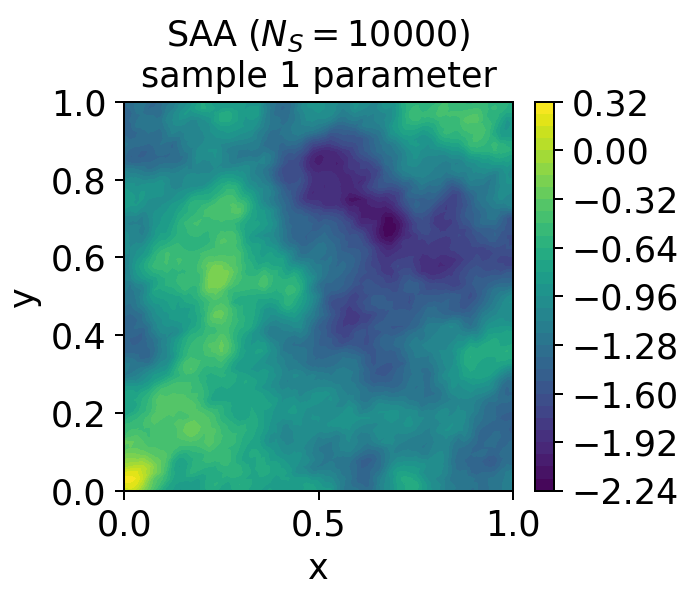}
\end{subfigure}\hfill
\begin{subfigure}[t]{0.32\textwidth}
  \centering
  \includegraphics[width=\linewidth]{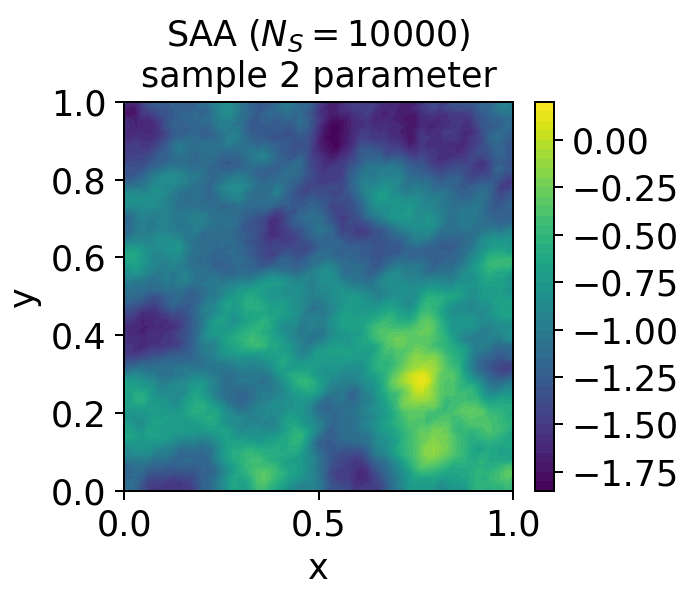}
\end{subfigure}\hfill
\begin{subfigure}[t]{0.32\textwidth}
  \centering
  \includegraphics[width=\linewidth]{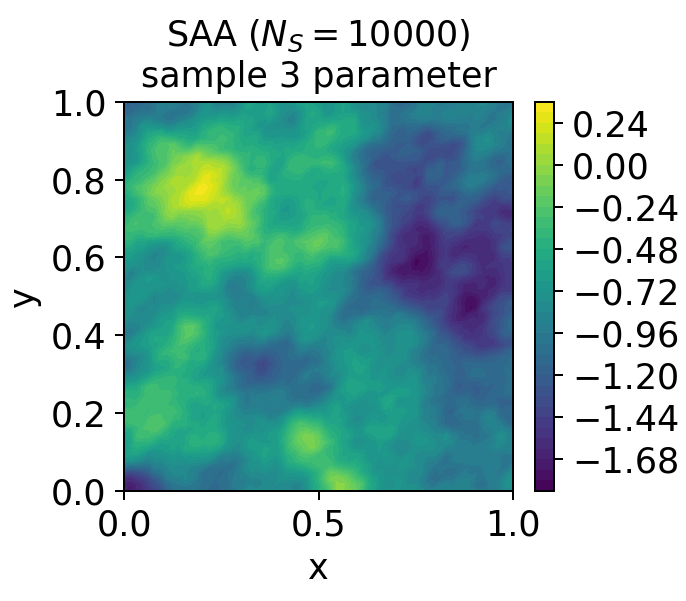}
\end{subfigure}

\begin{subfigure}[t]{0.32\textwidth}
  \centering
  \includegraphics[width=\linewidth]{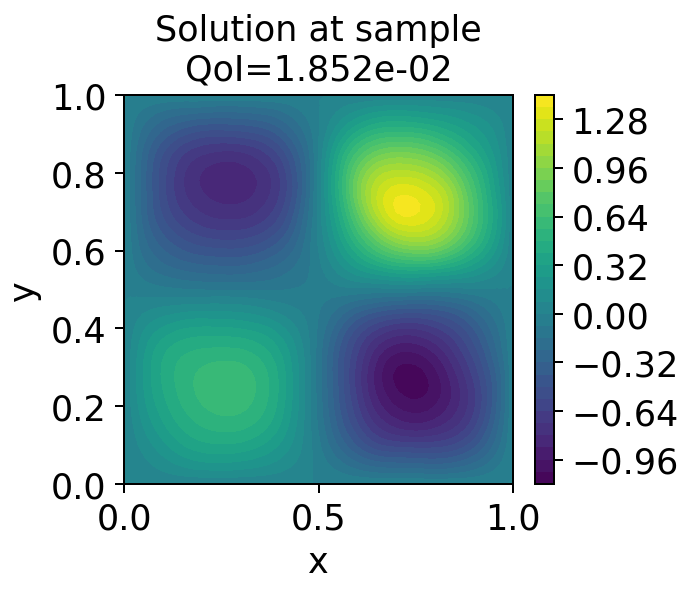}
\end{subfigure}\hfill
\begin{subfigure}[t]{0.32\textwidth}
  \centering
  \includegraphics[width=\linewidth]{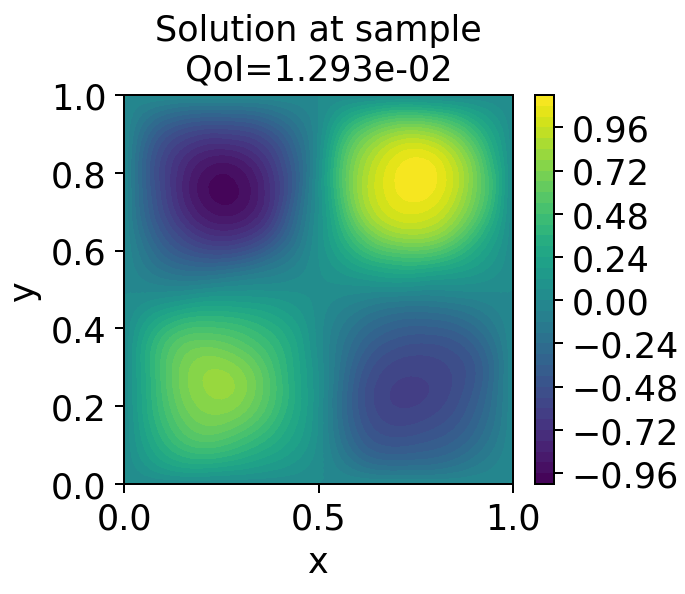}
\end{subfigure}\hfill
\begin{subfigure}[t]{0.32\textwidth}
  \centering
  \includegraphics[width=\linewidth]{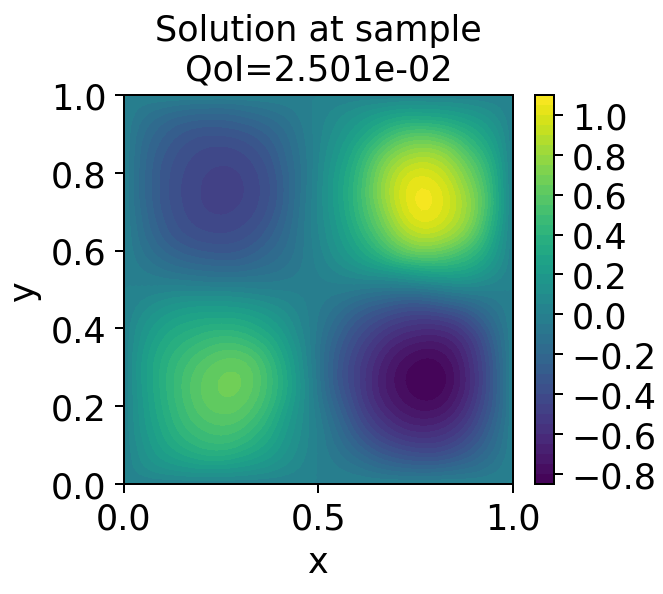}
\end{subfigure}
\caption{Semilinear GRF parameter samples (top row) and corresponding state solutions (bottom row) at the mean--variance SAA ($N_s=10000$) optimal control. }
\label{fig:app-semilinear-mv-grf-samples}
\end{figure}

\begin{figure}[htbp]
\centering
\begin{subfigure}[t]{0.32\textwidth}
  \centering
  \includegraphics[width=\linewidth]{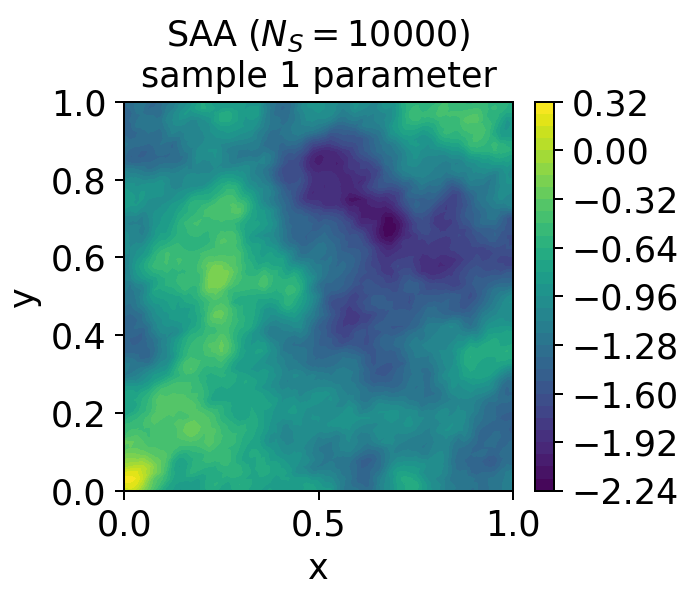}
\end{subfigure}\hfill
\begin{subfigure}[t]{0.32\textwidth}
  \centering
  \includegraphics[width=\linewidth]{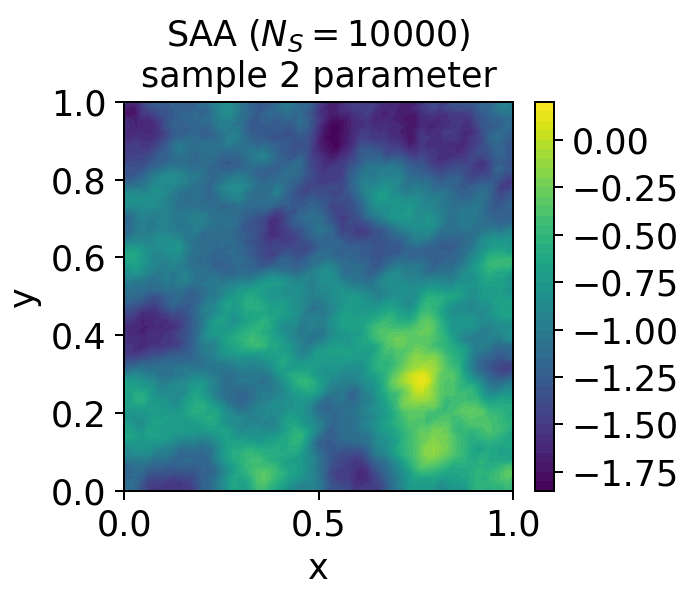}
\end{subfigure}\hfill
\begin{subfigure}[t]{0.32\textwidth}
  \centering
  \includegraphics[width=\linewidth]{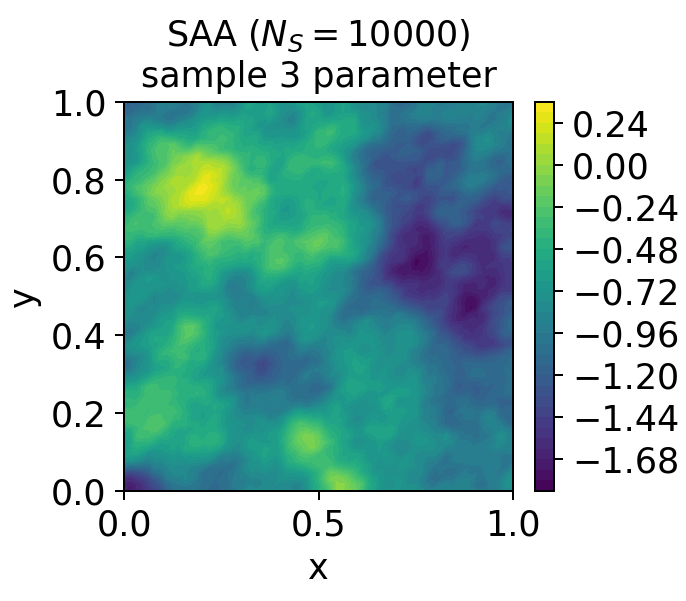}
\end{subfigure}

\begin{subfigure}[t]{0.32\textwidth}
  \centering
  \includegraphics[width=\linewidth]{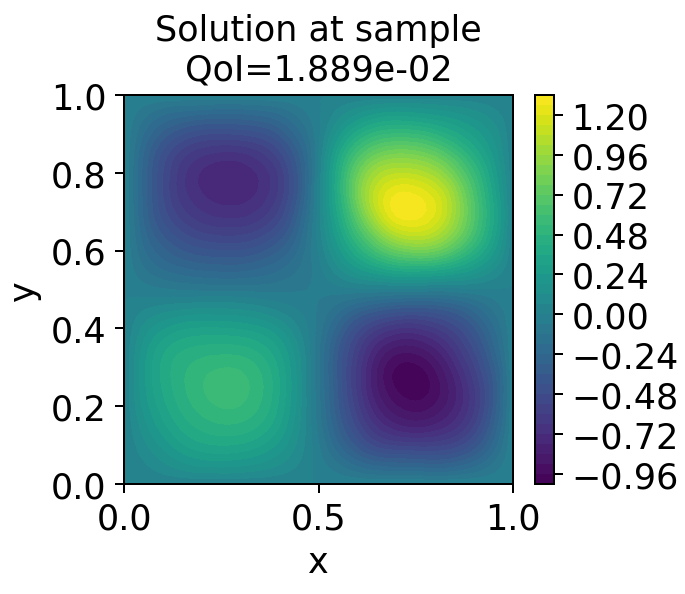}
\end{subfigure}\hfill
\begin{subfigure}[t]{0.32\textwidth}
  \centering
  \includegraphics[width=\linewidth]{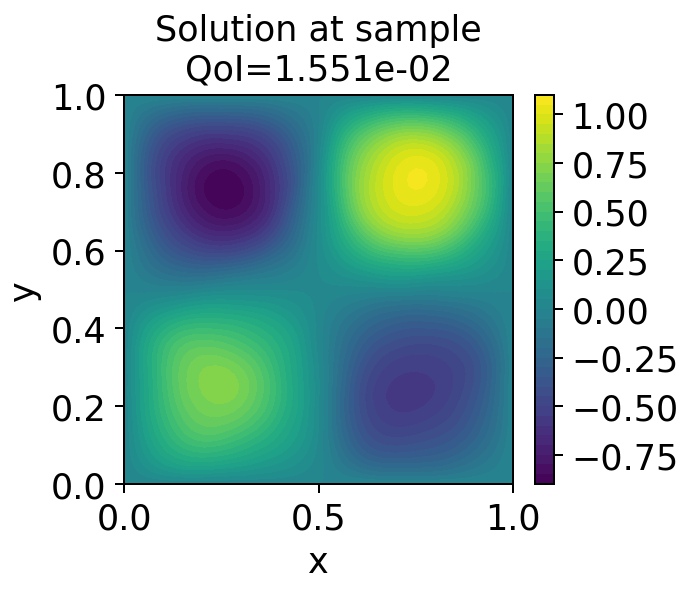}
\end{subfigure}\hfill
\begin{subfigure}[t]{0.32\textwidth}
  \centering
  \includegraphics[width=\linewidth]{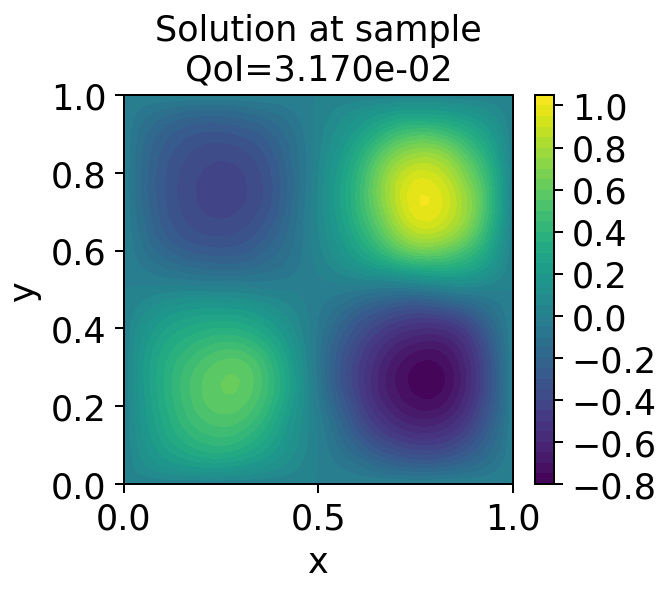}
\end{subfigure}
\caption{Same GRF parameter samples as in \Cref{fig:app-semilinear-mv-grf-samples} (top row), paired with state solutions (bottom row) at the CVaR SAA ($N_s=10000$) optimal control. }
\label{fig:app-semilinear-cvar-grf-samples}
\end{figure}

\begin{figure}[H]
\centering
\begin{subfigure}[t]{0.32\textwidth}
  \centering
  \includegraphics[width=\linewidth]{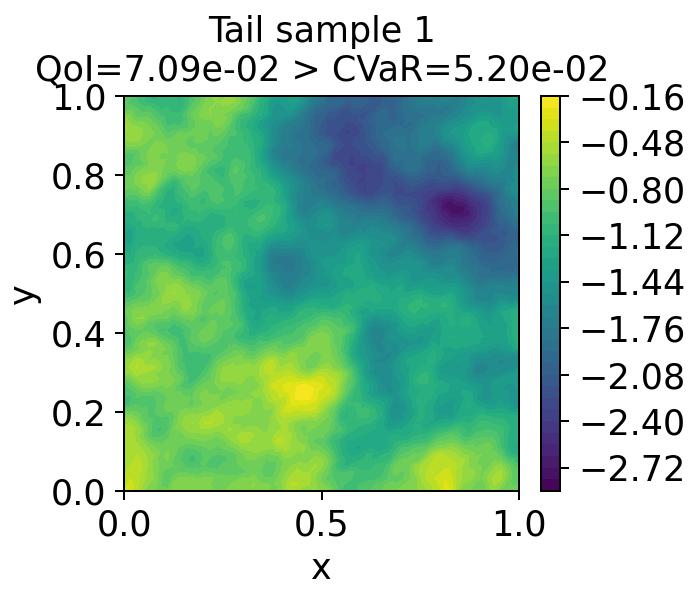}
\end{subfigure}\hfill
\begin{subfigure}[t]{0.32\textwidth}
  \centering
  \includegraphics[width=\linewidth]{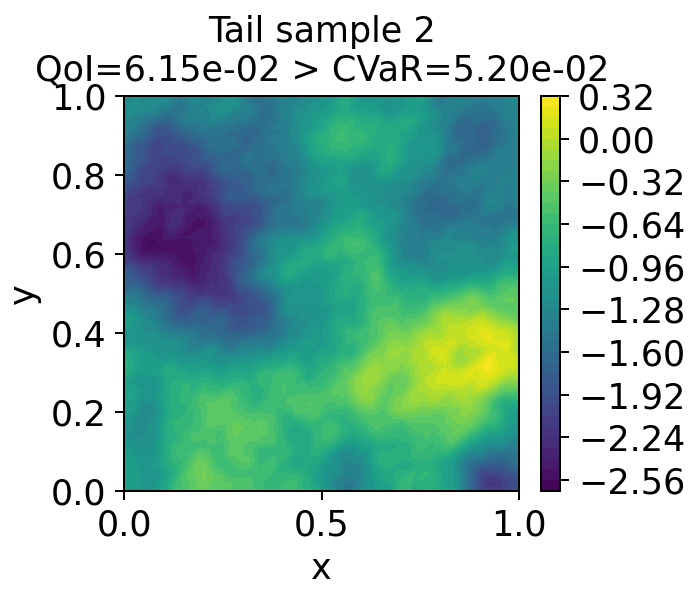}
\end{subfigure}\hfill
\begin{subfigure}[t]{0.32\textwidth}
  \centering
  \includegraphics[width=\linewidth]{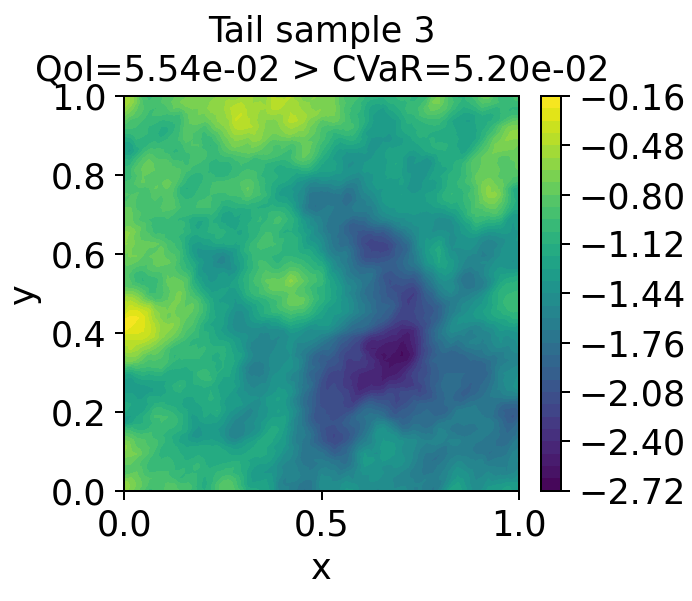}
\end{subfigure}

\begin{subfigure}[t]{0.32\textwidth}
  \centering
  \includegraphics[width=\linewidth]{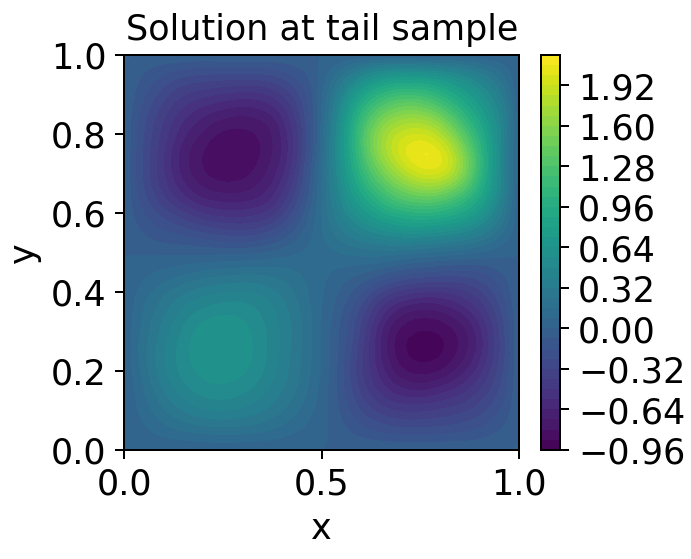}
\end{subfigure}\hfill
\begin{subfigure}[t]{0.32\textwidth}
  \centering
  \includegraphics[width=\linewidth]{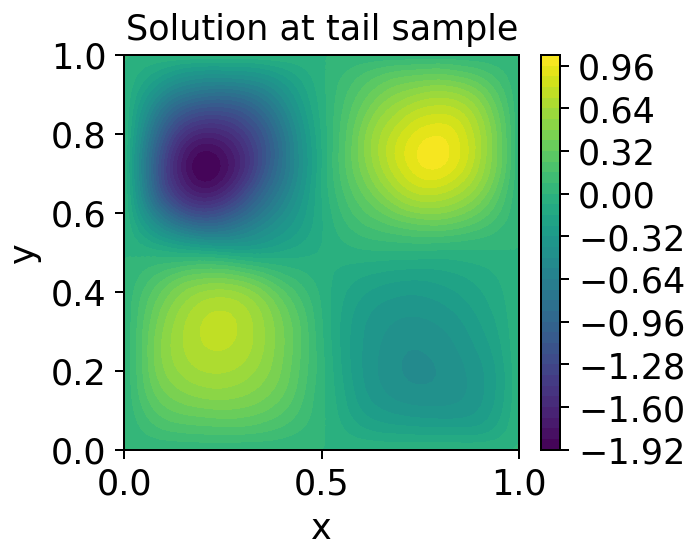}
\end{subfigure}\hfill
\begin{subfigure}[t]{0.32\textwidth}
  \centering
  \includegraphics[width=\linewidth]{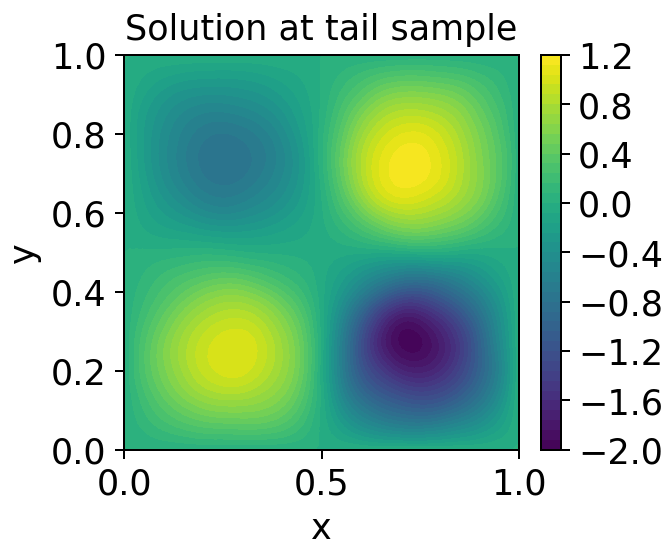}
\end{subfigure}
\caption{CVaR semilinear tail GRF parameter samples (top row) and corresponding state solutions (bottom row), computed at the SAA ($N_s=10000$) optimal control.}
\label{fig:app-semilinear-cvar-tail-samples}
\end{figure}

The first group of figures shows representative parameter draws from the Gaussian random field (GRF) and the corresponding semilinear state solutions at the SAA ($N_s=10000$) optimal control.  We show such plots both for the mean--variance optimization (\Cref{fig:app-semilinear-mv-grf-samples}) and the CVaR optimization (\Cref{fig:app-semilinear-cvar-grf-samples}).  For the CVaR optimization, we also show the samples whose QoI values exceed the $\CVaR_{0.95}$ threshold (tail samples) and their corresponding state solutions (\Cref{fig:app-semilinear-cvar-tail-samples}).

The regular parameter samples in \Cref{fig:app-semilinear-mv-grf-samples,fig:app-semilinear-cvar-grf-samples} appear random and spread across a range of field values, confirming that the samples are drawn correctly from the parameter distribution without any systematic bias.
The tail samples (\Cref{fig:app-semilinear-cvar-tail-samples}) look markedly different from the regular samples (their colorbars show that the parameter values are far from the mean) and their corresponding states have a different landscape.
This contrast illustrates why explicitly modeling the tail in CVaR optimization is important: the tail samples represent genuinely extreme scenarios that would be missed by risk-neutral or mean-variance objectives.

\FloatBarrier
\subsection{Optimal controls and states}
The next figures report the optimal control and coefficient vector
for the best-performing (lowest $J_{\rm true}(z^\ast)$) mixture Taylor method and for the SAA baseline with the largest sample size, side by side.  They provide a visual check that the mixture Taylor control closely resembles the large-sample SAA control.

\begin{figure}[htbp]
\centering
\includegraphics[width=0.495\linewidth]{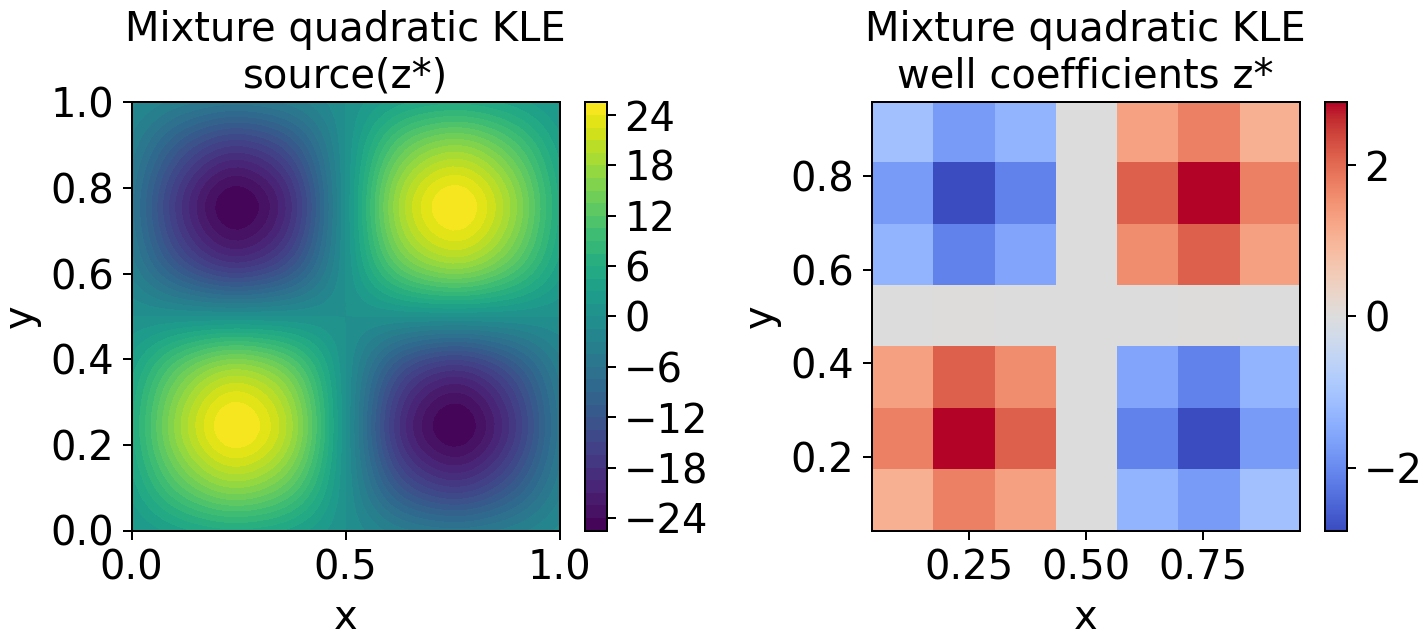}\hspace{0.15em}%
\includegraphics[width=0.495\linewidth]{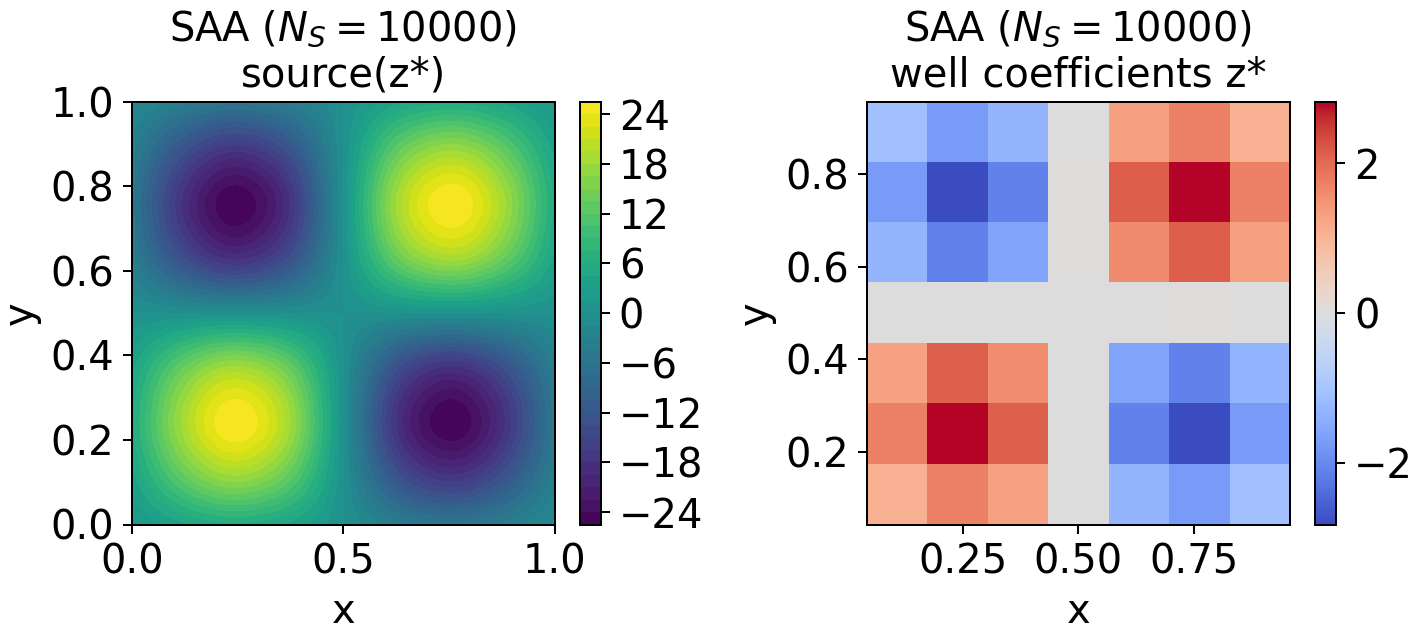}
\caption{Mean--variance semilinear optimal control source and coefficient
  vector. Left: best-performing mixture Taylor method (mixture quadratic
  KLE). Right: SAA with the largest sample size ($N_s=10000$).}
\label{fig:app-semilinear-mv-controls}
\end{figure}

\begin{figure}[htbp]
\centering
\includegraphics[width=0.495\linewidth]{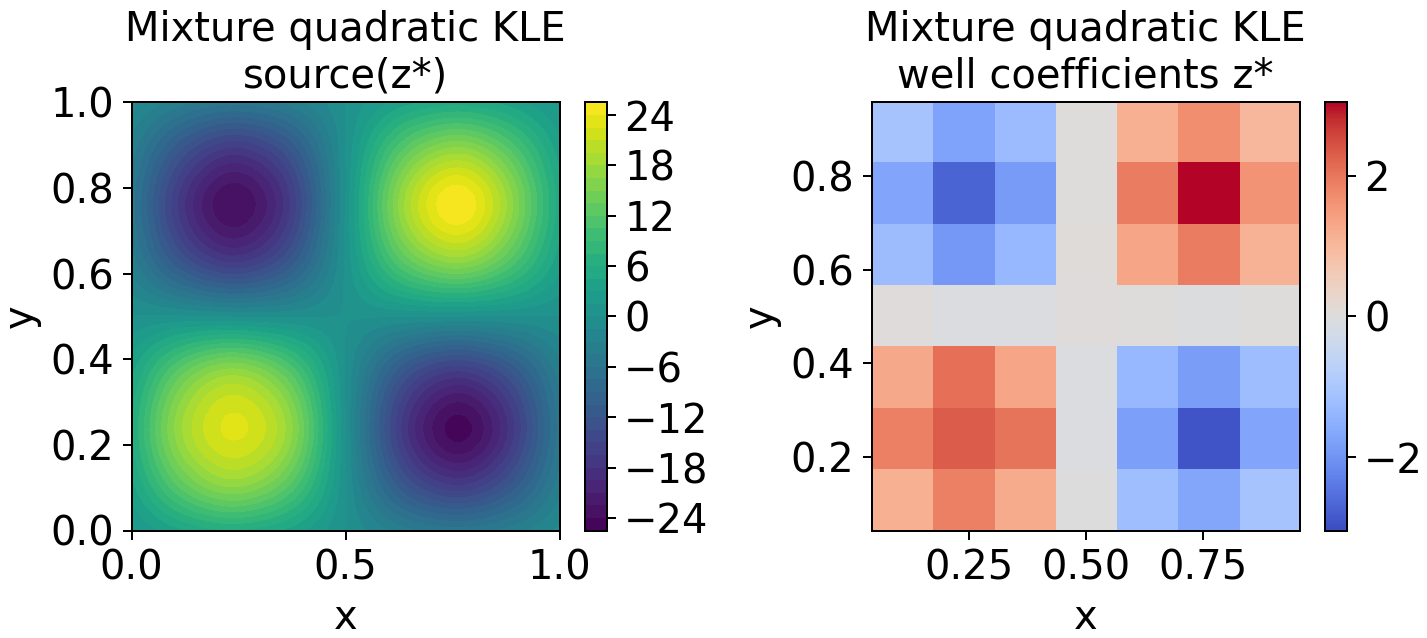}\hspace{0.15em}%
\includegraphics[width=0.495\linewidth]{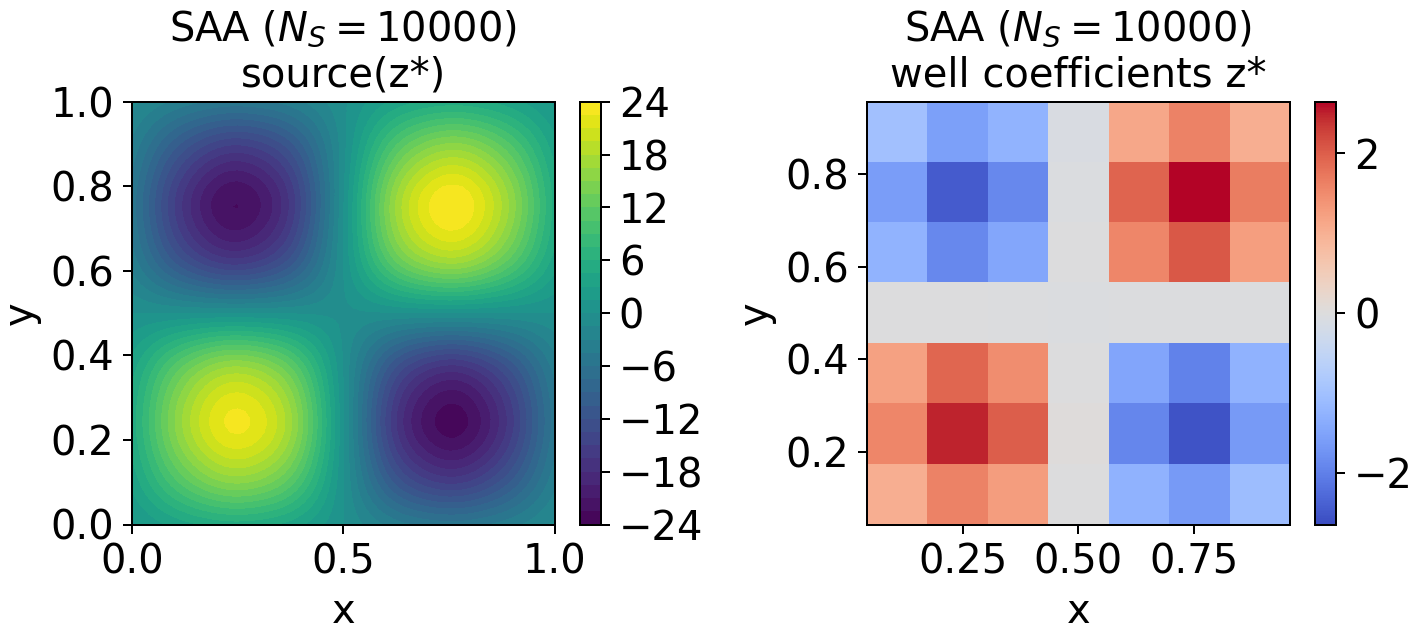}
\caption{CVaR semilinear optimal control source and coefficient vector. Left:
  best-performing mixture Taylor method (mixture quadratic KLE). Right: SAA
  with the largest sample size ($N_s=10000$).}
\label{fig:app-semilinear-cvar-controls}
\end{figure}

\FloatBarrier
\subsection{Full solution comparisons}

\begin{figure}[htbp]
\centering
% ── Mean-variance row ──────────────────────────────────────────────────────
\begin{subfigure}[t]{0.33\textwidth}
  \centering
  \includegraphics[width=\linewidth]{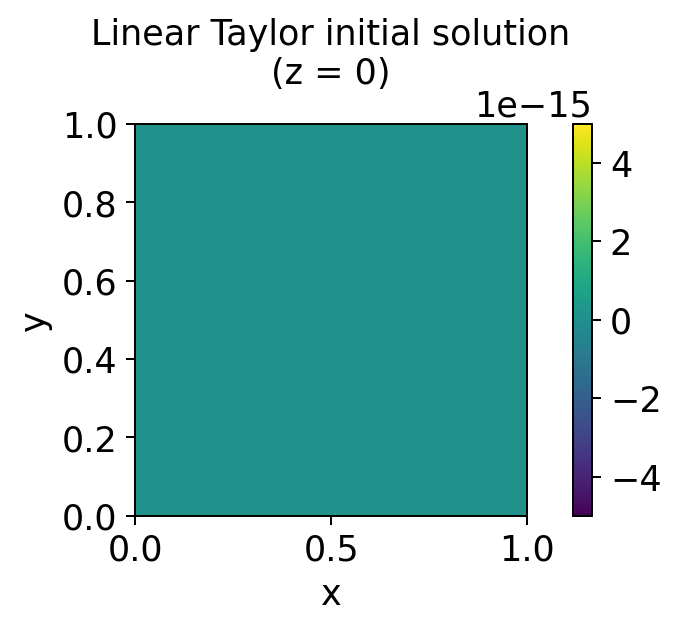}
\end{subfigure}\hfill
\begin{subfigure}[t]{0.33\textwidth}
  \centering
  \includegraphics[width=\linewidth]{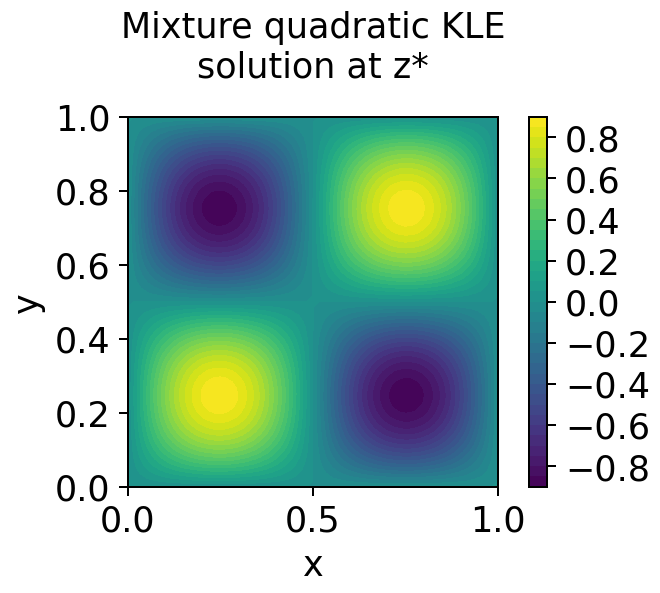}
\end{subfigure}\hfill
\begin{subfigure}[t]{0.33\textwidth}
  \centering
  \includegraphics[width=\linewidth]{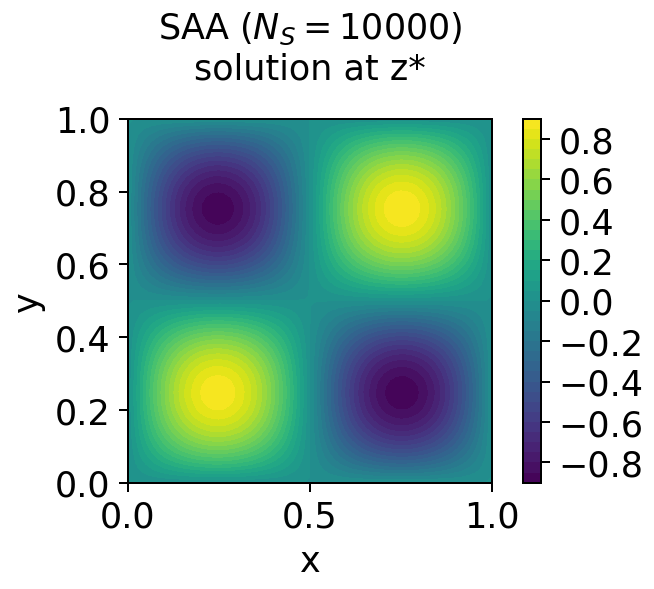}
\end{subfigure}

\vspace{0.5em}

% ── CVaR row ───────────────────────────────────────────────────────────────
\begin{subfigure}[t]{0.33\textwidth}
  \centering
  \includegraphics[width=\linewidth]{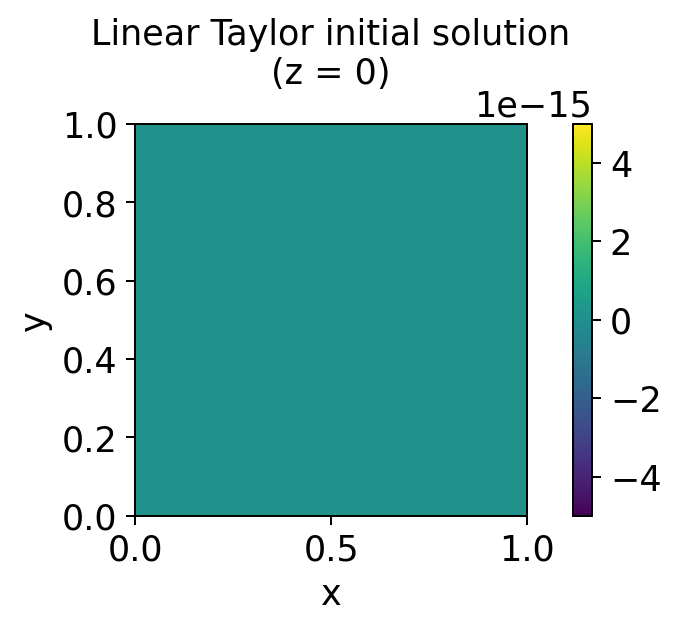}
\end{subfigure}\hfill
\begin{subfigure}[t]{0.33\textwidth}
  \centering
  \includegraphics[width=\linewidth]{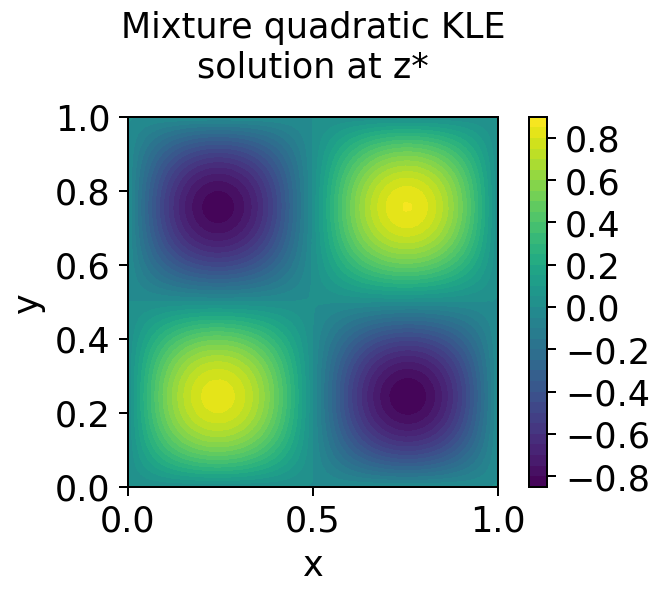}
\end{subfigure}\hfill
\begin{subfigure}[t]{0.33\textwidth}
  \centering
  \includegraphics[width=\linewidth]{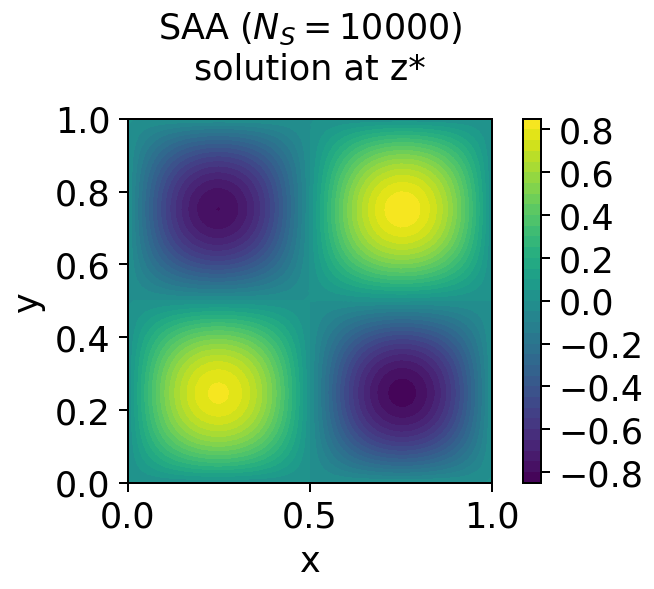}
\end{subfigure}
\caption{Semilinear solution comparisons.
  Top row (mean--variance) --- left: linear Taylor initial state ($z=0$);
  center: optimal state for the best-performing mixture Taylor method
  (mixture quadratic KLE); right: optimal state for SAA ($N_s=10000$).
  Bottom row (CVaR, $\alpha=0.95$) --- same layout as top row.}
\label{fig:app-semilinear-mv-sol-comp}\label{fig:app-semilinear-cvar-sol-comp}
\end{figure}

The final semilinear figures compare the optimal state, which is the solution state evaluated at the optimal control of the given method and at the mean parameter. Similar to the optimal control comparison, we show the optimal state for the best-performing mixture Taylor method and the SAA baseline with the largest sample size in Figure \ref{fig:app-semilinear-mv-sol-comp} and Figure \ref{fig:app-semilinear-cvar-sol-comp}, corresponding to the mean--variance and CVaR optimization, respectively. To show that these optimization problems are nontrivial, we also include the initial state of the linear expansion (i.e., the
state at the zero control $z=0$) in these figures. 
From the figures, we can see that the optimal state for the best-performing mixture Taylor method is close to the SAA optimal state, indicating that the mixture Taylor method is able to find a good control policy, and these states are significantly different from the initial state of the linear expansion. 

\clearpage
\FloatBarrier
\section{Additional figures for the Navier-Stokes problem}\label{sm:navierstokes}
This section collects additional figures for the Navier--Stokes boundary-control
experiment of the main text, including optimization histories, representative inflow-parameter and
velocity-magnitude samples, CVaR tail samples, optimized boundary-control
profiles, and optimal velocity-component comparisons across methods.

\FloatBarrier
\subsection{Optimization history}
\label{sm:ns-opt-history}
\begin{figure}[htbp]
  \centering
  \includegraphics[width=\linewidth]{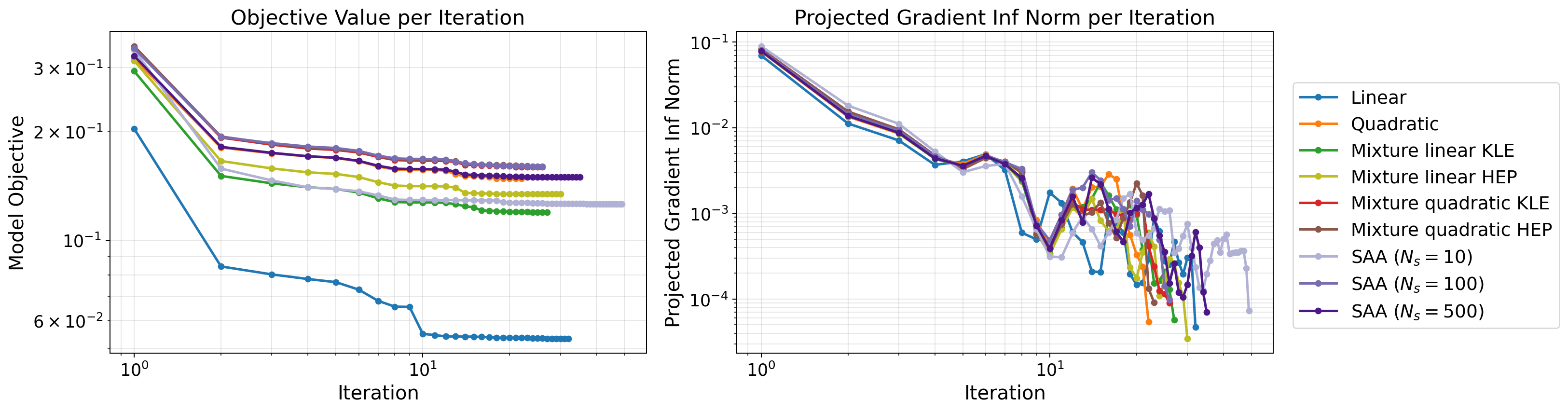}
  \caption{Mean--variance optimization history for the Navier--Stokes problem. Left: model objective value per iteration. Right: projected-gradient norm per iteration.}
  \label{fig:app-ns-mv-convergence}
\end{figure}

\begin{figure}[htbp]
  \centering
  \includegraphics[width=\linewidth]{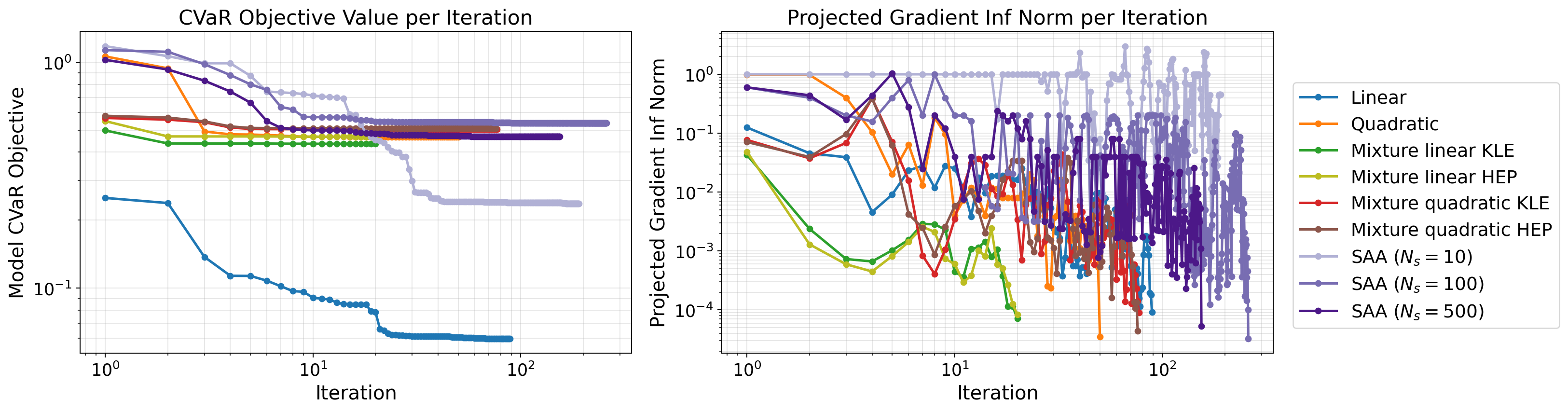}
  \caption{CVaR optimization history for the Navier--Stokes problem. Left: model objective value per iteration. Right: projected-gradient norm per iteration.}
  \label{fig:app-ns-cvar-convergence}
\end{figure}

\Cref{fig:app-ns-mv-convergence} shows the mean--variance approximate objective
and projected-gradient norm over iterations.
All Taylor and mixture Taylor surrogates converge smoothly; the SAA methods
exhibit noisier gradients, and smaller sample sizes require more iterations to
reach the prescribed first-order tolerance.
\Cref{fig:app-ns-cvar-convergence} shows the corresponding CVaR histories:
all Taylor-based models exhibit stable descent throughout, while low-sample
SAA runs exhibit large projected-gradient oscillations due to sampling noise.
The runs with $N_s\in\{10,20,50\}$ terminate early due to line-search failure,
leaving projected-gradient norms near $10^{-1}$; all remaining SAA runs
($N_s\ge 100$) and all Taylor-based methods converge to the prescribed
tolerance.

\FloatBarrier
\subsection{Inflow parameter and velocity-magnitude samples}
\begin{figure}[htbp]
\centering
\begin{subfigure}[t]{0.32\textwidth}
  \centering
  \includegraphics[width=\linewidth]{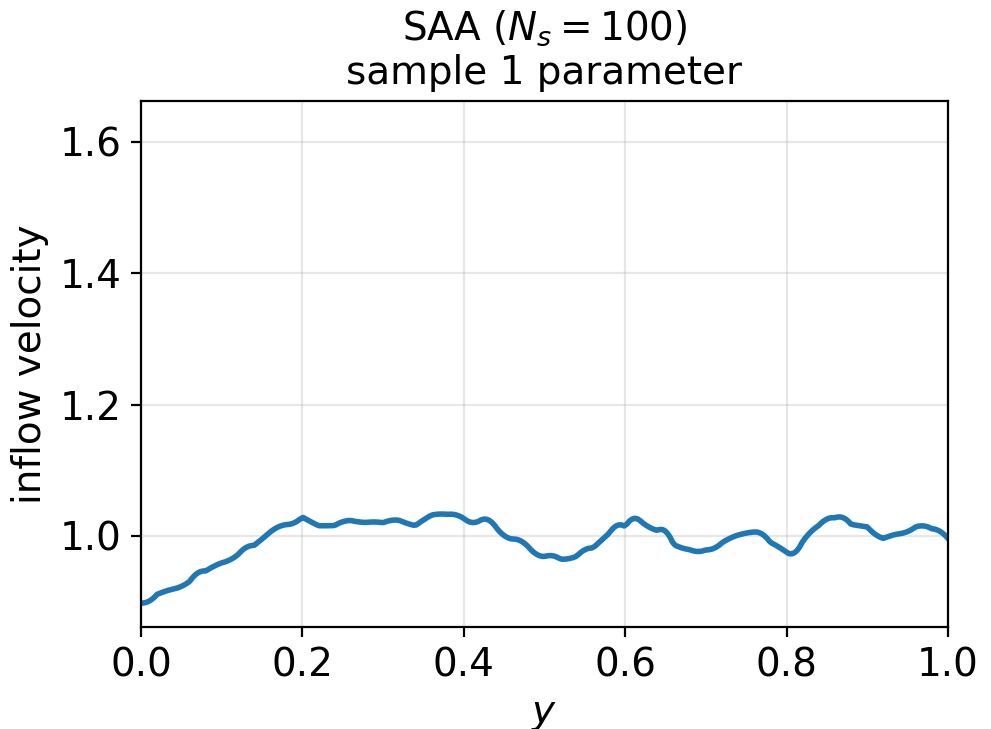}
\end{subfigure}\hfill
\begin{subfigure}[t]{0.32\textwidth}
  \centering
  \includegraphics[width=\linewidth]{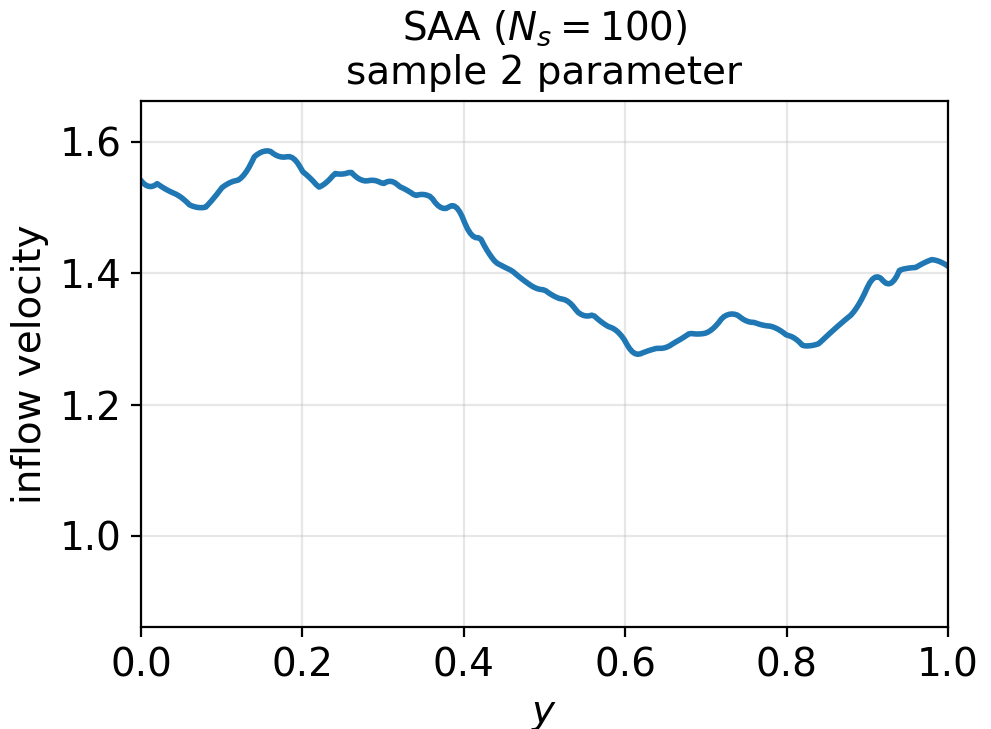}
\end{subfigure}\hfill
\begin{subfigure}[t]{0.32\textwidth}
  \centering
  \includegraphics[width=\linewidth]{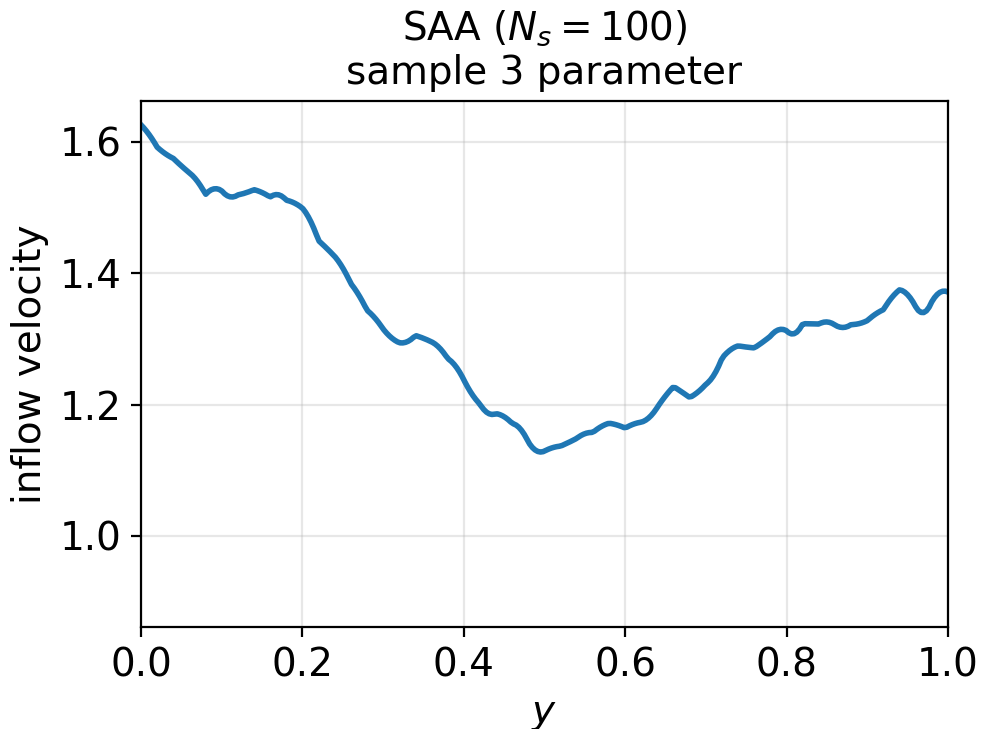}
\end{subfigure}

\begin{subfigure}[t]{0.32\textwidth}
  \centering
  \includegraphics[width=\linewidth]{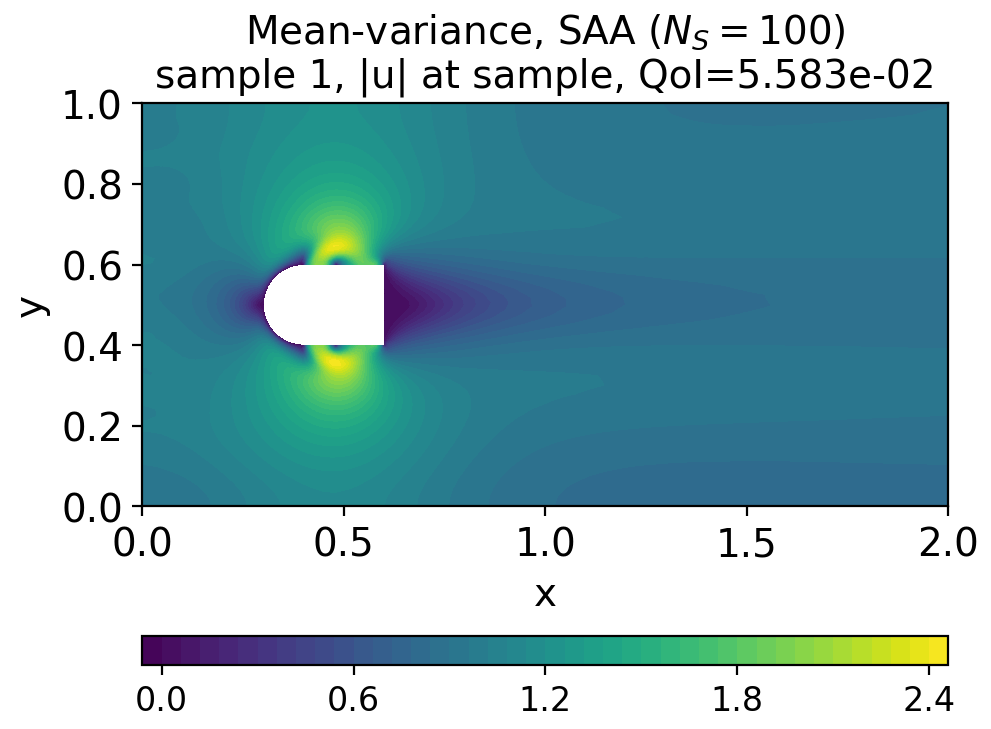}
\end{subfigure}\hfill
\begin{subfigure}[t]{0.32\textwidth}
  \centering
  \includegraphics[width=\linewidth]{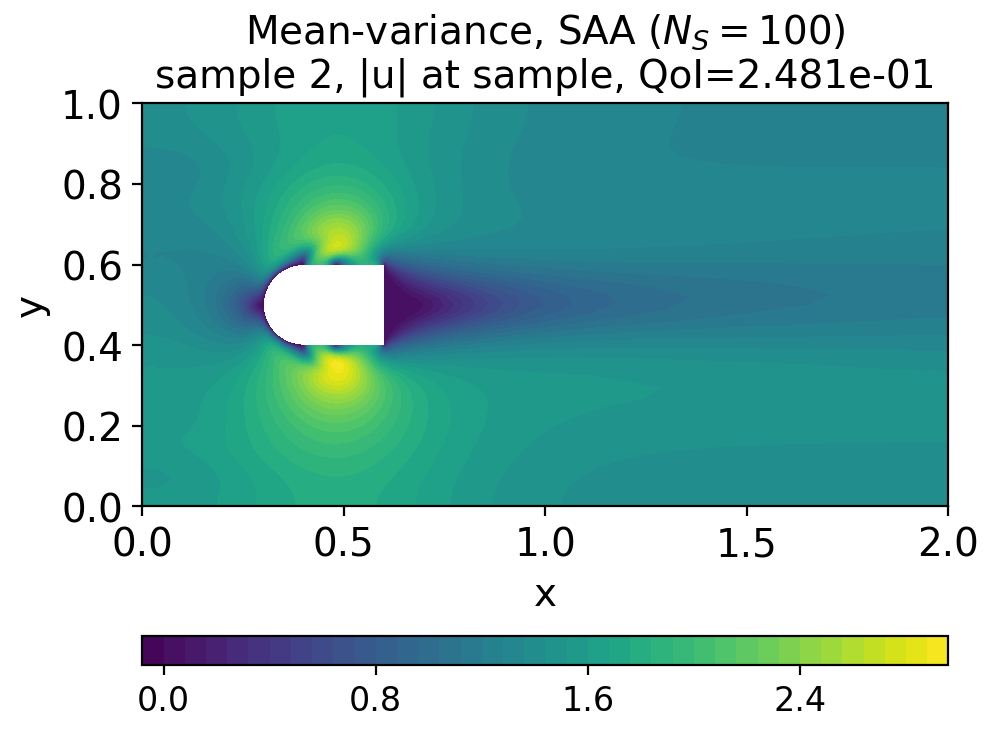}
\end{subfigure}\hfill
\begin{subfigure}[t]{0.32\textwidth}
  \centering
  \includegraphics[width=\linewidth]{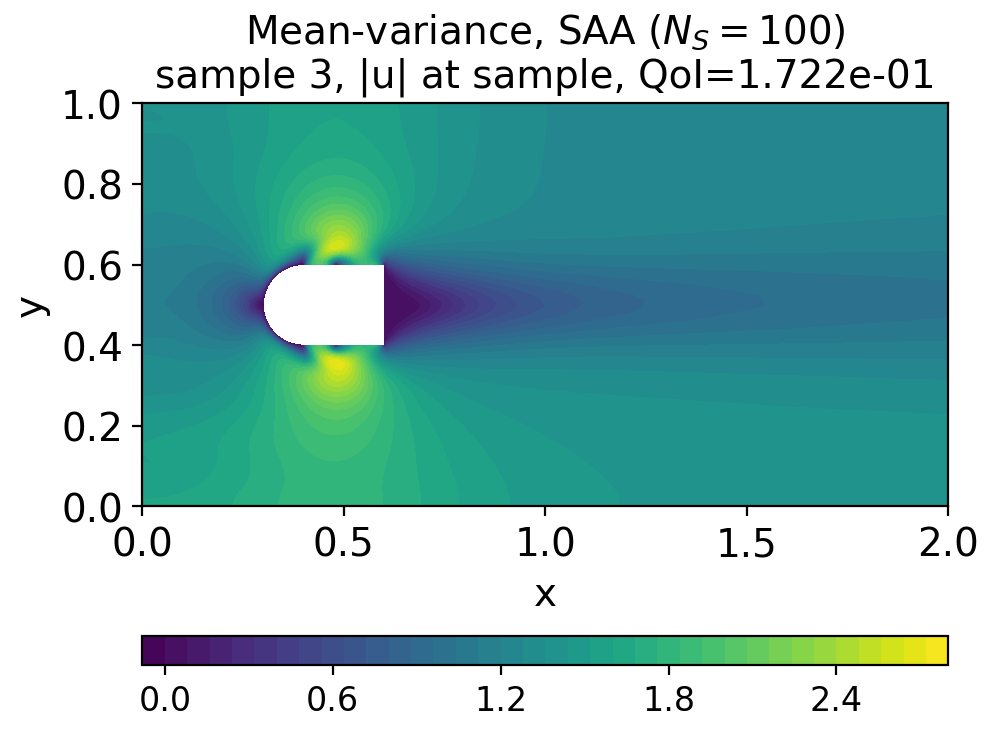}
\end{subfigure}

\begin{subfigure}[t]{0.32\textwidth}
  \centering
  \includegraphics[width=\linewidth]{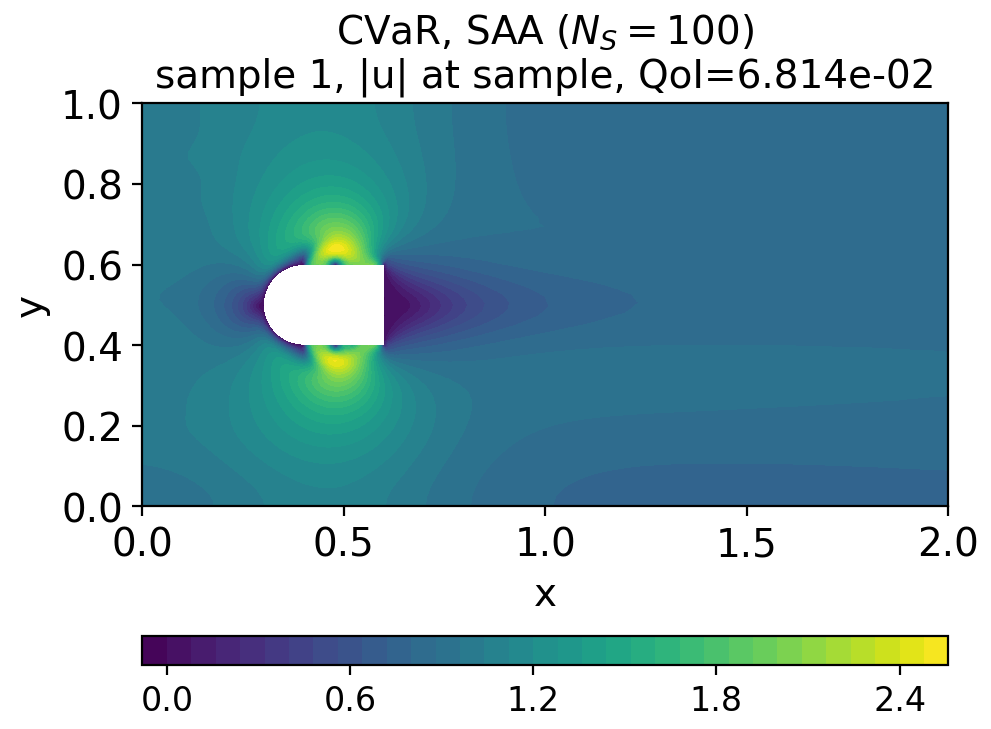}
\end{subfigure}\hfill
\begin{subfigure}[t]{0.32\textwidth}
  \centering
  \includegraphics[width=\linewidth]{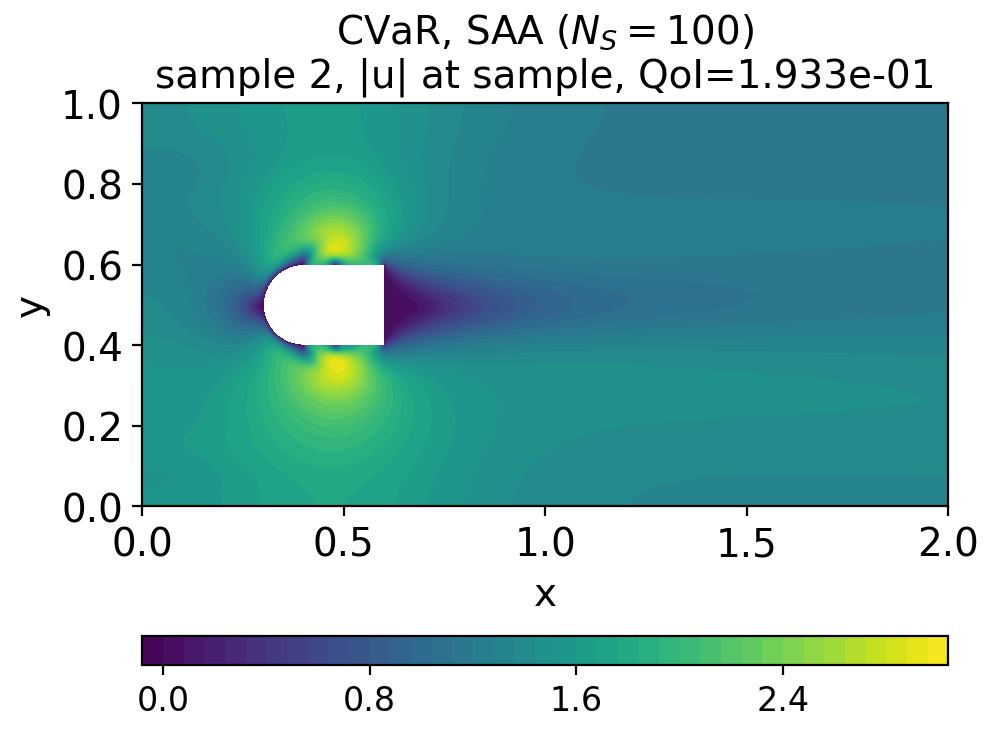}
\end{subfigure}\hfill
\begin{subfigure}[t]{0.32\textwidth}
  \centering
  \includegraphics[width=\linewidth]{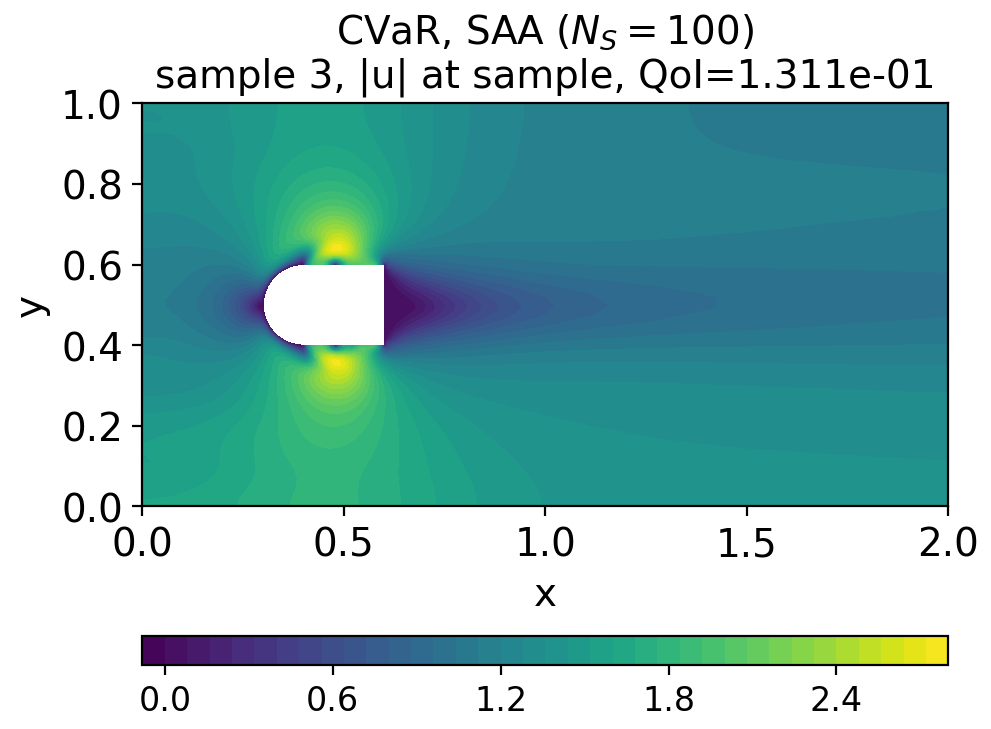}
\end{subfigure}
\caption{Navier--Stokes inflow-parameter samples (top row) and the resulting
  velocity-magnitude solutions at the mean--variance (middle row) and CVaR
  (bottom row) SAA ($N_s=100$) optimal controls. }
\label{fig:app-ns-grf-samples}
\end{figure}

\begin{figure}[htbp]
\centering
\begin{subfigure}[t]{0.32\textwidth}
  \centering
  \includegraphics[width=\linewidth]{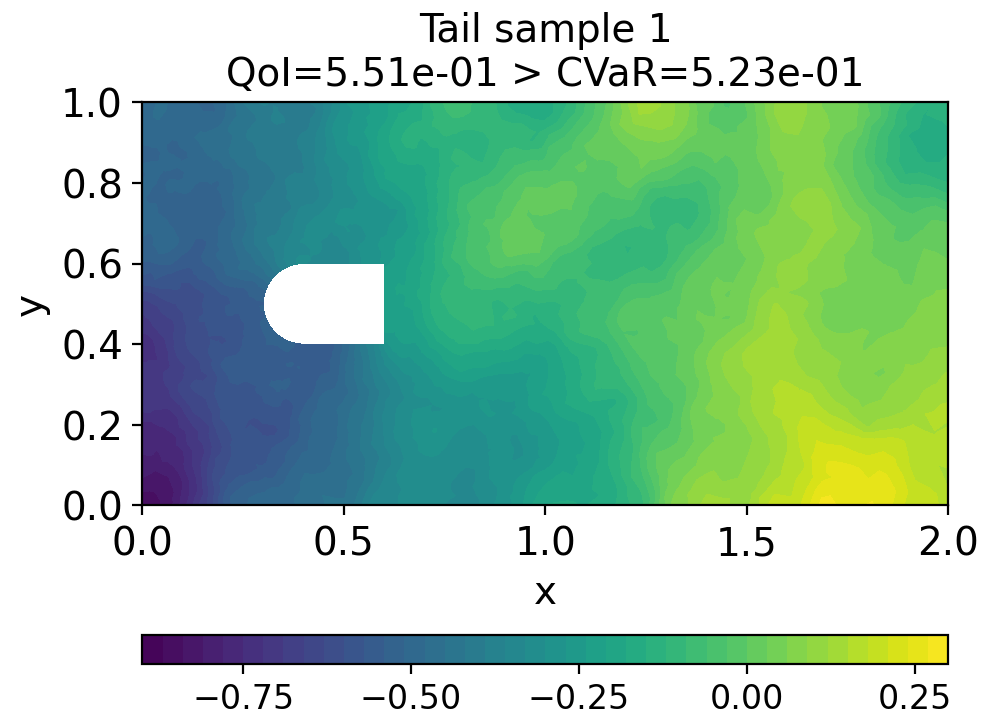}
\end{subfigure}\hfill
\begin{subfigure}[t]{0.32\textwidth}
  \centering
  \includegraphics[width=\linewidth]{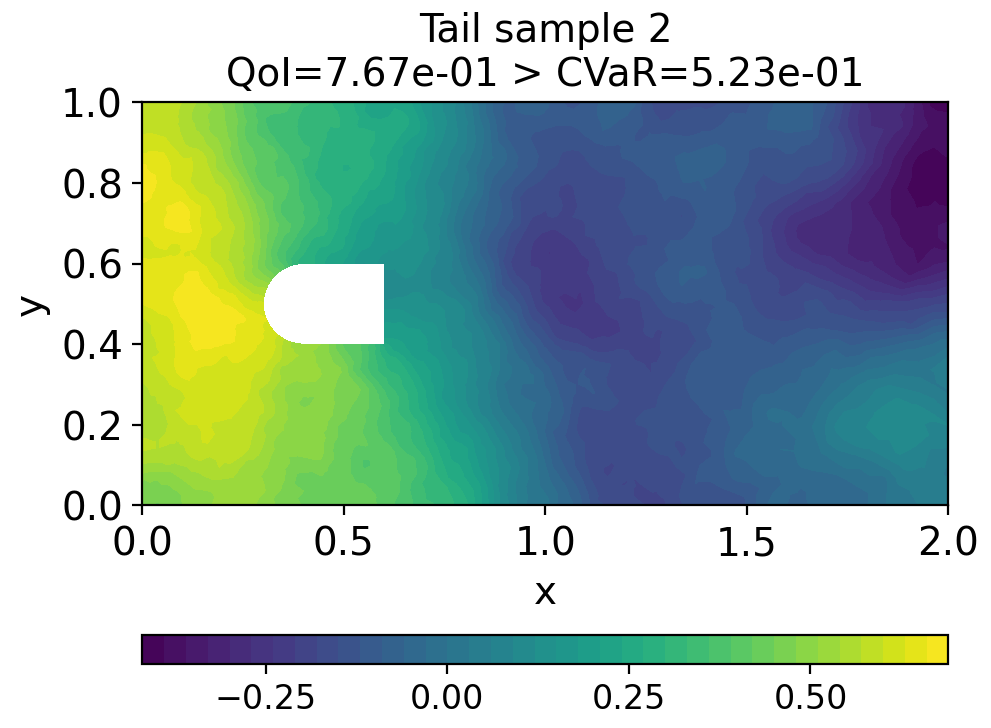}
\end{subfigure}\hfill
\begin{subfigure}[t]{0.32\textwidth}
  \centering
  \includegraphics[width=\linewidth]{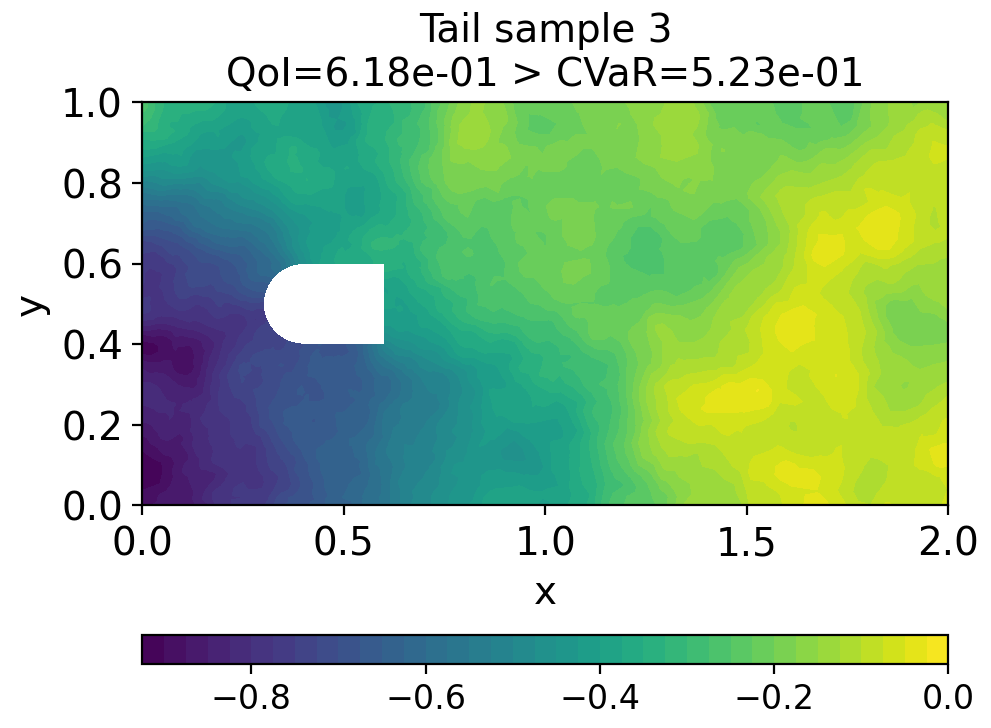}
\end{subfigure}

\begin{subfigure}[t]{0.32\textwidth}
  \centering
  \includegraphics[width=\linewidth]{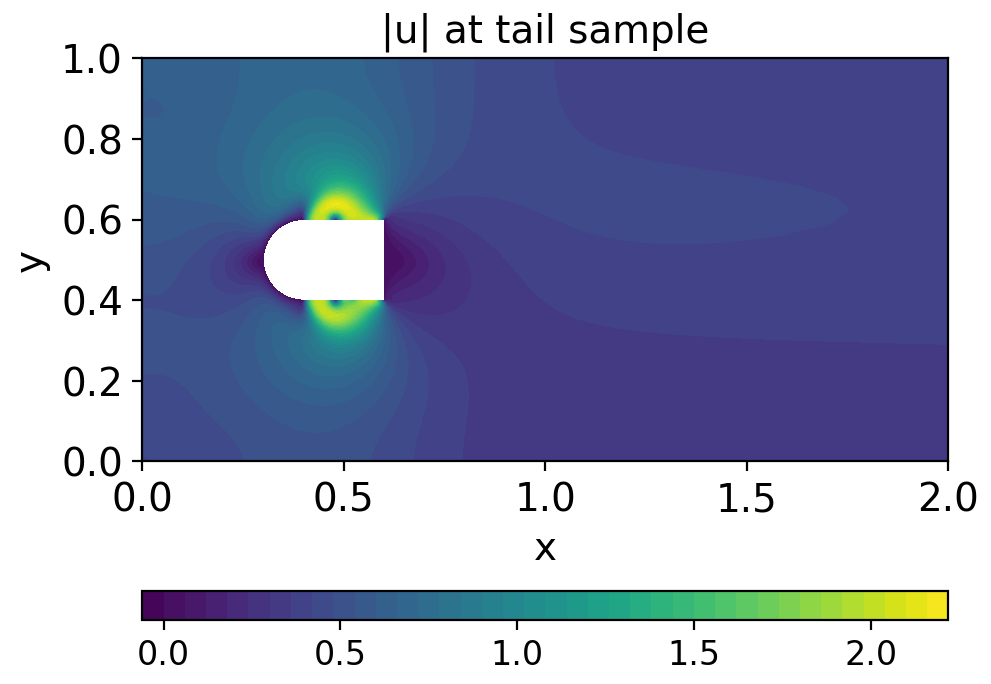}
\end{subfigure}\hfill
\begin{subfigure}[t]{0.32\textwidth}
  \centering
  \includegraphics[width=\linewidth]{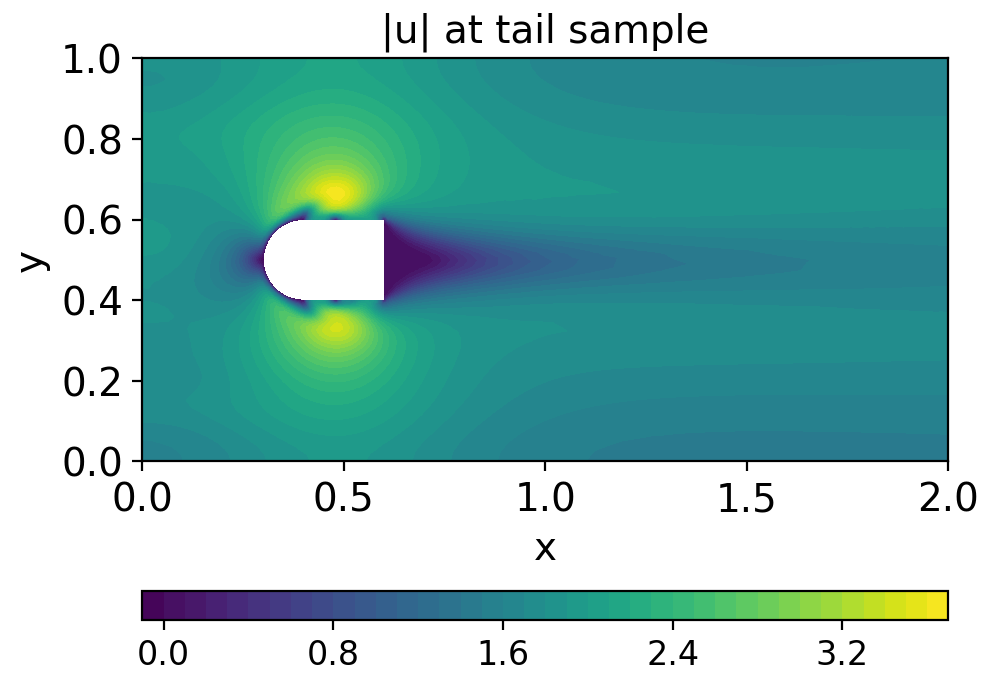}
\end{subfigure}\hfill
\begin{subfigure}[t]{0.32\textwidth}
  \centering
  \includegraphics[width=\linewidth]{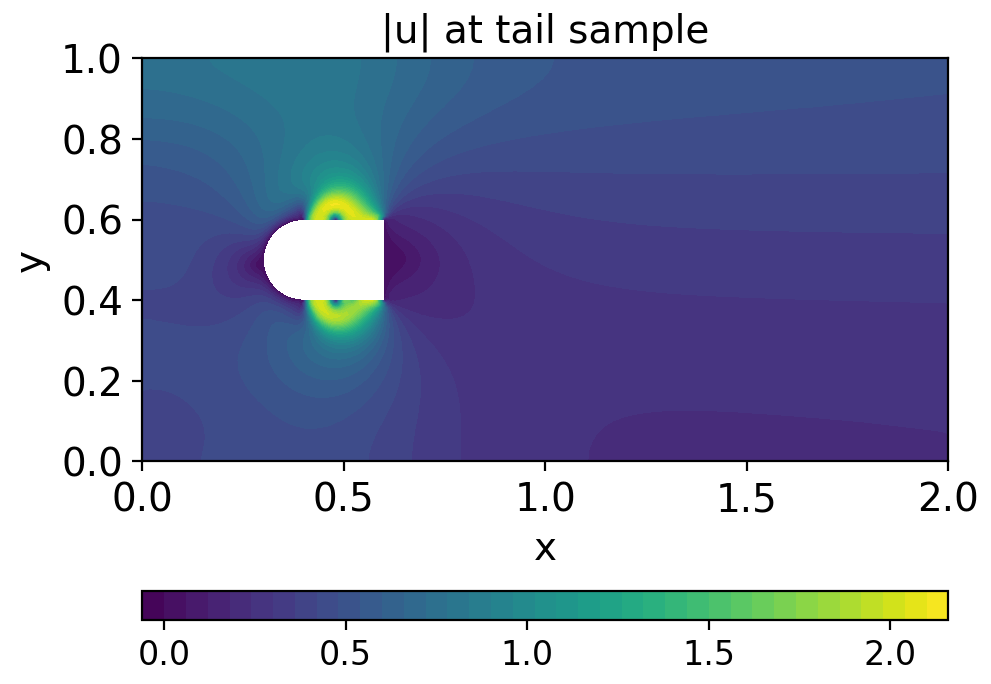}
\end{subfigure}
\caption{CVaR Navier--Stokes tail inflow-parameter samples (top row) and velocity-magnitude solutions (bottom row), computed at the SAA ($N_s=100$) optimal control.}
\label{fig:app-ns-cvar-tail-samples}
\end{figure}

Similarly to the semilinear elliptic case (\Cref{sm:semilinear}), we show
representative draws of inflow-parameters from the GRF and the resulting
velocity-magnitude solutions at both the mean--variance and CVaR optimal
controls (\Cref{fig:app-ns-grf-samples}), as well as the tail samples whose
QoI values exceed the threshold $\CVaR_{0.95}$ together with their
corresponding velocity fields (\Cref{fig:app-ns-cvar-tail-samples}).

Similar to what was observed in the semilinear case, the velocity-magnitude
solutions under CVaR optimal control (\Cref{fig:app-ns-grf-samples}, bottom
row) closely resemble those under mean--variance optimal control (middle row)
for the regular samples, confirming that CVaR optimization does not sacrifice
control quality on typical flow realizations.  The tail samples
(\Cref{fig:app-ns-cvar-tail-samples}), whose corresponding optimal states exhibit stronger recirculation zones and higher-velocity wakes behind the obstacle, again reinforce the importance of explicitly modeling the tail in the cases where risk needs to be controlled. 

\FloatBarrier
\subsection{Optimal boundary controls}
\begin{figure}[htbp]
\centering
\includegraphics[width=0.65\linewidth]{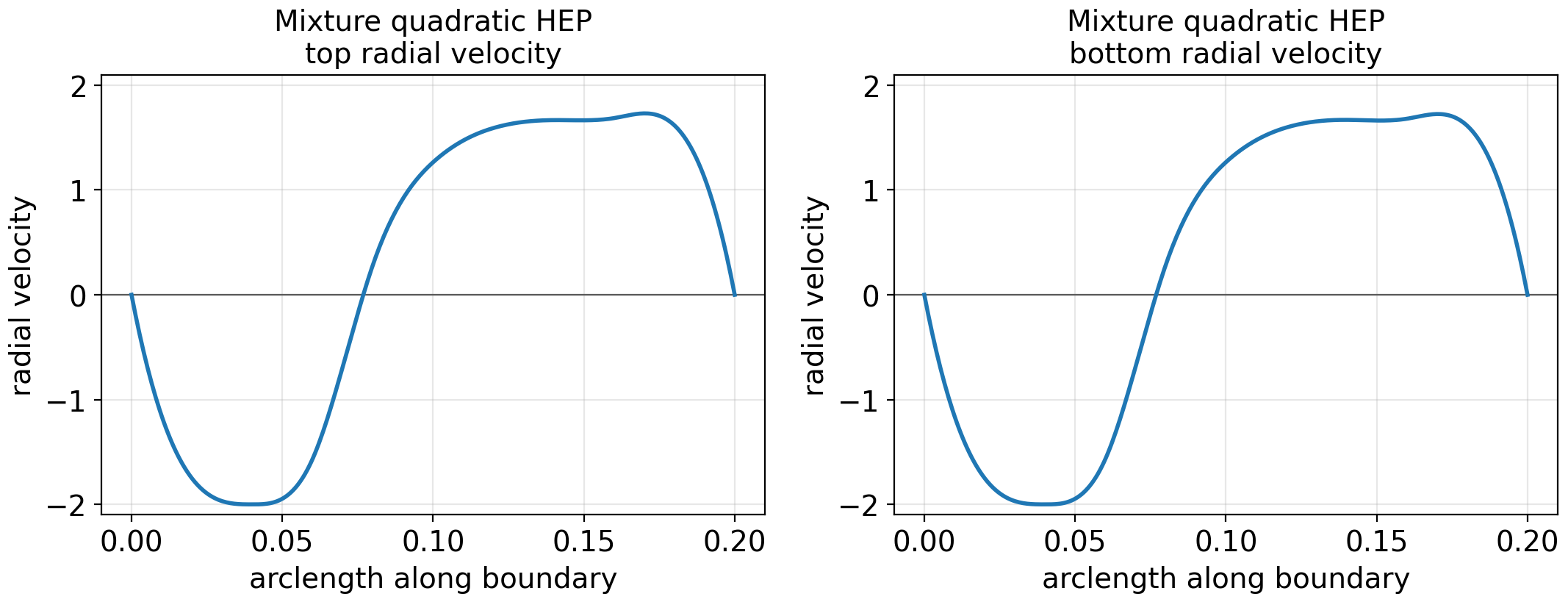}
\smallskip
\includegraphics[width=0.65\linewidth]{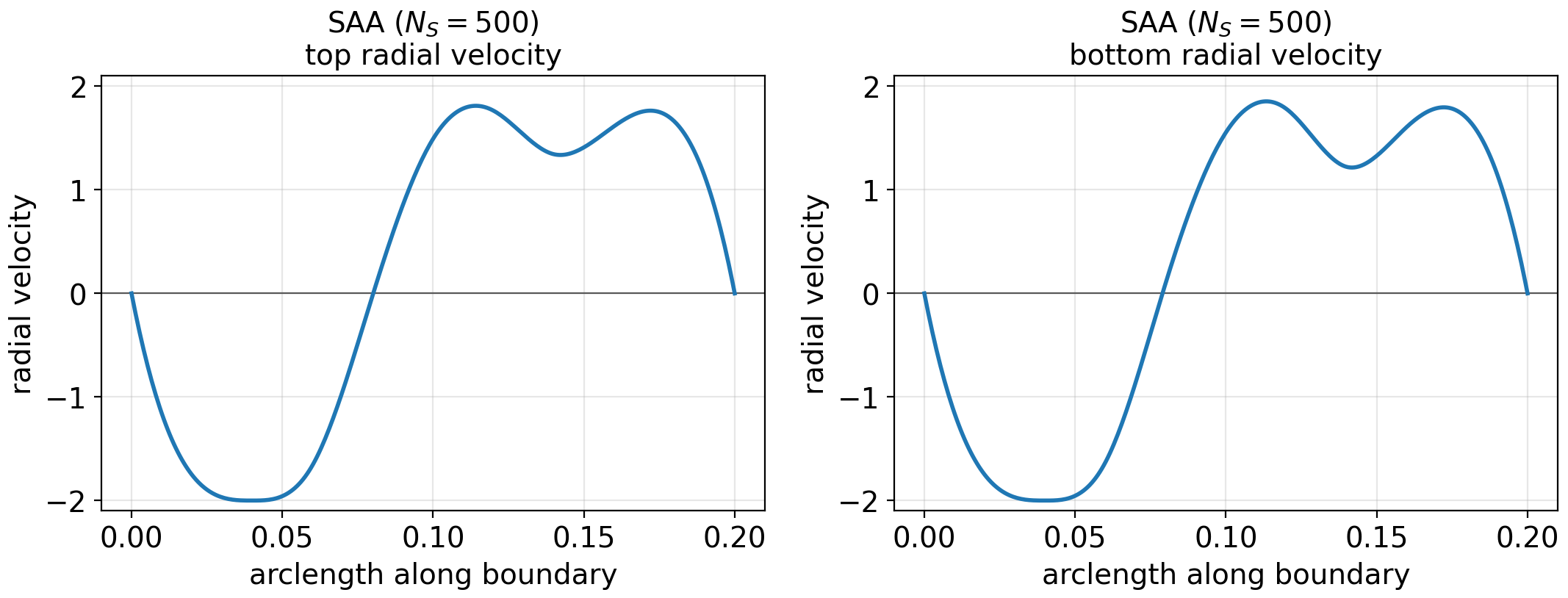}
\caption{Mean--variance Navier--Stokes optimal boundary controls. Top: mixture quadratic HEP; bottom: SAA ($N_s=500$).}
\label{fig:app-ns-mv-controls}
\end{figure}

\begin{figure}[htbp]
\centering
\includegraphics[width=0.65\linewidth]{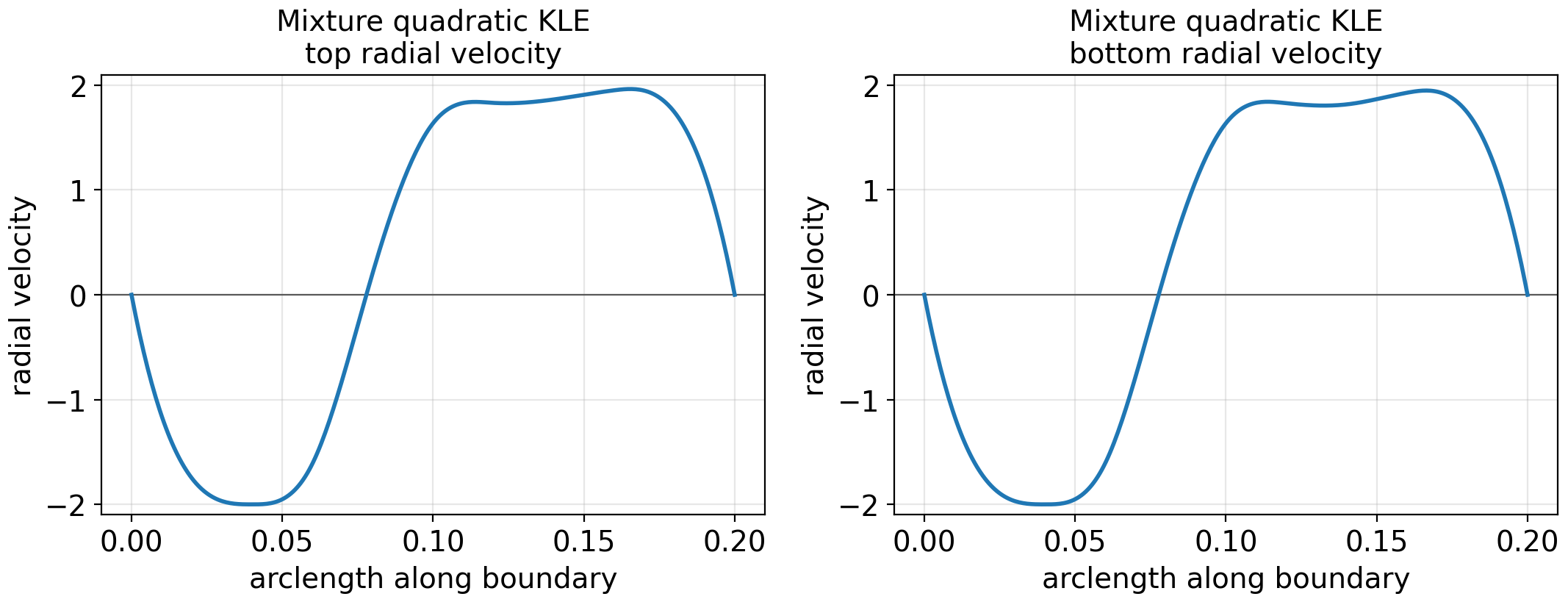}
\smallskip
\includegraphics[width=0.65\linewidth]{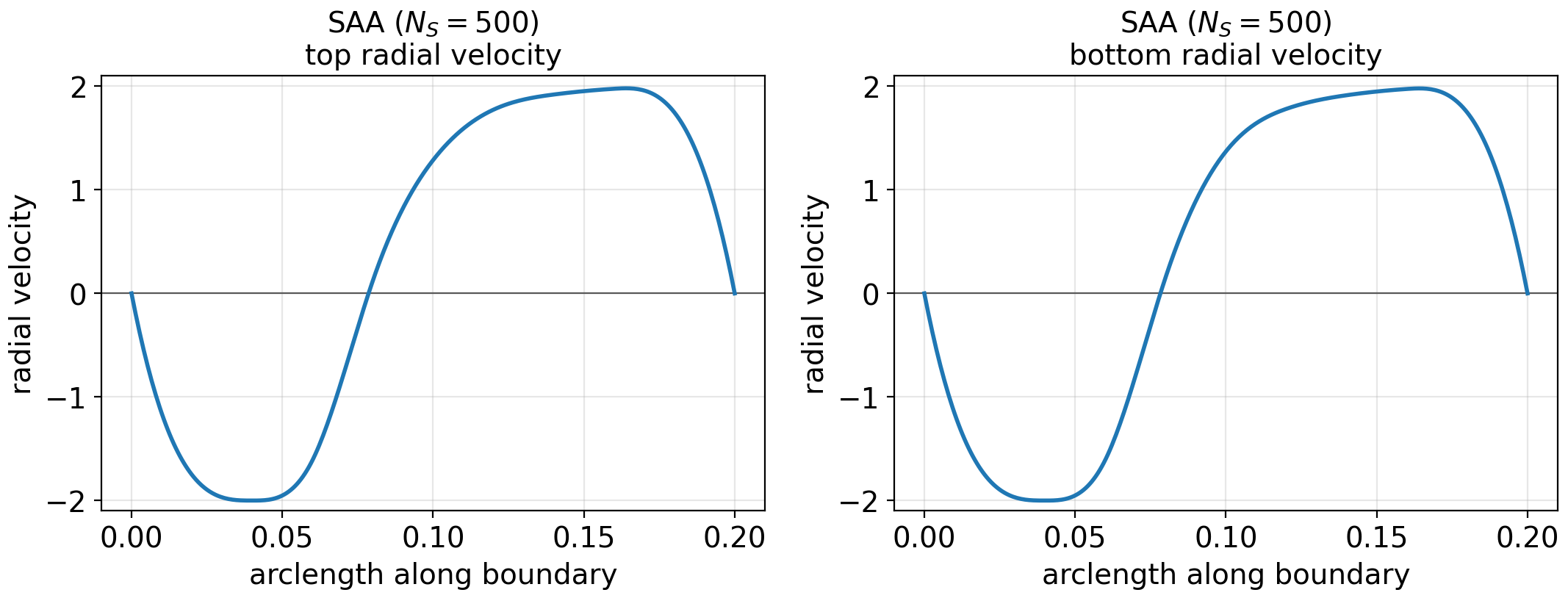}
\caption{CVaR Navier--Stokes optimal boundary controls. Top: mixture quadratic KLE; bottom: SAA ($N_s=500$).}
\label{fig:app-ns-cvar-controls}
\end{figure}

We then compare the optimal controls obtained by the best-performing (lowest $J_{\rm true}(z^\ast)$) mixture Taylor method and the SAA baseline with the largest sample size as in the semilinear case. Instead of comparing the discrete control coefficients, we compare the top and bottom boundary-control profiles, which are linear combinations of spline basis functions under the coefficient vector we are controlling and are more physically meaningful. Figures \ref{fig:app-ns-mv-controls} and \ref{fig:app-ns-cvar-controls} show detailed results for the mean--variance and CVaR optimization, respectively.
From the plots, again, we see highly similar control profiles for the best-performing mixture Taylor method and the SAA baseline with the largest sample size.

\FloatBarrier
\subsection{Optimal velocity components}
\begin{figure}[htbp]
\centering
\begin{subfigure}[t]{0.28\textwidth}
  \centering
  \includegraphics[width=\linewidth]{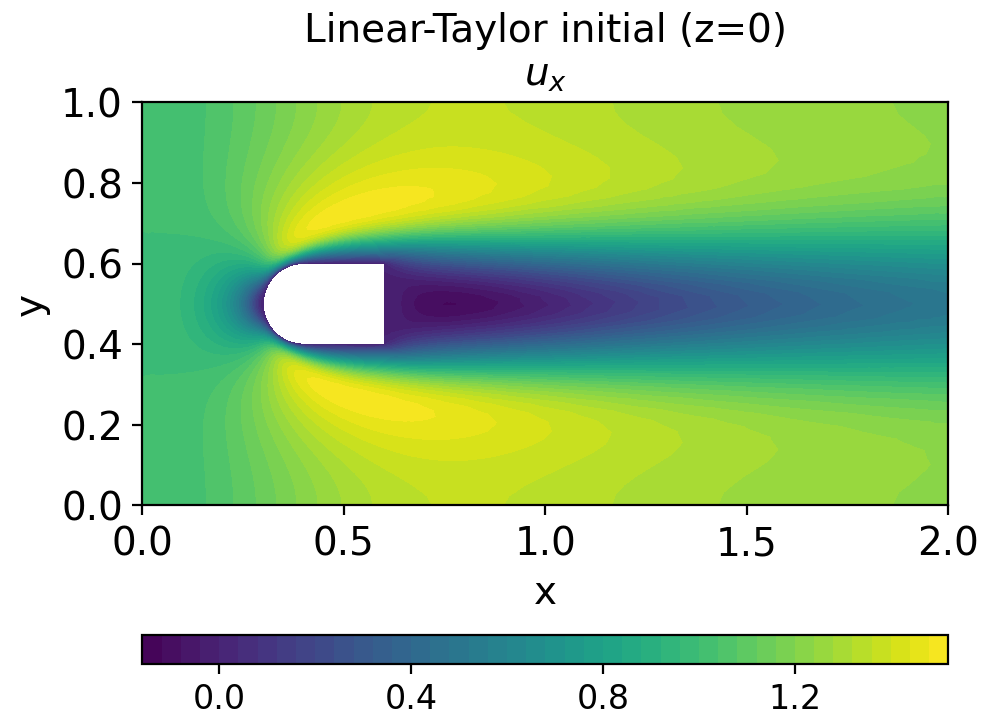}
\end{subfigure}\hfill
\begin{subfigure}[t]{0.28\textwidth}
  \centering
  \includegraphics[width=\linewidth]{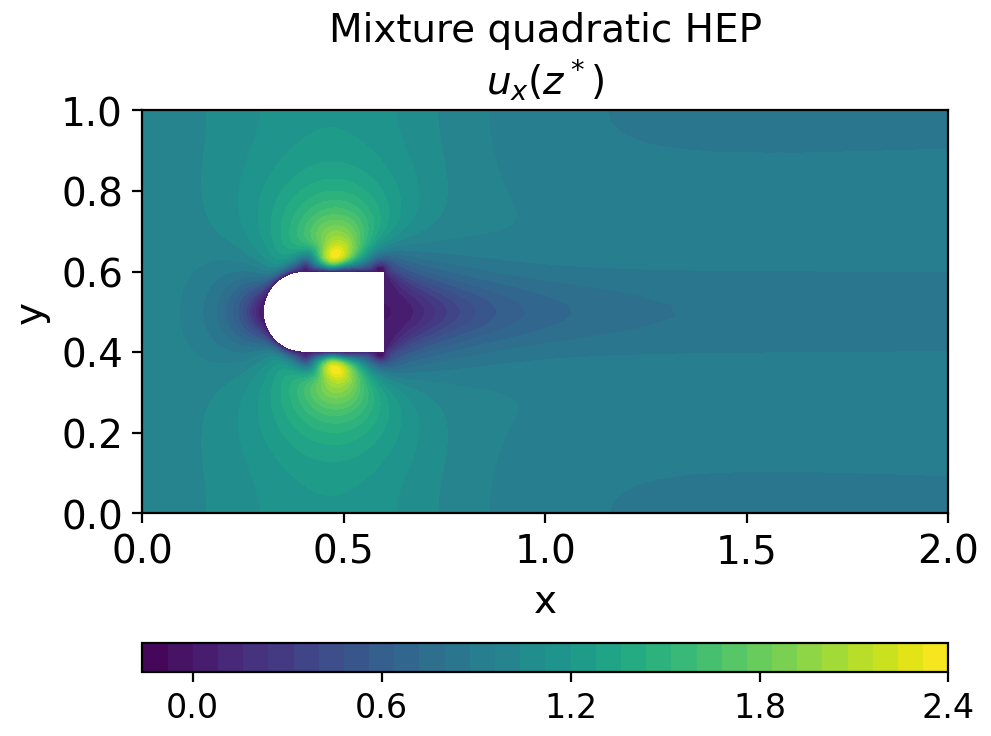}
\end{subfigure}\hfill
\begin{subfigure}[t]{0.28\textwidth}
  \centering
  \includegraphics[width=\linewidth]{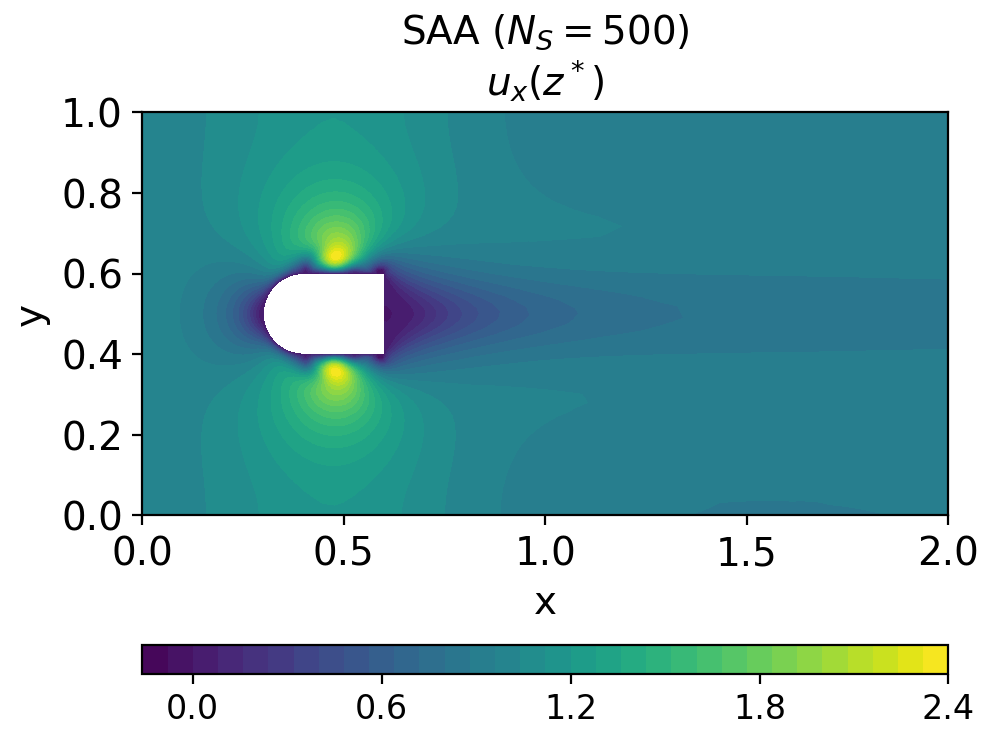}
\end{subfigure}

\begin{subfigure}[t]{0.28\textwidth}
  \centering
  \includegraphics[width=\linewidth]{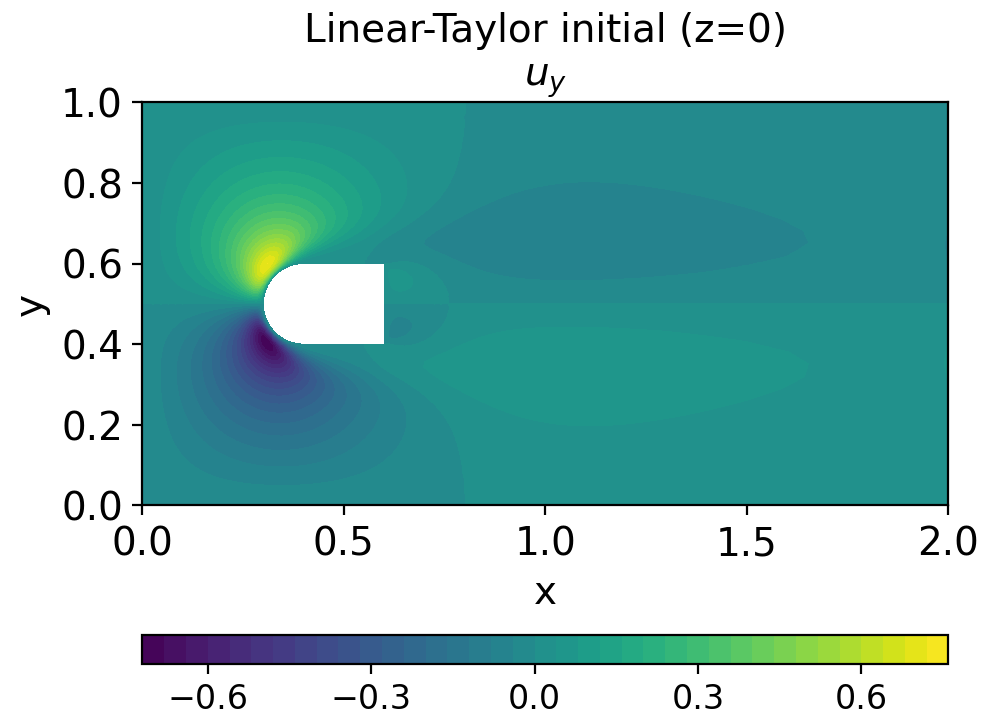}
\end{subfigure}\hfill
\begin{subfigure}[t]{0.28\textwidth}
  \centering
  \includegraphics[width=\linewidth]{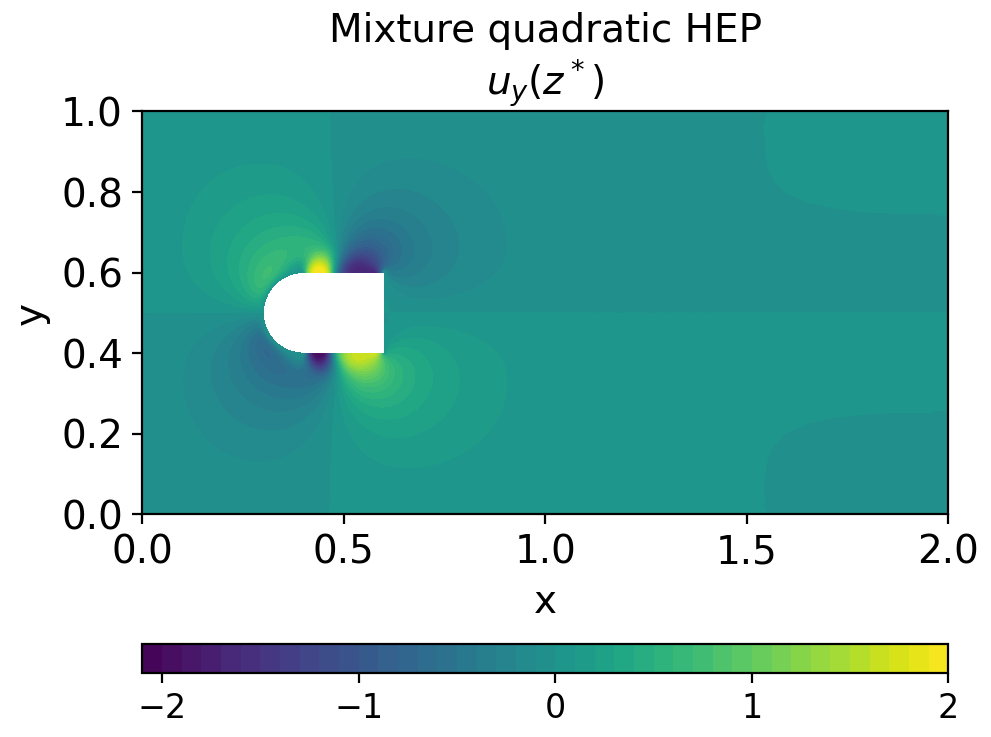}
\end{subfigure}\hfill
\begin{subfigure}[t]{0.28\textwidth}
  \centering
  \includegraphics[width=\linewidth]{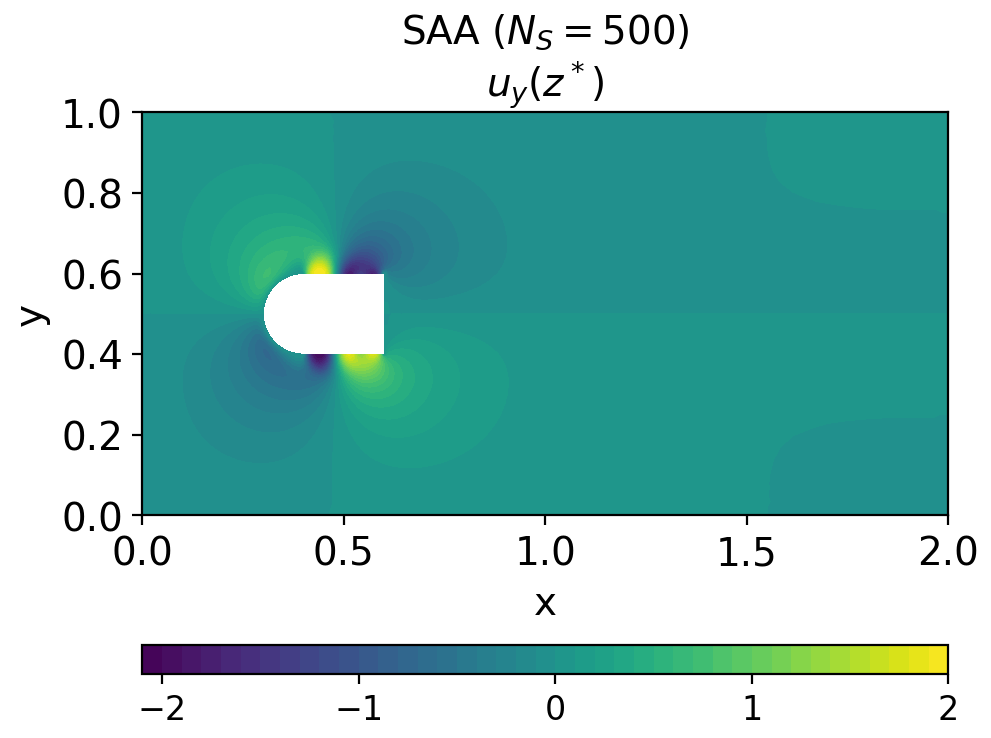}
\end{subfigure}
\caption{Mean--variance N--S velocity fields vs.\ initial state at $z=0$.
  Columns: $z=0$, mixture quadratic HEP, SAA ($N_s=500$). Rows: $u_x$, $u_y$.}
\label{fig:app-ns-mv-all-vxvy}
\end{figure}

Then, we separately compare the horizontal and vertical components of the velocity fields evaluated at the optimal control for
the best-performing (lowest $J_{\rm true}(z^\ast)$) mixture Taylor method and the SAA baseline with the largest sample size, together with the initial state of the linear expansion at $z=0$.
\Cref{fig:app-ns-mv-all-vxvy} shows the mean--variance comparison; the corresponding CVaR fields are in the main text (\Cref{fig:app-ns-cvar-all-vxvy}).
We see that the optimal velocity fields of the two methods are highly similar and significantly different from the initial state of the linear expansion.
\end{document}